\documentclass[%
reprint,
superscriptaddress,
amsmath,amssymb,
aps,
pra,
floatfix,
]{revtex4-2}

\usepackage{xcolor}
\usepackage{graphicx}
\usepackage{dcolumn}
\usepackage{bm}
\usepackage{booktabs}
\usepackage{multirow}
\usepackage{amssymb}
\usepackage{float}
\usepackage{subcaption}
\usepackage{epstopdf}
\usepackage{listings}
\begin{document}
	
	\preprint{ellipse}
	\title{Wavefunctions for the two-dimensional quantum elliptical box}
	
	\author{Nishtha Tikalal}
	\affiliation{Department of Physics, University of Central Florida, Orlando, FL 32816-2385, United States of America}
	
	\author{Richard A. Klemm}
	\email{richard.klemm@ucf.edu}
	\affiliation{Department of Physics, University of Central Florida, Orlando, FL 32816-2385, United States of America}
	
	\date{\today}
	
	\begin{abstract}
		In high-symmetry regimes, wavefunctions subject to the Dirichlet boundary condition often exhibit degenerate energy levels. Moving into anisotropic geometries breaks these continuous symmetries, giving rise to a mix of degenerate and non-degenerate solutions. This work presents colored contour visualizations of representative two-dimensional wavefunctions within elliptical domains, mapping how structural anisotropy directly dictates quantum state transitions. All of the wavefunctions examined are non-degenerate. To address the visualization gap left by density-only figures in prior literature, these spatial maps preserve critical sign and phase information, explicitly demonstrating how nodal structures and mode shapes evolve across three distinct eccentricities. Furthermore, a complete four-fold parity classification of the elliptical box eigenstates is developed by exploiting independent reflection symmetries about both the major and minor axes. We demonstrate, for the first time, that all four parities exhibit central elliptical nodes nested within the elliptical domain, with the number of nodes constrained to $\leq m$ for quantum numbers $(m,n)$ having radial component $m$. Finally, full analytical expressions and the normalization constants across all four parities are derived using the Fourier expansions of Mathieu functions, providing a mathematical and visual framework for asymmetric quantum confinement.
	\end{abstract}
	
	\maketitle

\section{Introduction}
	We consider a quantum elliptical box defined by a two-dimensional ellipse inscribed within a rectangle of side lengths $L_{\text{x}}$ and $L_{\text{y}}$. The rectangle represents the hard-wall boundary of the confining potential, with corners at $(\pm L_{\text{x}}/2,\pm L_{\text{y}}/2)$, and the ellipse is given by
	\begin{equation}
		\frac{x^2}{a^2} + \frac{y^2}{b^2} = 1,
	\end{equation}
	where $a = L_{\text{x}}/2$ and $b = L_{\text{y}}/2$ denote the semi-major and semi-minor axes respectively. In this notation, the characteristic length scales of the problem are set by $a$ and $b$, while $L_{\text{x}}$ and $L_{\text{y}}$ determine the size of the surrounding rectangular domain. The black dots indicate the foci, which define the eccentricity of the ellipse [1].
	
	\begin{figure}[h!]
		\centering
		\includegraphics[width=1.0\columnwidth]{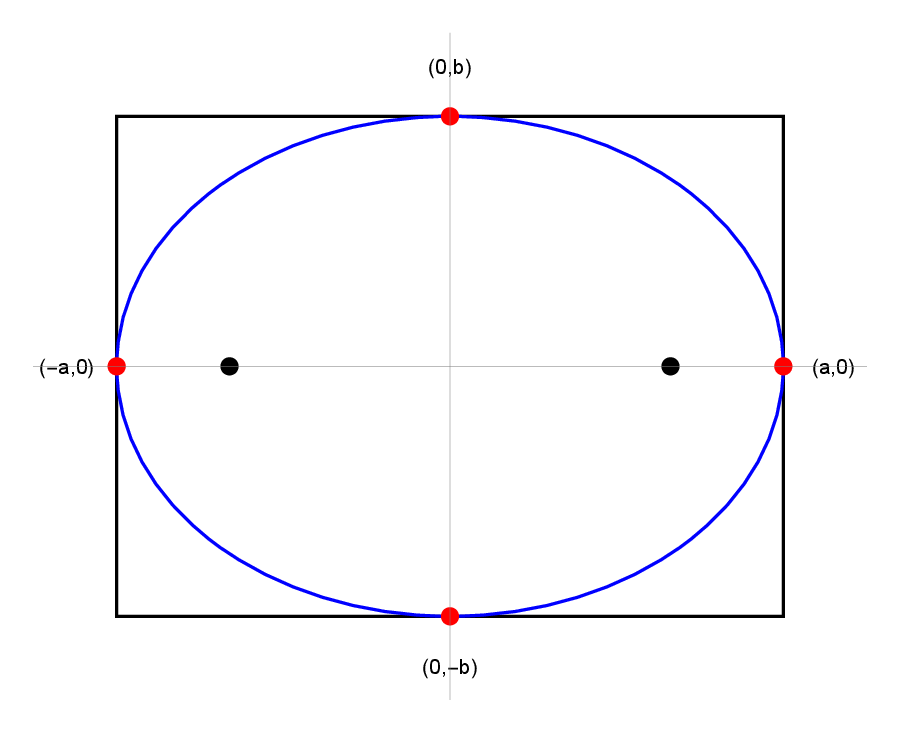}
		\caption{Plot of the boundary of the ellipse inscribed within a rectangle of side lengths $L_{\text{x}}$ and $L_{\text{y}}$ with the vertices labeled $(\pm a, 0)$ and co-vertices $(0, \pm b)$.}
		\label{fig1}
	\end{figure}
	
	Foundational frameworks on vibrational movement within elliptical domains were first established by Mathieu [2]. His work provided a strict mathematical treatment, mapping the vibrational movements of elliptical drumheads primarily through differential equations. However, there were no accompanying visualizations. This work was further expanded by Vladimirov [3] whose work was dedicated to the proof of existence of solutions in general function spaces, rather than geometric renderings of wave equations or elliptical curves. 
	
	The quantum theory regarding wave behavior within an elliptical domain is well developed. Waalkens \textit{et al.} provided an exact and semi-classical treatment of the elliptic quantum billiard, confirming that classical integrability and separability carried over to the quantum regime [4]. The separated equations were derived in standard Mathieu form and recast as algebraic Mathieu equations to demonstrate that they represented a half-integer special case of the spheroidal wave equation. The eigenfunctions were presented exclusively as numerical contour plots without any formal derivation of a normalization constant. Structurally, these visual representations were black and white contour plots of the probability densities, rather than the wavefunctions themselves at a single eccentricity of $e=0.7$ using an indexing scheme that lacked explicitly identifiable quantum numbers. An additional figure was made of the probability densities for all four parity classifications where $(m,n)=(0,0)$. This is the only visual appearance of plots for the even-odd and odd-even parity.

	Traiber \textit{et al.} had earlier solved the Schr{\"o}dinger equation in elliptical coordinates and showed how each eigenstate can be followed as a function of a deformation parameter [5]. More recently, Riestra \textit{et al.} advanced the spatial and structural analysis of the system by constructing quantum states that localize on classical periodic orbits through the superposition of nearly degenerate Mathieu eigenstates [6]. The formulation began by casting the Schr{\"o}dinger equation in elliptic coordinates and constructing the full standing-wave eigenfunctions as products of Mathieu functions. From those solutions, the energy eigenvalues were derived as parametric zeroes, and the second constant of motion was determined using momentum operators and normalized Cartesian eigenvalues. Crucially, the framework was extended to include dynamical spatial structures by building traveling-wave states as complex superpositions of even and odd states.
	
	Despite these mathematical extensions, that treatment retained certain structural limitations in the analytical execution and classification scheme. The framework maintained a two-fold symmetry structure (even-even and odd-odd) symmetric only about the major axis, omitting a full four-fold spatial parity classification. Furthermore, while normalization constants were explicitly named and defined implicitly through the inner-product orthonormality condition, closed-form expressions were not provided. Additionally, a self-contained derivation of the angular Fourier series and its accompanying recurrence relations was omitted, relying on a plane-wave expansion of the eigenstates in terms of Mathieu functions to extract classical trajectories and the expansions of the radial Mathieu functions into products of modified Bessel functions evaluated numerically. The visual presentation of lower-order eigenstates, which mapped even and odd standing-wave probability densities, positive traveling-wave probability densities, and traveling-state phase distributions, was confined exclusively to a single eccentricity of $e = 0.5$. While the broader study was not entirely done on a single eccentricity, the detailed spatial wavefunction maps themselves were not fully explored across a continuous geometric spectrum. Notably, these were colored figures.
	
	On the applications side, the theory of optical modes in elliptical microcavities was developed by Kazanov and Monakhov using the same Mathieu separation framework to compute split doubly-degenerate modes and their symmetry properties for single-photon source applications [7]. Analytically, the Helmholtz equation was established in elliptic coordinates, yielding an angular Mathieu equation and a modified Mathieu equation. Mode solutions were expressed as products of modified and angular Mathieu functions, with the spectrum determined numerically via transcendental boundary conditions at the cavity edge. Internal Mathieu function properties, such as Fourier coefficients, recurrence relations, and normalization constants, were omitted and instead delegated entirely to classical reference texts. The system exhibited an explicit two-fold parity classification, where each doubly degenerate circular mode split into an even (cosine-like) and an odd (sine-like) solution. Geometry was characterized through the parameter $\mu = \text{arctanh}(b_2/b_1)$, where $b_1$ and $b_2$ represent the ellipse's semi-major and semi-minor axes respectively. Additionally, $\mu = \infty$ represented the circular limit and $\mu \to 0$ denoted an increasing eccentricity, with specific implementations evaluating cases such as a 20\% flattening ($\mu = 0.9$). The wave equation in elliptical coordinates generated identical separation terms, providing optical analogues to probability density maps found in the scalar Helmholtz problem. The resulting field maps were colored.
	
	In a separate biochemical application, Switkes and Russell investigated a quantum particle bounded between two confocal ellipses as a model for cyclic $\pi$-systems to reproduce electronic transitions in substituted benzenes, such as p-xylene [8]. In that framework, all four parity classes were explicitly addressed. Although the implementation stated that substituting these series expansions into the governing Mathieu equation yielded homogeneous three-term recursion relationships among the coefficients, the explicit recursion formulas themselves were omitted. Convergence was established via the zeroes of Hill's determinant or through equivalent continued fraction methods, evaluated numerically. Furthermore, no closed-form analytical expression for the normalization constant was derived. Plots of the wavefunctions were given specifically for the angular component of p-xylene, and were one-dimensional and in black and white.
	
	The majority of the literature resolved the separated equations into a two-fold classification. Investigations by Traiber \textit{et al.} [5], Kazanov and Monakhov [7], Guti{\'e}rrez-Vega \textit{et al.} [9], and Guti{\'e}rrez-Vega \textit{et al.} [10] all worked within this structure. Guti{\'e}rrez-Vega \textit{et al.} presented black and white plots of the spatial amplitude pattern detailing crests (maxima) and valleys (minima) on the elliptical membrane surface. These plots do not appear representative of either the probability distribution or the wavefunctions of the ellipse. The quantity is a real-valued displacement that oscillates in sign [9]. However, Guti{\'e}rrez-Vega \textit{et al.} [10] presented black and white probability distributions explicitly.
	
	Maioli and Schmidt [11] treated scattering rather than bound eigenstates. Although colored plots were given, they were only of the probability density. Specific eccentricities were not noted. Parity was discussed in the mathematics, but not annotated on the plots. Pollet \textit{et al.}, whose elliptic eigenstates were coherent states of the harmonic oscillator rather than eigenstates of the elliptical box, presented all figures in black and white [12]. Ruby reviewed applications of the Mathieu equation but presented no spatial visualizations at all [13]. Carver illustrated Mathieu functions through a one-dimensional electron in a sinusoidal periodic potential, not a particle in a two-dimensional ellipse, and likewise provided no two-dimensional spatial maps [14]. Cross relied strictly on grayscale stability diagrams and characteristic eigenvalue curves [15].

	The contributions of the present work are not only in agreement with the results that were presented across the literature, but built upon the portions that are absent. The four-fold parity classification of the elliptical box wavefunctions are developed in full  exploiting the independent reflection symmetries about both the major and minor axes. Colored spatial visualizations of the wavefunctions themselves, rather than of probability densities, are presented for the quantum elliptical box. This fills the visualization gap left by the predominantly density-only figures across the prior literature. Sign and phase information, which is discarded when only the probability density is plotted, is preserved and made visible. The wavefunctions are plotted side by side at three distinct eccentricities, making explicit how nodal structure  and mode shapes evolve with geometric deformation. Full analytical expressions are derived using the Fourier expansion of the Mathieu functions together with the recurrence relations for the expansion coefficient, and the normalization constants for the wavefunctions across all four parities is carried out. These latter derivation is absent from the prior literature.

	For the two-dimensional quantum elliptical box, the wavefunction $\Psi(\mu,\nu)$ for a spinless quantum particle of mass $M$ must satisfy the Schr\"odinger equation in elliptical coordinates [16],
	\begin{equation}
	\begin{split}
		&-\frac{\hbar^2}{2M}\frac{1}{c^2\left[\cosh^2(\mu)-\cos^2(\nu)\right]}
		\left(
		\frac{\partial^2\Psi}{\partial\mu^2}
		+
		\frac{\partial^2\Psi}{\partial\nu^2}
		\right)
		+ V\Psi \\
		&= E\Psi.
	\end{split}
	\end{equation}
	where the electrostatic potential is defined such that $V=V(\mu,\nu)=0$ within the interior area of the ellipse and $V=\infty$ exterior to its boundary, satisfying the Dirichlet boundary condition. Here, the wavefunction $\Psi = \Psi(\mu,\nu)$ depends on the elliptical coordinates, 
	and the system scales with the reduced Planck constant $\hbar = h / 2\pi$, where $h$ denotes Planck's constant. 

	Solutions are expressed as a product of radial and angular Mathieu functions:
	\begin{equation}
	\Psi(\mu, \nu) = F(\mu) G(\nu),
	\end{equation}

	where $F(\mu)$ represents the radial Mathieu function and $G(\nu)$ represents the angular Mathieu function. Exact solutions are given by eqs. (4), (5), (6), and (7).

	The complete wavefunctions for the quantum elliptical box are classified according to their parities under reflections in both the $x$ and $y$ directions, yielding four symmetry classes: even-even (EE), 
	even-odd (EO), odd-even (OE), and odd-odd (OO) [17]. Up to normalization, the exact separated solutions can be written as
	\begin{eqnarray}
	\Psi^{(\mathrm{EE})}(\mu,\nu)
	&=&
	N_{mn}^{(\mathrm{EE})}\,
	\mathrm{Ce}_{m}(\mu,q_{mn})\,
	\mathrm{ce}_{n}(\nu,q_{mn}),
	\label{eq:psi-EE} \\[6pt]
	\Psi^{(\mathrm{EO})}(\mu,\nu)
	&=&
	N_{mn}^{(\mathrm{EO})}\,
	\mathrm{Ce}_{m}(\mu,q_{mn})\,
	\mathrm{se}_{n}(\nu,q_{mn}),
	\label{eq:psi-EO} \\[6pt]
	\Psi^{(\mathrm{OE})}(\mu,\nu)
	&=&
	N_{mn}^{(\mathrm{OE})}\,
	\mathrm{Se}_{m}(\mu,q_{mn})\,
	\mathrm{ce}_{n}(\nu,q_{mn}),
	\label{eq:psi-OE} \\[6pt]
	\Psi^{(\mathrm{OO})}(\mu,\nu)
	&=&
	N_{mn}^{(\mathrm{OO})}\,
	\mathrm{Se}_{m}(\mu,q_{mn})\,
	\mathrm{se}_{n}(\nu,q_{mn}).
	\label{eq:psi-OO}
	\end{eqnarray}

	In eqs.~(4), (5), (6), and (7), the notation $\mathrm{Ce}_{m}$ and $\mathrm{Se}_{m}$ represent radial, hyperbolic trigonometric terms, while $\mathrm{ce}_{n}$ and $\mathrm{se}_{n}$ represent angular, trigonometric terms. The corresponding Fourier-expanded analytical forms of these wavefunctions in elliptical coordinates, resolved by parity, are presented in detail in Appendix~I [18].

	The overall normalization constants $N_{mn}$ of the wavefunctions are imposed by requiring unit total probability over the interior of the ellipse [19]. For each wavefunction $\Psi$, we impose the condition  
	\begin{equation}
	\int_{\mathcal{E}} \left|\Psi\right|^{2} \, dA = 1,
	\end{equation}
	where $\mathcal{E}$ denotes the elliptical domain. The area element in 
	elliptical coordinates is
	\begin{equation}
	dA = c^{2}\left(\sinh^{2}\mu + \sin^{2}\nu\right) \, d\mu \, d\nu,
	\end{equation}
	with $c$ the interfocal distance of the ellipse.

	The normalization constant $N_{mn}$ is not universal. Rather, it is explicitly dependent on the choice of quantum numbers $(m,n)$, the associated characteristic value $q_{mn}$, and the parity class of the mode. In this work, four parity classes (EE, EO, OE, OO) are distinguished, and each generally yields a distinct normalization constants, as shown in Appendix~II.

	The normalization constants were computed numerically in Mathematica$\copyright$ by 
	evaluating the probability integral over the elliptical domain, and each unnormalized Mathieu-type solution was rescaled accordingly. Orthogonality between distinct eigenmodes was verified numerically to confirm consistency with the Sturm-Liouville structure of the separated equations [20]. An analytical derivation of the normalization procedure is provided in Appendix~II.

	\begin{figure}[H]
	\centering
	\includegraphics[width=0.08\columnwidth]{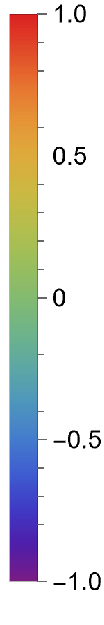}
	\caption{Bar code indicating the numerical values of the colors in all 
		of the normalized wavefunction plots.}
	\end{figure}

	The characteristic parameter $q_{mn}$ is fixed by the boundary condition at the elliptical boundary $\mu = \mu_{0}$. For the Dirichlet boundary condition,
	\begin{eqnarray}
	\mathrm{Ce}_{m}(\mu_{0},q_{mn}) &=& 0
	\label{eq: bc-Dirichlet1}
	\end{eqnarray}
	\begin{eqnarray}
	\mathrm{Se}_{m}(\mu_{0},q_{mn}) &=& 0
	\label{eq:bc-Dirichlet2}
	\end{eqnarray}
	depending on the parity sector. These equations determine the discrete set of admissible values $q_{mn}$ 
	[21].

	The $q_{mn}$ values are related to the wavenumbers $k_{mn}$ and the interfocal distance $c$ by
	\begin{eqnarray}
	q_{mn} &=& \frac{k_{mn}^{2}c^{2}}{4},
	\label{eq:q-k-relation}
	\end{eqnarray}
	such that for the quantized modes,
	\begin{eqnarray}
	k^{2}_{mn} &=& \frac{4q_{mn}}{c^{2}}.
	\label{eq:k2mn}
	\end{eqnarray}
	The corresponding energy eigenvalues are therefore
	\begin{eqnarray}
	E_{mn} = 	\frac{2\hbar^{2}}{M c^{2}}\,q_{mn}.
	\label{eq:Emn-form2}
	\end{eqnarray}

	The entire spectrum of the quantum particle in the elliptical domain is encoded in the Mathieu characteristic values $q_{mn}$. Each value $q_{mn}$ is proportional to the energy $E_{mn}$, as shown in Eq.~(14). As $(m,n)$ vary, the corresponding $q_{mn}$ and $E_{mn}$ vary. 

	The elliptical domain is not restricted to a singular size, and can be parameterized by the eccentricity
	\begin{eqnarray}
	e &=& \sqrt{1 - \frac{b^{2}}{a^{2}}}, \qquad 0 < e < 1
	\end{eqnarray}
	where $a$ and $b$ are the semi-major and semi-minor axes, respectively. As $e$ increases from $0$ (circle) toward $1$ (highly elongated ellipse), the boundary deviates more strongly from circular symmetry and the focal separation $c$ grows. In the circular limit $e \to 0$, the Mathieu functions reduce to Bessel functions, and the spectrum smoothly approaches that of the circular disk [22].

	Under finite eccentricities $e$ which exist for $0 < e < 1$, the stretched ellipse breaks rotational symmetries and lifts the degeneracies that are otherwise found in the case of the circular disk. The non-degenereate modes yield distinct energy levels with anisotropic spatial probabilities, which are fundamentally dictated by the parity of the state.

	As $e$ increases, the $q_{mn}$ deviate further from their circular-limit values, leading to a systematic deformation of the level spacings and nodal patterns. Thus, by tuning the eccentricity $e$, one continuously interpolates between the highly symmetric circular disk and a strongly stretched ellipse, with markedly different wave behaviors.
	
	\section{Plots of the wavefunctions with $m=0,1,2,3$ for the Quantum Elliptical Box}
	In order to accurately capture the spatial variation of the quantum elliptical box, Mathematica$\copyright$ was used to implement the Dirichlet boundary condition and numerically construct the wave equation using Mathieu functions. For all allowed wavefunctions, the color-coded plots are normalized equivalently, and the color values are indicated by the bar code presented in fig.~2. Each normalized wavefunction was generated within the ellipse using the \texttt{ContourPlot} function, constrained by $x^2/a^2 + y^2/b^2 \leq 1$, which is the general equation for the enclosed elliptical region. Color plots for the quantum elliptical box across the four parities for $m=0,1,2,3$ and $n \in \mathbb{N}_{\text{max}}$ are shown in figs.~3--38. We require that $\mathbb{N}_{\text{max}}$ spans non-negative integers (including zero). In each of these figures, the wavefunction and its first derivative remain continuous within the elliptical boundary, which is a direct result of the Dirichlet boundary condition. Each of these figures is encompassed by a thick black line around the elliptical perimeter, indicating that the wavefunction vanishes at the boundary.
	
	In an elliptical domain centered at the origin, wavefunction parity classes are fundamentally dictated by the geometric invariants of the boundary under mirror reflections across the orthogonal major ($x$-axis) and minor ($y$-axis) focal lines. Because the elliptical boundary is completely symmetric under the transformation operators $x \to -x$ and $y \to -y$, eq.~(2) commutes with these reflection operators. Consequently, any valid eigenstate $\psi(x,y)$ must possess a definite parity, scaling strictly by a factor of $+1$ (symmetric) or $-1$ (anti-symmetric) under axial reflections. Combining these independent geometric constraints leads to four mutually exclusive global parity configurations, defined by their mathematical reflection properties, as summarized in Table~I. 
	
	\begin{table}[H]
		\centering
		\setlength{\tabcolsep}{4pt}
		\renewcommand{\arraystretch}{1.2} 
		
		\begin{tabular}{lcc}
			\hline
			\textbf{Parity Class} & \textbf{Horizontal Reflection} & \textbf{Vertical Reflection} \\
			& $\psi(-x, y)$                  & $\psi(x, -y)$                \\ \hline
			Even-Even             & $+\psi(x, y)$                  & $+\psi(x, y)$                \\
			Even-Odd              & $+\psi(x, y)$                  & $-\psi(x, y)$                \\
			Odd-Even              & $-\psi(x, y)$                  & $+\psi(x, y)$                \\
			Odd-Odd               & $-\psi(x, y)$                  & $-\psi(x, y)$                \\ \hline
		\end{tabular}
		
		\vskip 6pt 
		\caption{Mathematical definitions of the four spatial parity classes.}
		\label{tab:parity_classes}
	\end{table}

	Visually, these structural families are recognized in spatial contour plots by checking whether the central axes act as straight, continuous nodal lines where the wavefunction crosses zero and changes sign. By separation of variables in an elliptical coordinate system, these four spatial parity classes map directly to combinations of both the even and odd Mathieu functions depending on whether the angular quantum number $n$ is even or odd. To systematically demonstrate these mappings, figs.~3--38 provide spatial visualizations of the wavefunctions enclosed within an elliptical domain. For each of the four parity classes, plots are generated by using three selected sets of quantum numbers $(m,n)$ of the eccentricities $e= 0.419, 0.60, 0.859$. 
	
	Notably, the radial quantum number $m$ is equivalent to the number of central interior elliptical nodes within the boundary. This is a direct consequence of separability [4]. In elliptical coordinates $(\mu, \nu)$, all wavefunctions are expressed as a single product, as shown in eq.~(3). Therefore, the nodal set of $\Psi$ is the union of the individual zero sets of the radial and angular factors. The zeros of the angular factor are curves of constant $\nu$ that belong to the confocal hyperbola family, all of which pass through the foci, with the $\nu=\pi/2$ member specifically forming the focal segment. The zeros of the radial factor are curves of constant $\mu$ that belong to the family of confocal ellipses nested between the focal segment and the boundary ellipse, representing a classical geometric decomposition. 
	
	The two systems of nodal lines, comprising ellipses and hyperbolas that share the foci of the boundary, were originally identified and enumerated via a zero-counting argument based on Sturm theory [2]. In the circular limit, elliptical nodal lines and hyperbolic nodal lines degenerate into concentric circles and radial diameters [23], making the present rule the elliptical counterpart of the nodal circles of $J_n(kr)$ modes of the circular drum. Sturm-Liouville node counting on the radial equation then guarantees that, within each parity class ordered by characteristic value, the state with $m$ radial nodes possesses exactly $m$ such interior ellipses, and the resulting orthogonal grid of intersecting lines generated by single-term wavefunctions is the generic signature of separable billiards [24].
	
	However, this structural feature exhibits a distinct sensitivity to mode parity and boundary deformation. While a nodal ellipse is present across every separable wavefunction, parity class, and eccentricity, its resolution within figs.~3--38 varies non-uniformly depending on the specific parity class. This feature becomes most pronounced in states with mixed parity, gaining visual clarity for $m \neq 0$ as the eccentricity $e$ approaches unity. This behavior is an intrinsic property of the nodal set itself, which remains identical for both the wavefunction and its associated probability density since both necessarily vanish along the same geometric curves. Additionally, visualizing the raw wavefunction reveals the alternating signed lobe structure, rendering the interleaving of the two confocal families highly legible.
	
	Geometric progression is clearly demonstrated across the different parity classes. Specifically, this progression can be tracked for the EE parity by observing figs.~10--11 where $m=2$, for the EO parity by observing figs.~16--17 where $m=1$ and figs.~19--20 where $m=2$, for the OE parity  by observing fig.~26 where $m=1$, and for the OO parity by observing figs.~36--38 where $m=2$. 
	
	For the EE and EO parity class, the central interior nodal ellipse is not completely resolved at eccentricity $e=0.419$, as observed in figs.~9, 15 and 18. This demonstrates that eccentricity progression does not hold uniformly. Certain modes with less elongated boundaries fail to display resolved central interior ellipses equivalent to the radial quantum number $m$. Similarly, for the OE parity class, the central interior nodal ellipse remains unresolved at lower eccentricities of $e=0.419, 0.60$, as observed in figs.~24--25, and 27. Two mechanisms plausibly account for this behavior. First, the characteristic $q_{mn}$ value grows monotonically with eccentricity, as previously defined in eq.~(14). As the foci separate, the radial Mathieu equation is effectively stretched. Consequently, at lower eccentricities, the radial nodes are situated where the spatial gradient of the wavefunction is exceptionally shallow, rendering them visually unresolvable. Second, this parity asymmetry has a distinct spectral origin. The even and odd Mathieu characteristic values  interlaced, rather than paired, with ordering of the general form $a_1<b_1<b_2<a_2<a_3<b_3<...a_n<b_n$ [25]. Alternatively, this partitioning can be mapped to the distinct symmetry classes of underlying series solutions, as detailed in Appendix~I. The characteristic values uniquely dictate whether the solutions are spanned by even-indexed coefficients $(A_{2r}, C_{2s})$, or odd-indexed coefficients $(B_{2r+1}, D_{2s+1})$ across the radial $r$ and angular $s$ domains. Furthermore, the index of a Mathieu function directly counts its zeros within a half period [26].

	Within the OO parity class, the central interior nodal ellipse remains unresolved at  eccentricities $e=0.419, 0.60, 0.859$, as seen in figs.~33--35. Conversely the interior nodal ellipse is resolved for these exact same eccentricities, as shown in figs.~36--38.
	
	In the mixed parity classes EO and OE, the radial and angular factors originate from neighboring branches of this interlaced spectrum. Consequently, their nodal curves interleave cleanly, with hyperbolic arcs passing through the foci to intersect a closed nodal ellipse. Conversely, the OO parity class does not obey a uniform trend, thereby constituting a compelling anomaly that warrants further theoretical investigation. To our knowledge, this visual resolution criterion has not been previously examined in the literature. Existing nodal studies typically treat separable billiards as a baseline, focusing almost exclusively on counting global nodal domains rather than analyzing individual nodal curves [27]. Table~II presents a summary of the wavefunctions that clearly display this feature, categorized by eccentricity.
	
	\begin{table}[H]
		\centering
		\begin{tabular}{cccc}
			\toprule
			\textbf{Parity Class} & \multicolumn{3}{c}{$\mathbf{(m,n)}$} \\
			\midrule
			EE & $\times$ & (2,2) & (2,2) \\
			\midrule
			EO & $\times$ & (1,2) & (1,2) \\
			EO & $\times$ & (2,2) & (2,2) \\
			\midrule
			OE & $\times$ & $\times$ & (1,2) \\
			OE & $\times$ & (3,4) & (3,4) \\
			\midrule
			OO & (2,2) & (2,2) & (2,2) \\
			\midrule
			$\mathbf{e}$ & \textbf{0.419} & \textbf{0.60} & \textbf{0.859} \\
			\bottomrule
		\end{tabular}
		\caption{Summary of wavefunctions clearly exhibiting $m$ as the number of central interior elliptical nodes categorized by parity class, quantum numbers $(m,n)$, and $e=0.419, 0.60, 0.859$. The symbol $\times$ indicates that at this eccentricity, the number of central interior ellipses is less than $m$.}
	\end{table}
	
	Numerical verification performed in Mathematica$\copyright$ confirmed that the values of $q_{mn}$ are distinct for each eccentricity $e$ across all four parity classes. This uniqueness demonstrates that the wavefunctions for the two-dimensional quantum elliptical box correspond to non-degenerate solutions. Beyond satisfaction of the Dirichlet boundary condition, confirmed uniqueness of $q_{mn}$ values for each parity class provide relevancy towards the development of elliptical waveguides [28]. 
	
	Specifically, these models serve as good approximations for predicting the modal behavior within tapered structures. This is particularly relevant when the geometry resembles an elliptical horn waveguide that continuously expands from a small, nearly circular ellipse to a highly elongated elliptical cross-section. While the nearly circular configuration offers limited performance advantages, transitioning to a more pronounced, stretched ellipse is highly beneficial for optimizing wave propagation and modal separation [29].
	
	Additionally, isolation of transverse magnetic (TM) and transverse electric (TE) modes are particularly useful for the case of elliptical microstrip antennas for the high-temperature superconductor Bi$_2$Sr$_2$CaCu$_2$O$_{8+\delta}$ (Bi-2212). The microstrip antenna exists under the Neumann boundary condition. Upon supplying a current in the $z$-direction, one can generate an effective magnetic field $B_z(\mu,\nu)$ such that the wavefunction $\Psi(\mu,\nu)\propto B_z(\mu,\nu)$, allowing the normal derivative to vanish at the perimeter of the antenna [30].
	
	\begin{figure}[H]
	\centering
	\includegraphics[width=0.7\columnwidth]{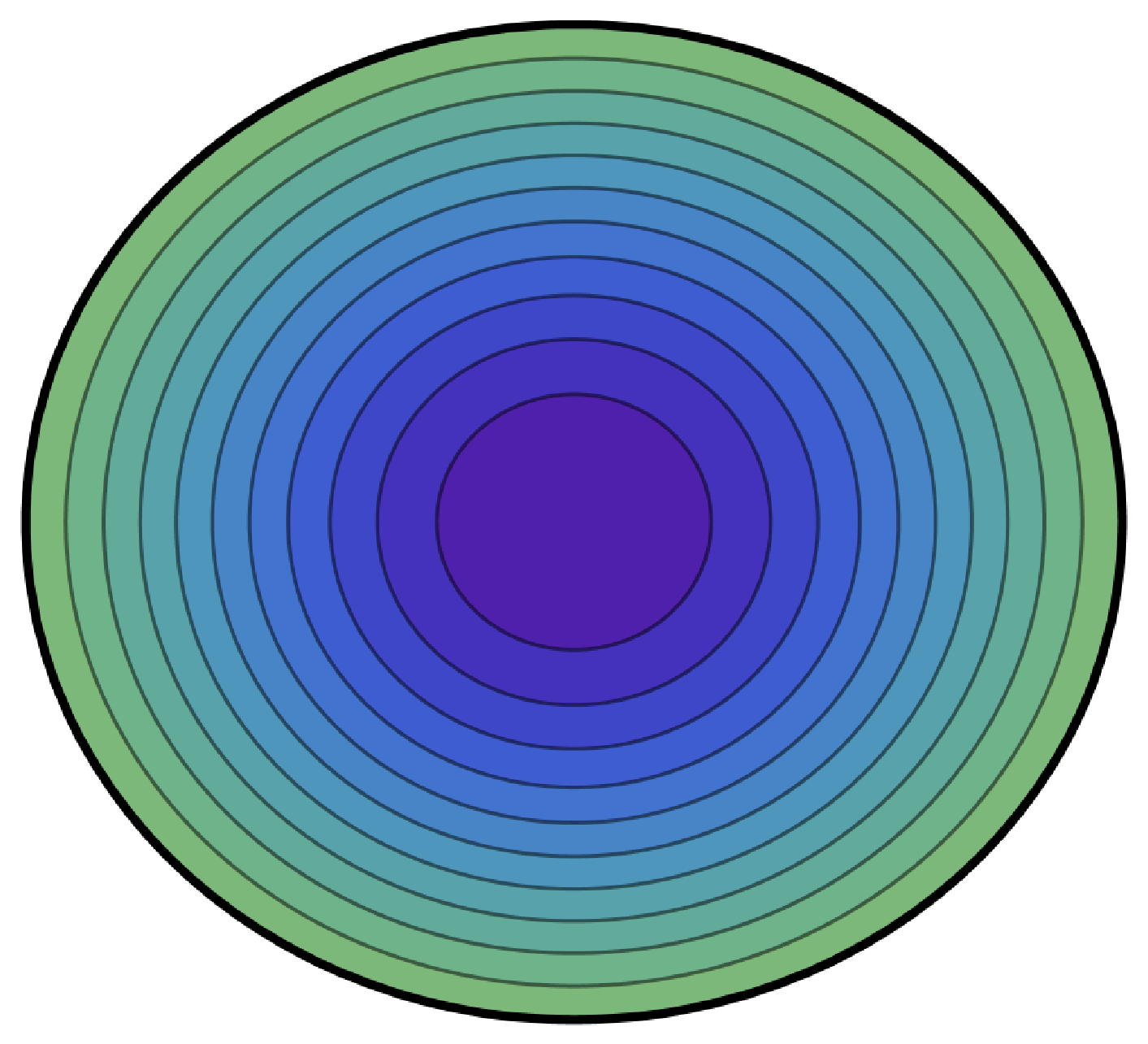}
	\caption{Plot of the normalized wavefunction from Eq. (4) for the quantum elliptical box with $m=0, n=0$, eccentricity $e=0.419$, and characteristic value $q_{mn}=0.1404$.}
	\label{EE_00_0.419}
	\end{figure}

	\begin{figure}[H]
		\centering
		\includegraphics[width=0.7\columnwidth]{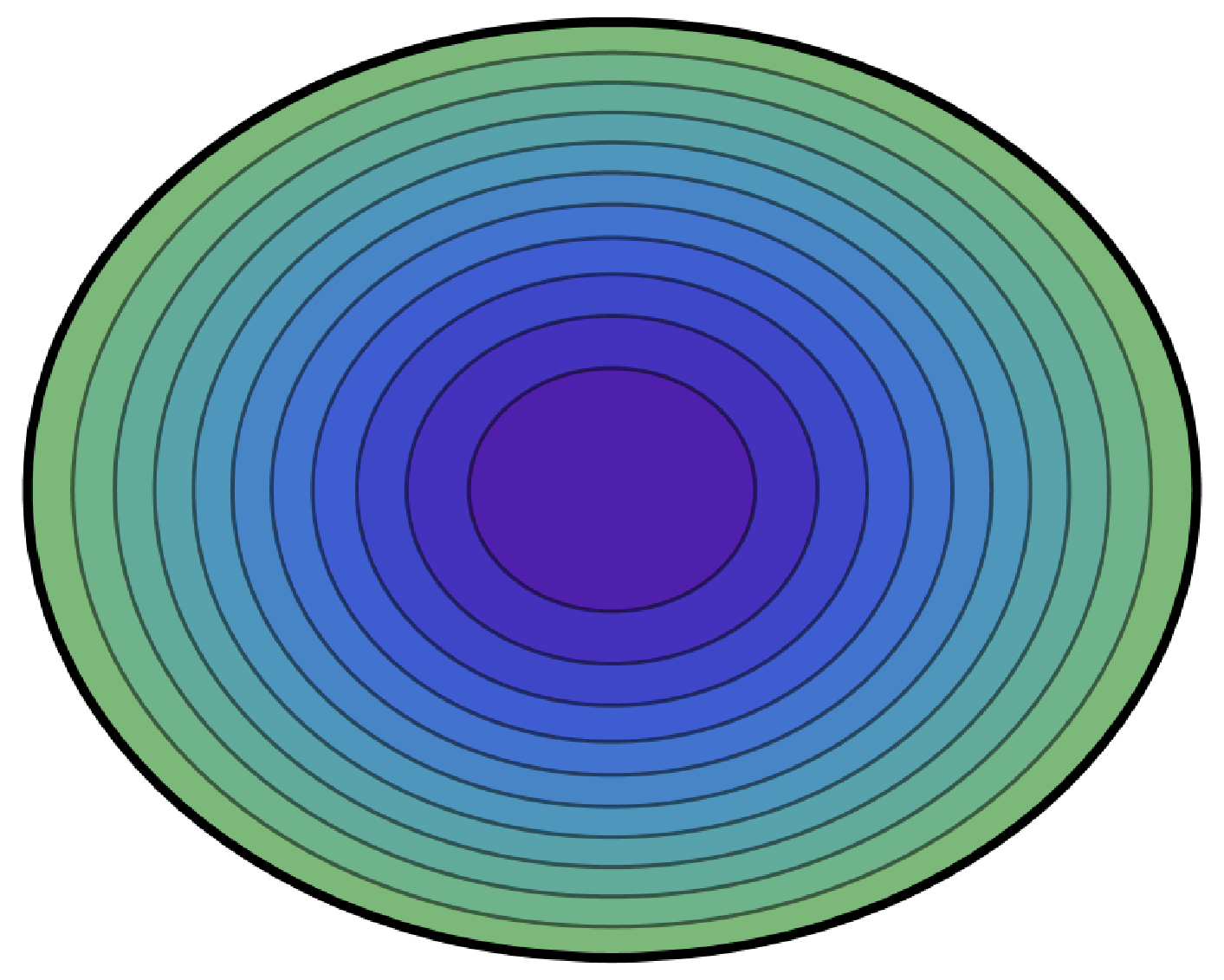}
		\caption{Plot of the normalized wavefunction from Eq. (4) for the quantum elliptical box with $m=0, n=0$, eccentricity $e=0.60$, and characteristic value $q_{mn}=0.3330$.}
		\label{EE_00_0.6}
	\end{figure}
	
	\begin{figure}[H]
		\centering
		\includegraphics[width=0.7\columnwidth]{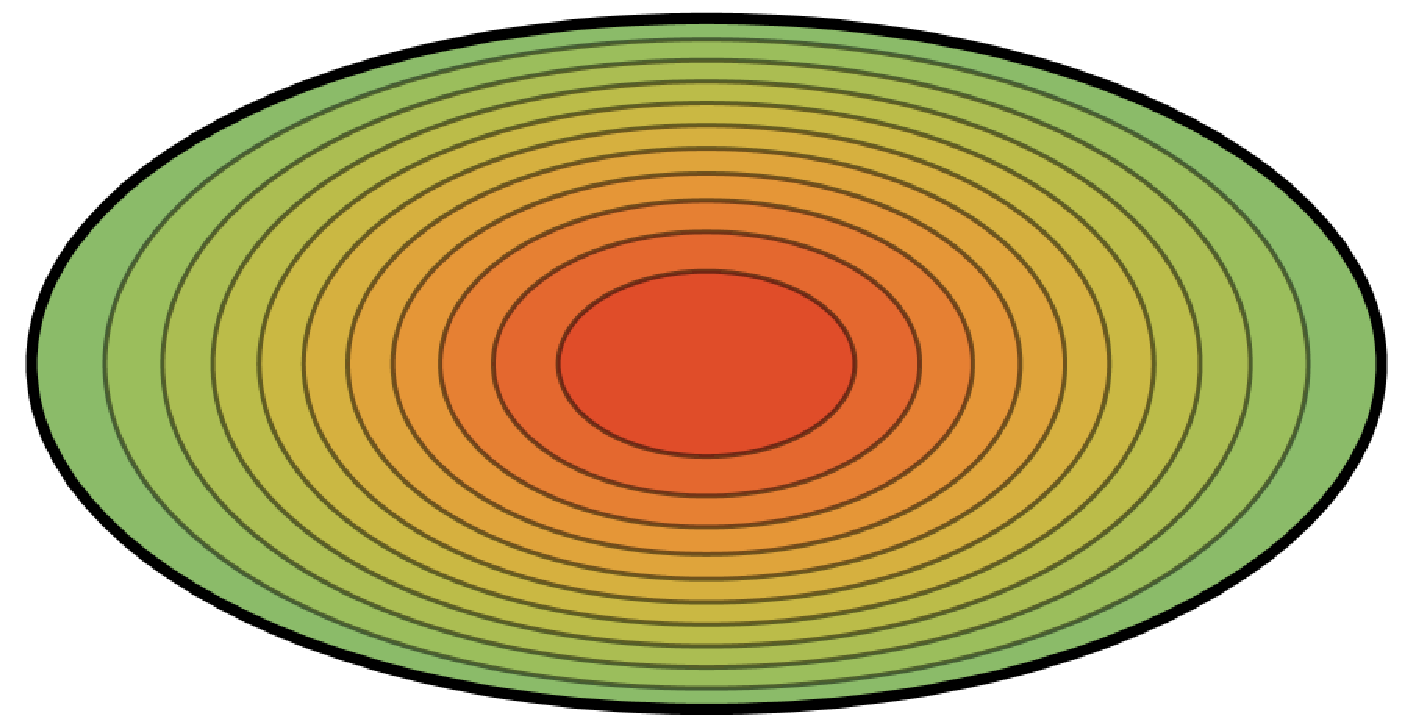}
		\caption{Plot of the normalized wavefunction from Eq. (4) for the quantum elliptical box with $m=0, n=0$, eccentricity $e=0.859$, and characteristic value $q_{mn}=1.2684$.}
		\label{EE_00_0.859}
	\end{figure}
	
	\begin{figure}[H]
		\centering
		\includegraphics[width=0.7\columnwidth]{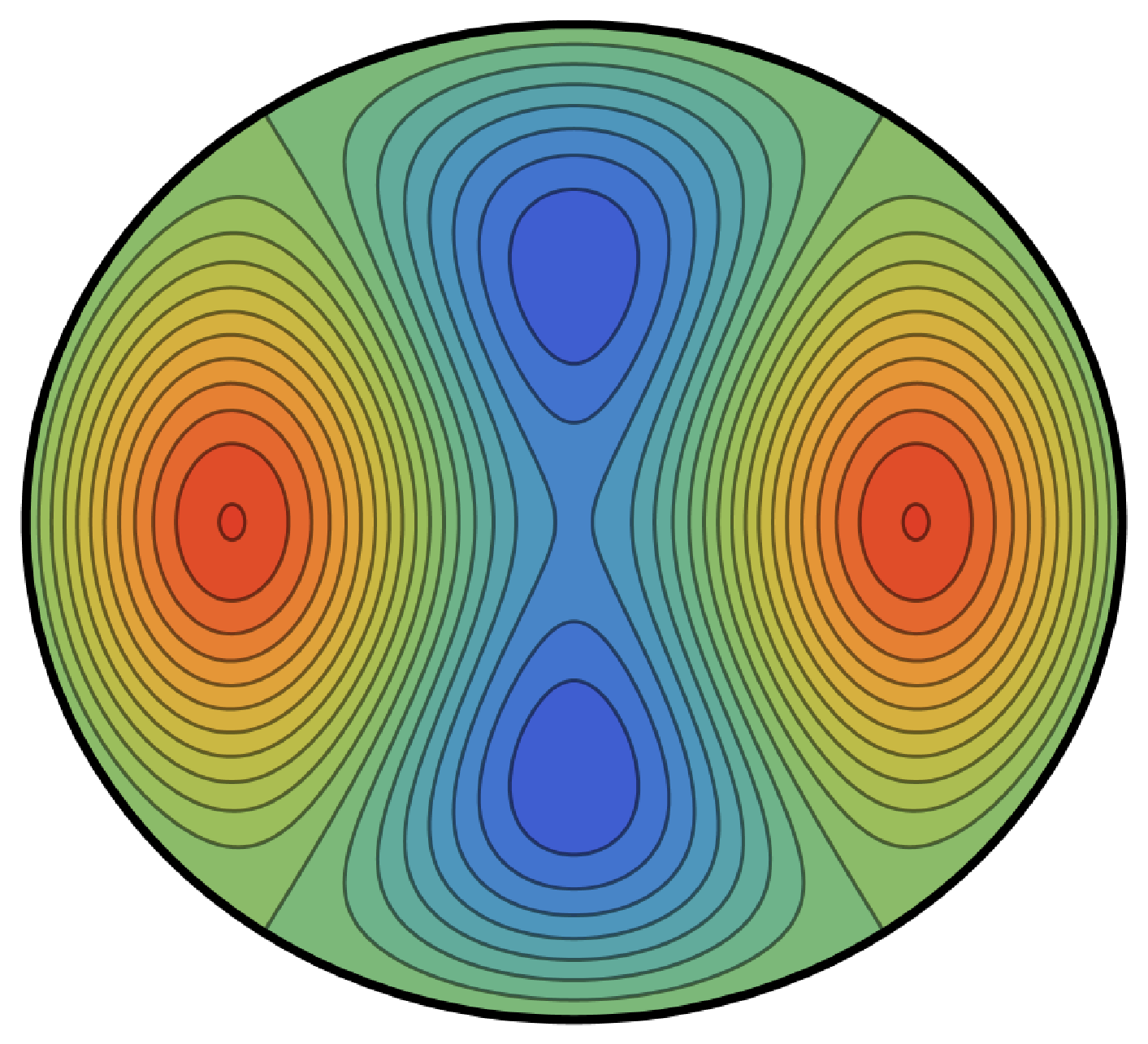}
		\caption{Plot of the normalized wavefunction from Eq. (4) for the quantum elliptical box with $m=1, n=2$, eccentricity $e=0.419$, and characteristic value $q_{mn}=0.6222$.}
		\label{EE_12_0.419}
	\end{figure}
	
	\begin{figure}[H]
		\centering
		\includegraphics[width=0.7\columnwidth]{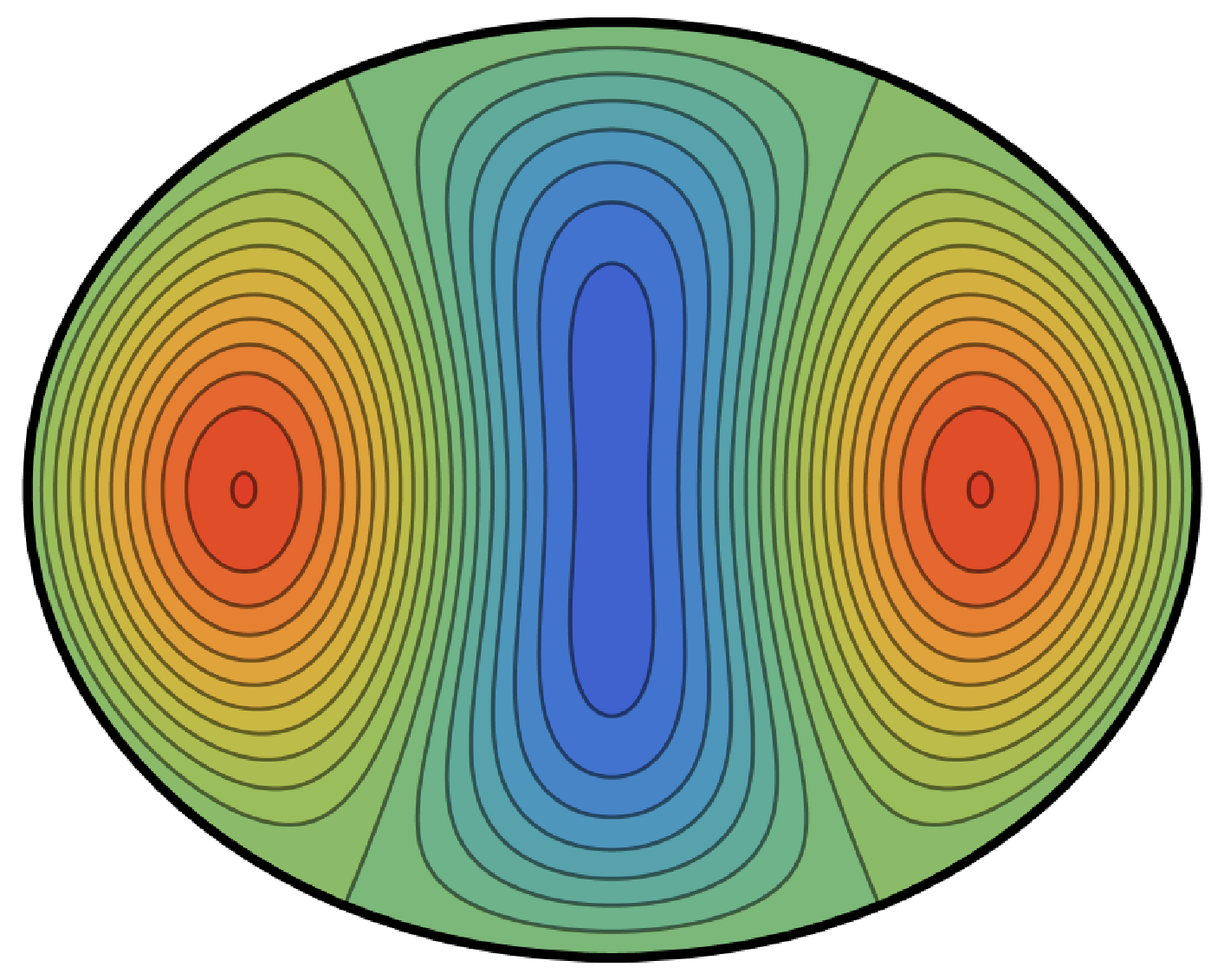}
		\caption{Plot of the normalized wavefunction from Eq. (4) for the quantum elliptical box with $m=1, n=2$, eccentricity $e=0.60$, and characteristic value $q_{mn}=1.3602$.}
		\label{EE_12_0.6}
	\end{figure}
	
	\begin{figure}[H]
		\centering
		\includegraphics[width=0.7\columnwidth]{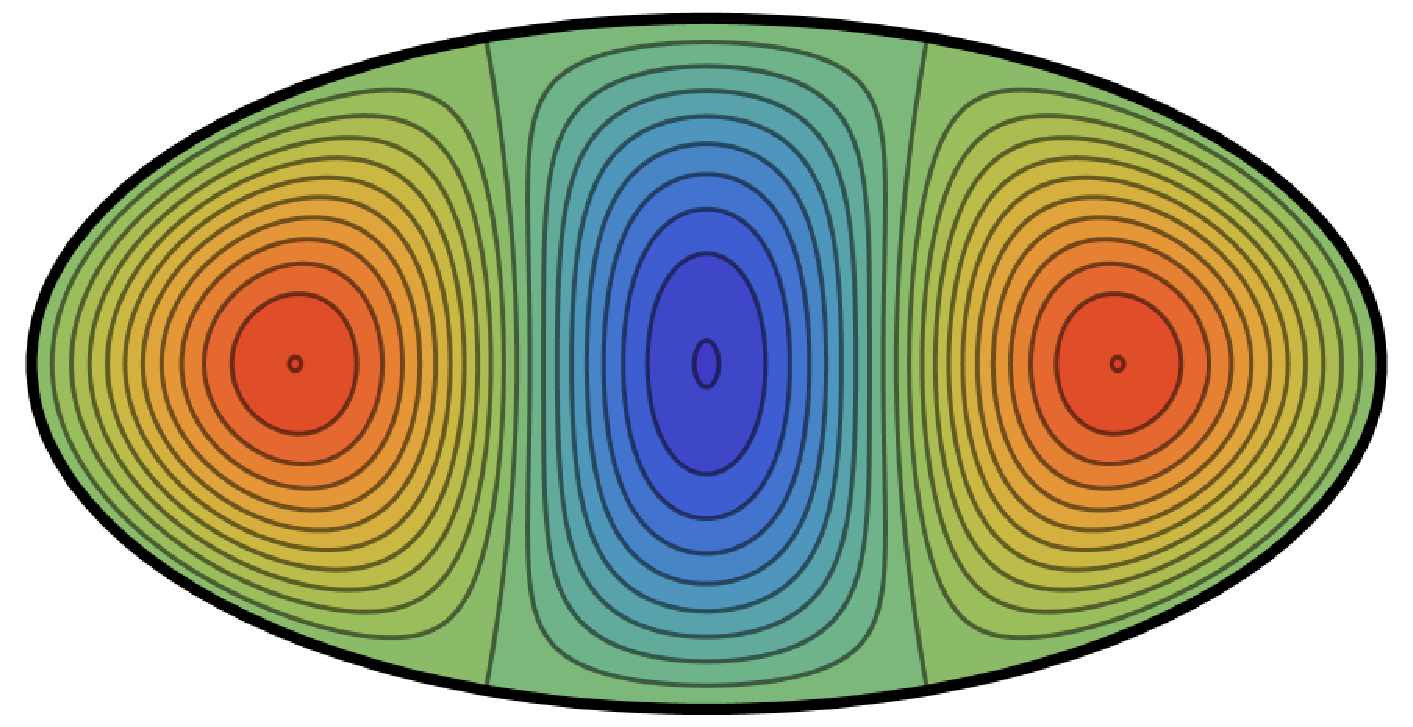}
		\caption{Plot of the normalized wavefunction from Eq. (4) for the quantum elliptical box with $m=1, n=2$, eccentricity $e=0.859$, and characteristic value $q_{mn}=3.6341$.}
		\label{EE_12_0.859}
	\end{figure}
	
	\begin{figure}[H]
		\centering
		\includegraphics[width=0.7\columnwidth]{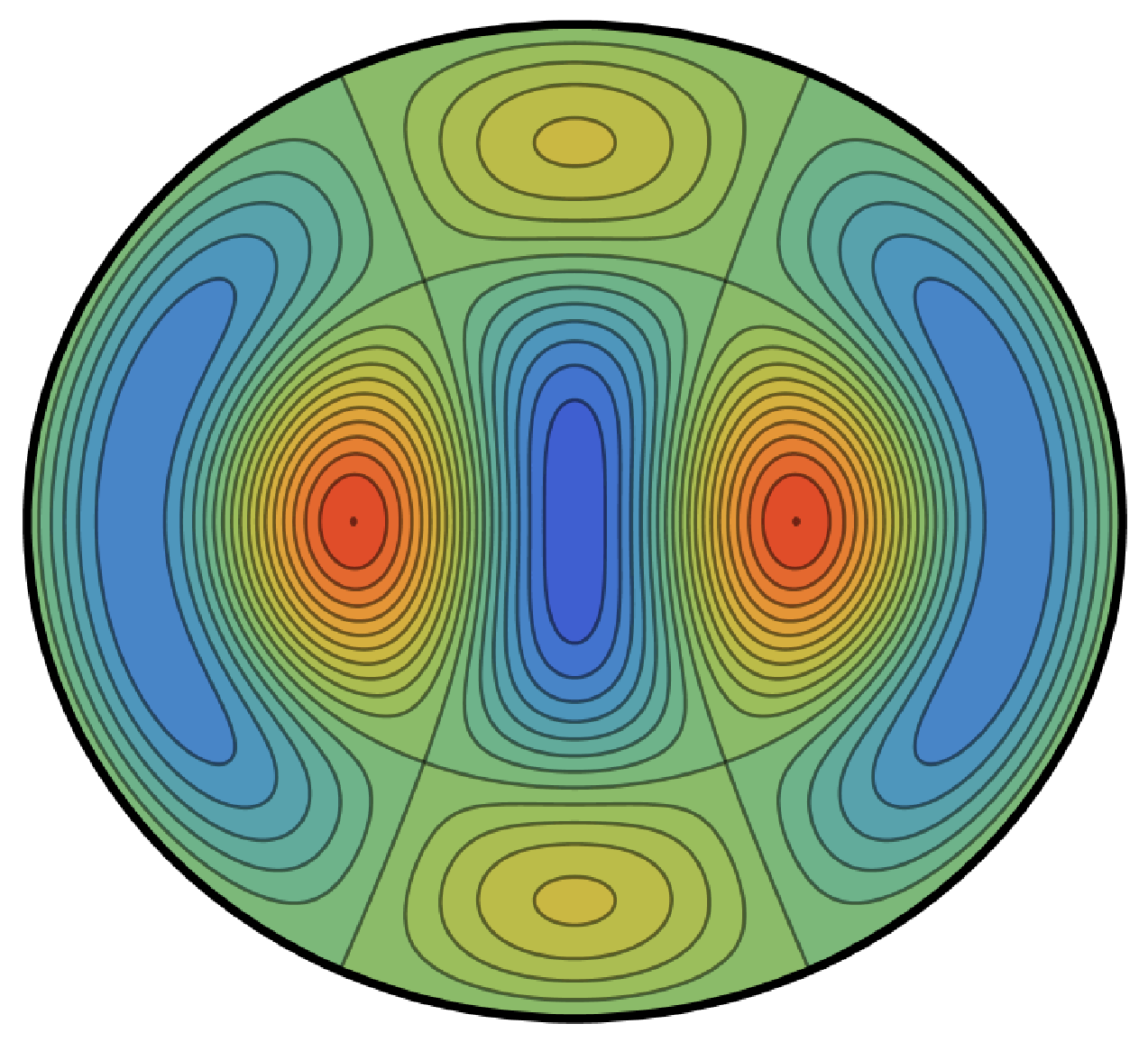}
		\caption{Plot of the normalized wavefunction from Eq. (4) for the quantum elliptical box with $m=2, n=2$, eccentricity $e=0.419$, and characteristic value $q_{mn}=1.6521$.}
		\label{EE_22_0.419}
	\end{figure}
	
	\begin{figure}[H]
		\centering
		\includegraphics[width=0.7\columnwidth]{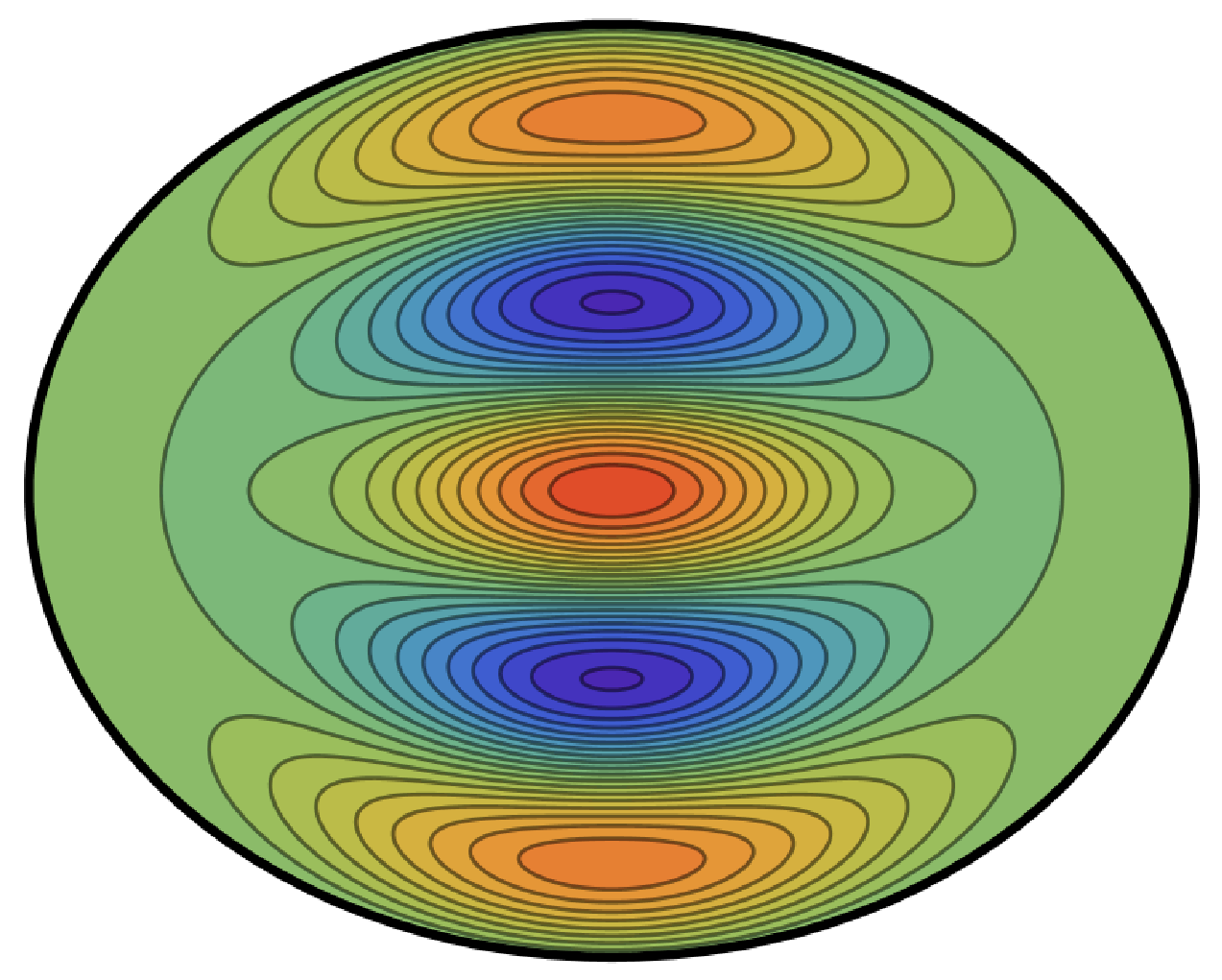}
		\caption{Plot of the normalized wavefunction from Eq. (4) for the quantum elliptical box with $m=2, n=2$, eccentricity $e=0.60$, and characteristic value $q_{mn}=4.8892$.}
		\label{EE_22_0.60}
	\end{figure}
	
	\begin{figure}[H]
		\centering
		\includegraphics[width=0.7\columnwidth]{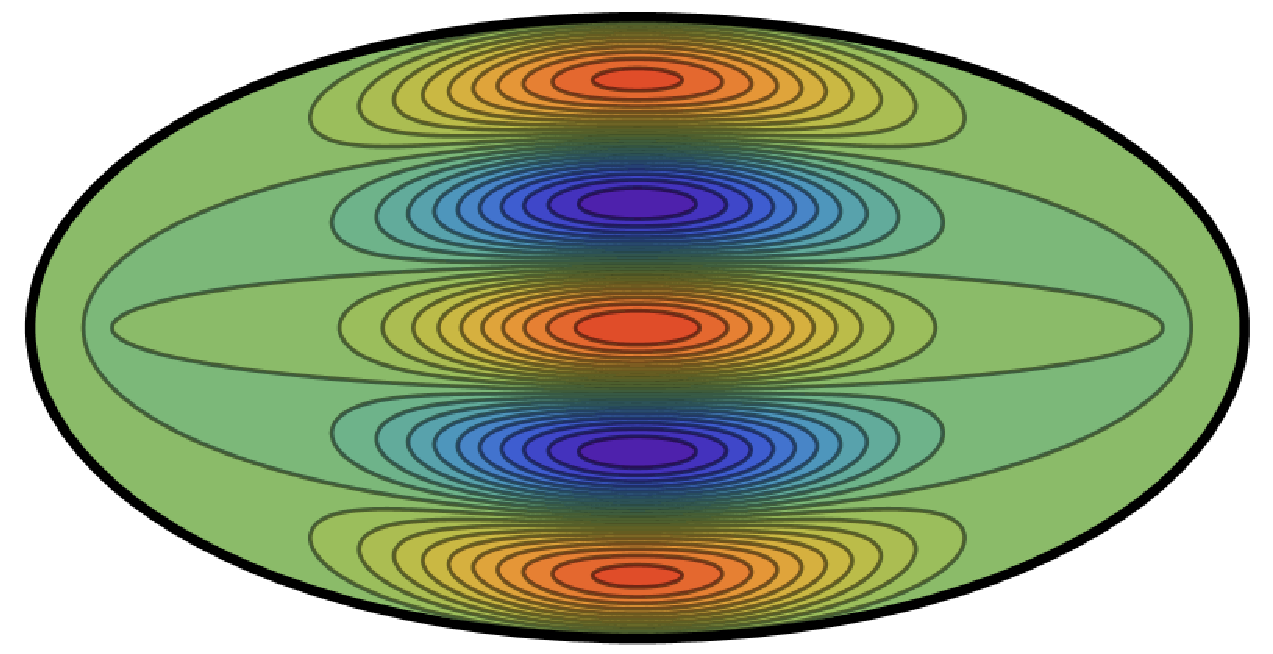}
		\caption{Plot of the normalized wavefunction from Eq. (4) for the quantum elliptical box with $m=2, n=2$, eccentricity $e=0.859$, and characteristic value $q_{mn}=23.2668$.}
		\label{EE_22_0.859}
	\end{figure}
	
	\begin{figure}[H]
		\centering
		\includegraphics[width=0.7\columnwidth]{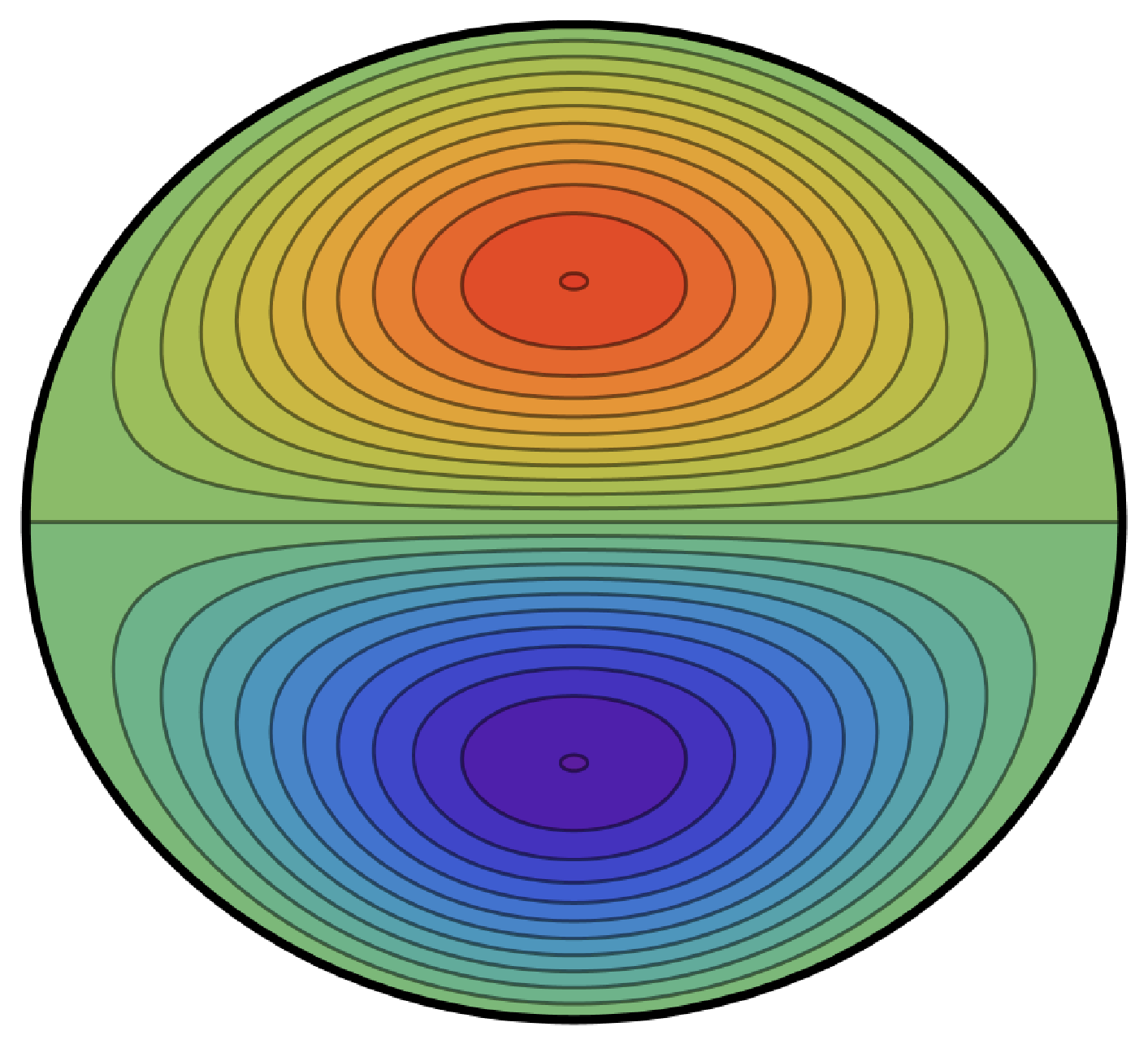}
		\caption{Plot of the normalized wavefunction from Eq. (5) for the quantum elliptical box with $m=0, n=0$, eccentricity $e=0.419$, and characteristic value $q_{mn}=0.3735$.}
		\label{EO_00_0.419}
	\end{figure}
	
	\begin{figure}[H]
		\centering
		\includegraphics[width=0.7\columnwidth]{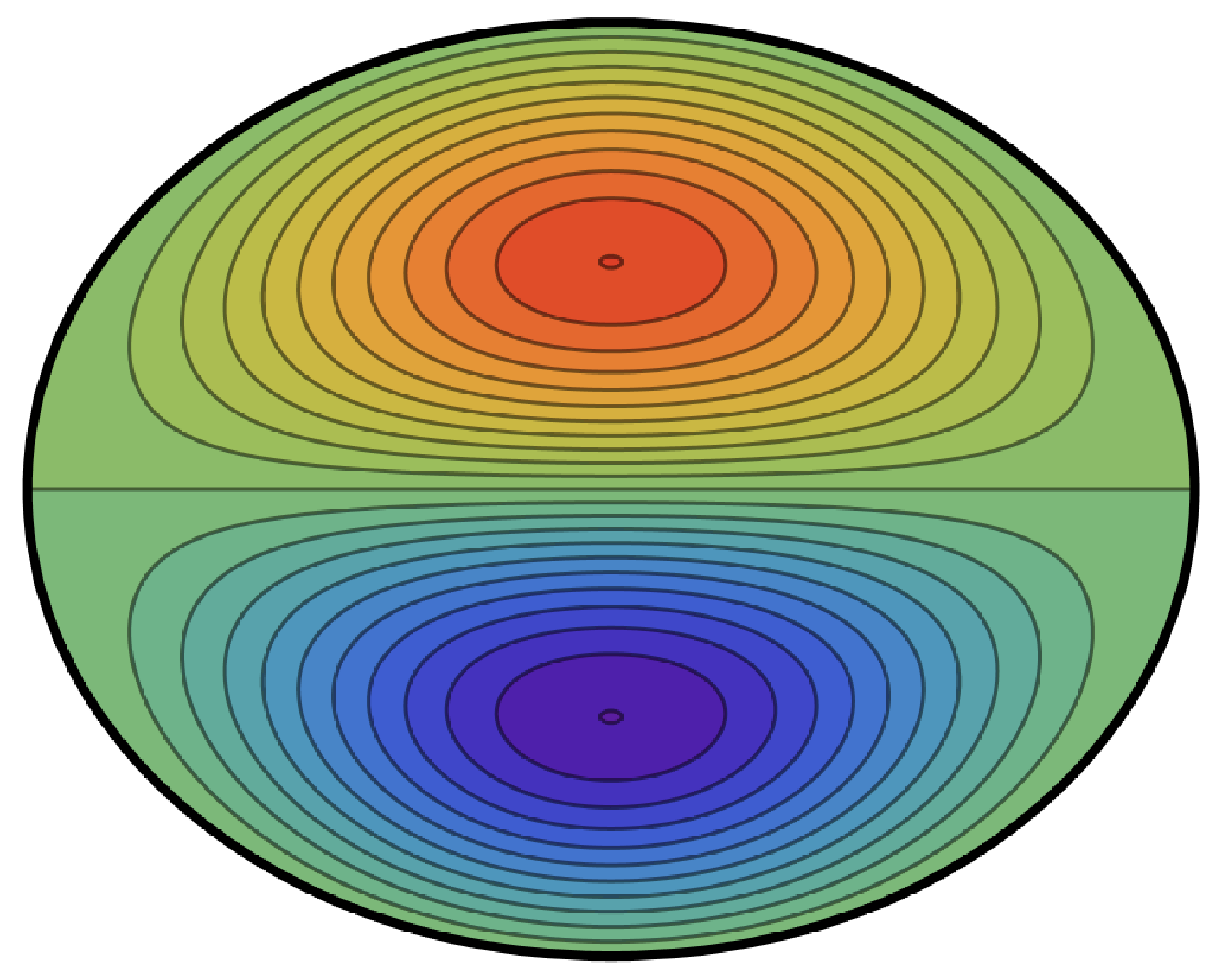}
		\caption{Plot of the normalized wavefunction from Eq. (5) for the quantum elliptical box with $m=0, n=0$, eccentricity $e=0.60$, and characteristic value $q_{mn}=0.9736$.}
		\label{EO_00_0.6}
	\end{figure}
	
	\begin{figure}[H]
		\centering
		\includegraphics[width=0.7\columnwidth]{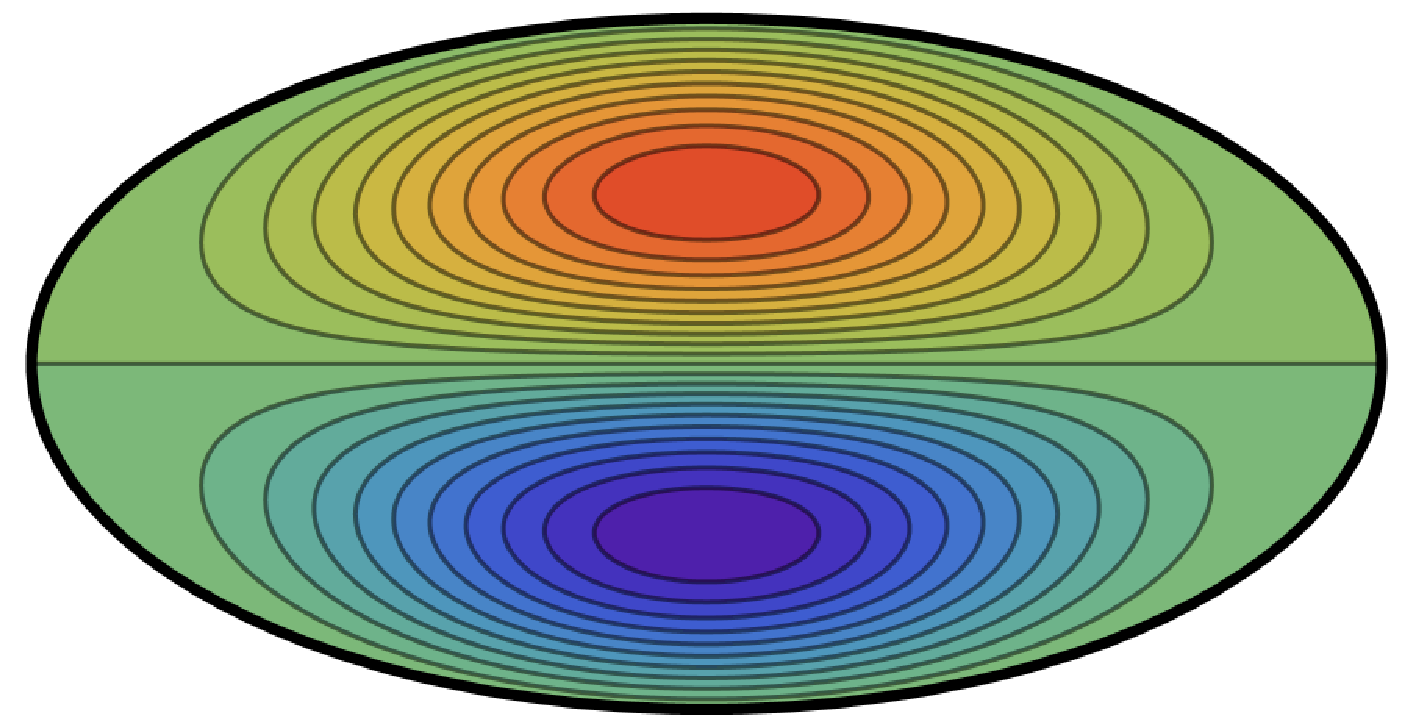}
		\caption{Plot of the normalized wavefunction from Eq. (5) for the quantum elliptical box with $m=0, n=0$, eccentricity $e=0.859$, and characteristic value $q_{mn}=4.1493$.}
		\label{EO_00_0.859}
	\end{figure}
	
	\begin{figure}[H]
		\centering
		\includegraphics[width=0.7\columnwidth]{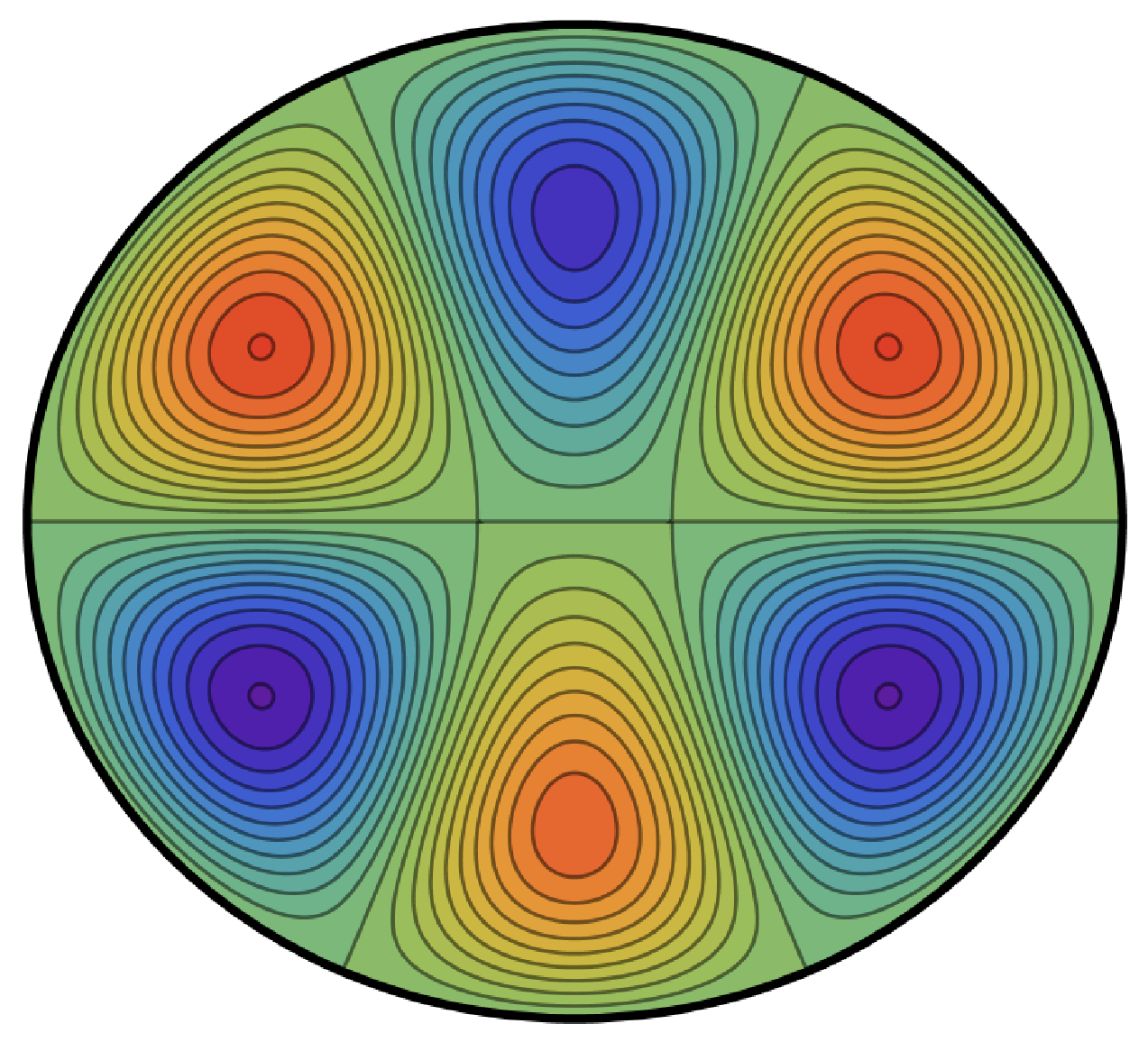}
		\caption{Plot of the normalized wavefunction from Eq. (5) for the quantum elliptical box with $m=1, n=2$, eccentricity $e=0.419$, and characteristic value $q_{mn}=0.9786$.}
		\label{EO_12_0.419}
	\end{figure}
	
	\begin{figure}[H]
		\centering
		\includegraphics[width=0.7\columnwidth]{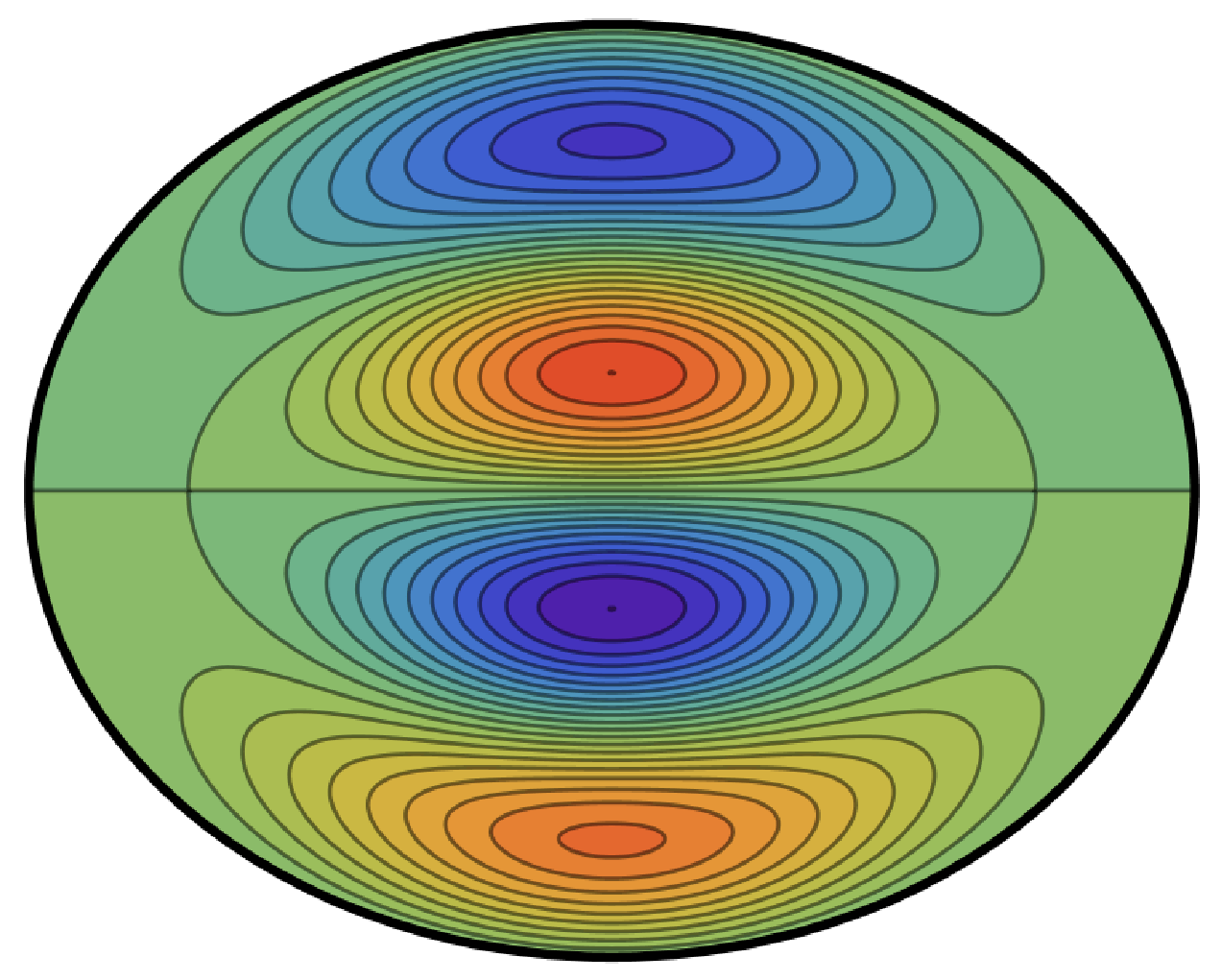}
		\caption{Plot of the normalized wavefunction from Eq. (5) for the quantum elliptical box with $m=1, n=2$, eccentricity $e=0.60$, and characteristic value $q_{mn}=3.2258$.}
		\label{EO_12_0.6}
	\end{figure}
	
	\begin{figure}[H]
		\centering
		\includegraphics[width=0.7\columnwidth]{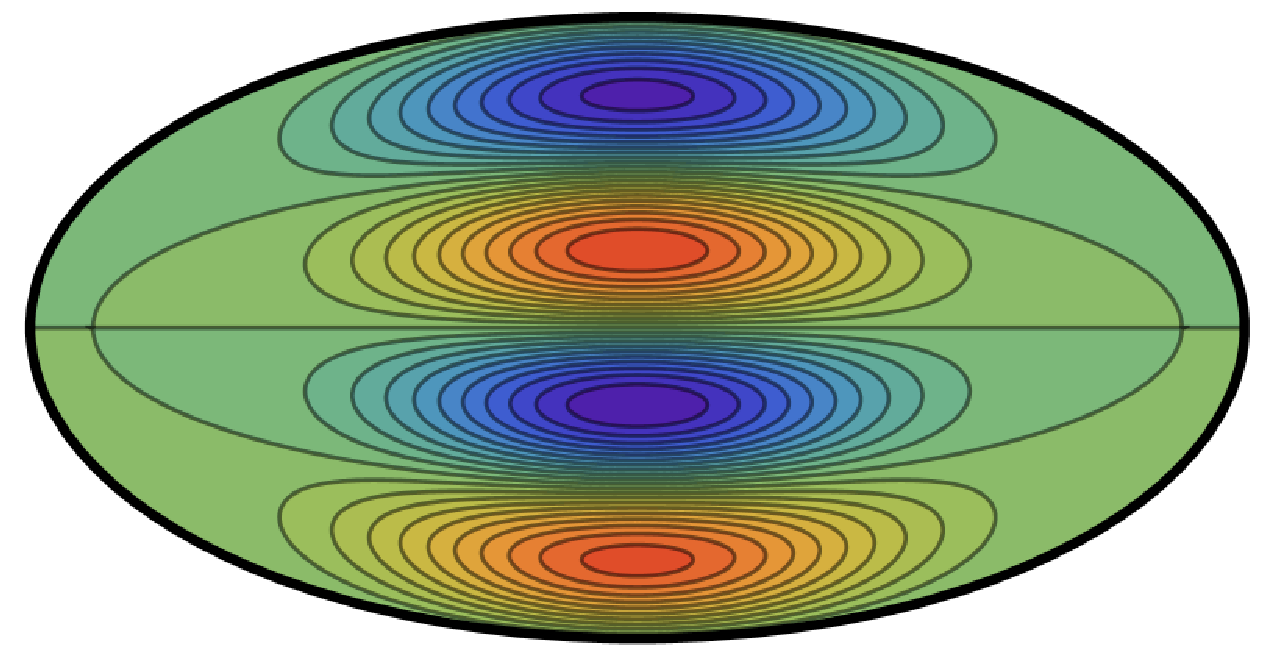}
		\caption{Plot of the normalized wavefunction from Eq. (5) for the quantum elliptical box with $m=1, n=2$, eccentricity $e=0.859$, and characteristic value $q_{mn}=15.1567$.}
		\label{EO_12_0.859}
	\end{figure}
	
	\begin{figure}[H]
		\centering
		\includegraphics[width=0.7\columnwidth]{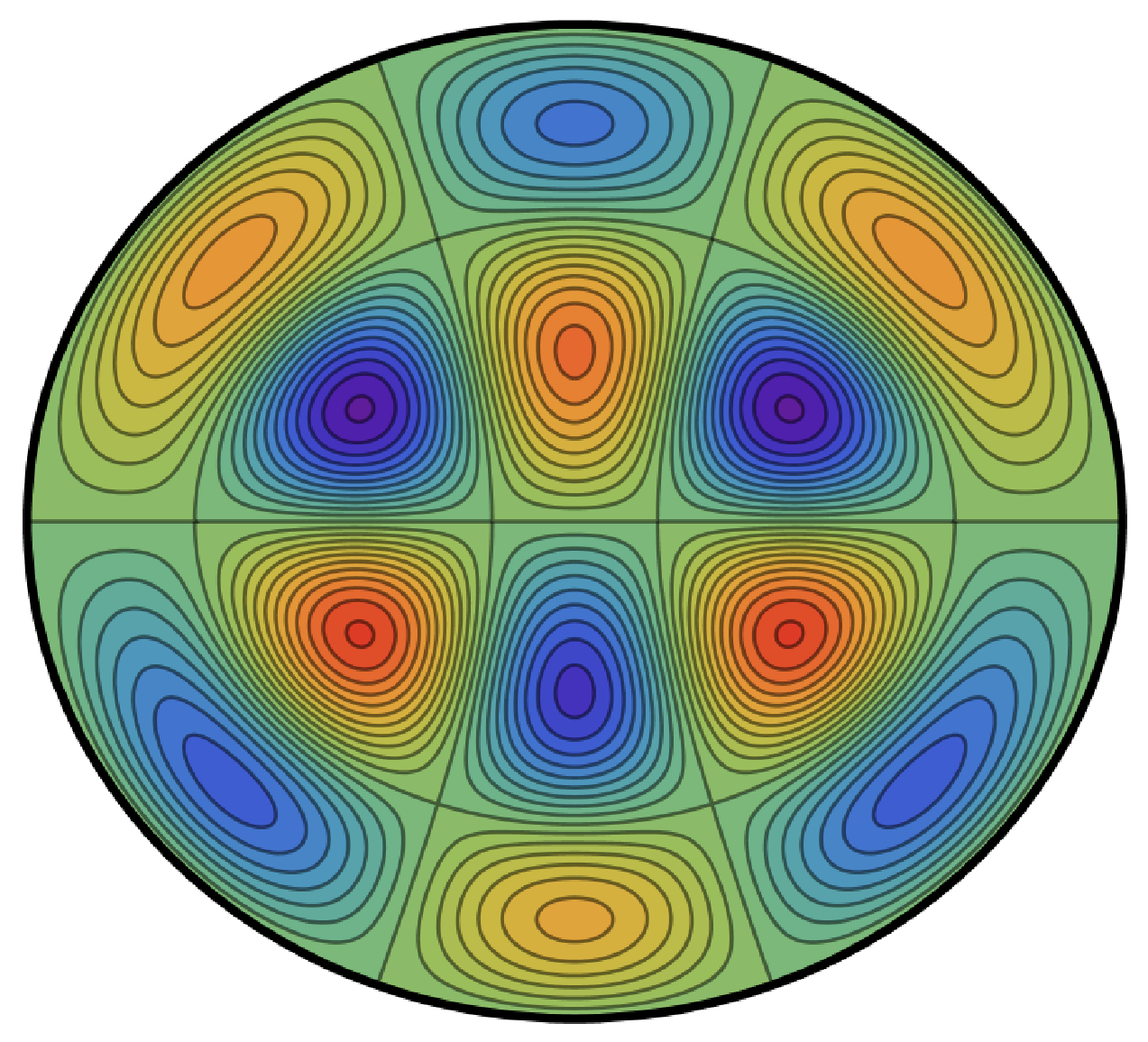}
		\caption{Plot of the normalized wavefunction from Eq. (5) for the quantum elliptical box with $m=2, n=2$, eccentricity $e=0.419$, and characteristic value $q_{mn}=2.2927$.}
		\label{EO_22_0.419}
	\end{figure}
	
	\begin{figure}[H]
		\centering
		\includegraphics[width=0.7\columnwidth]{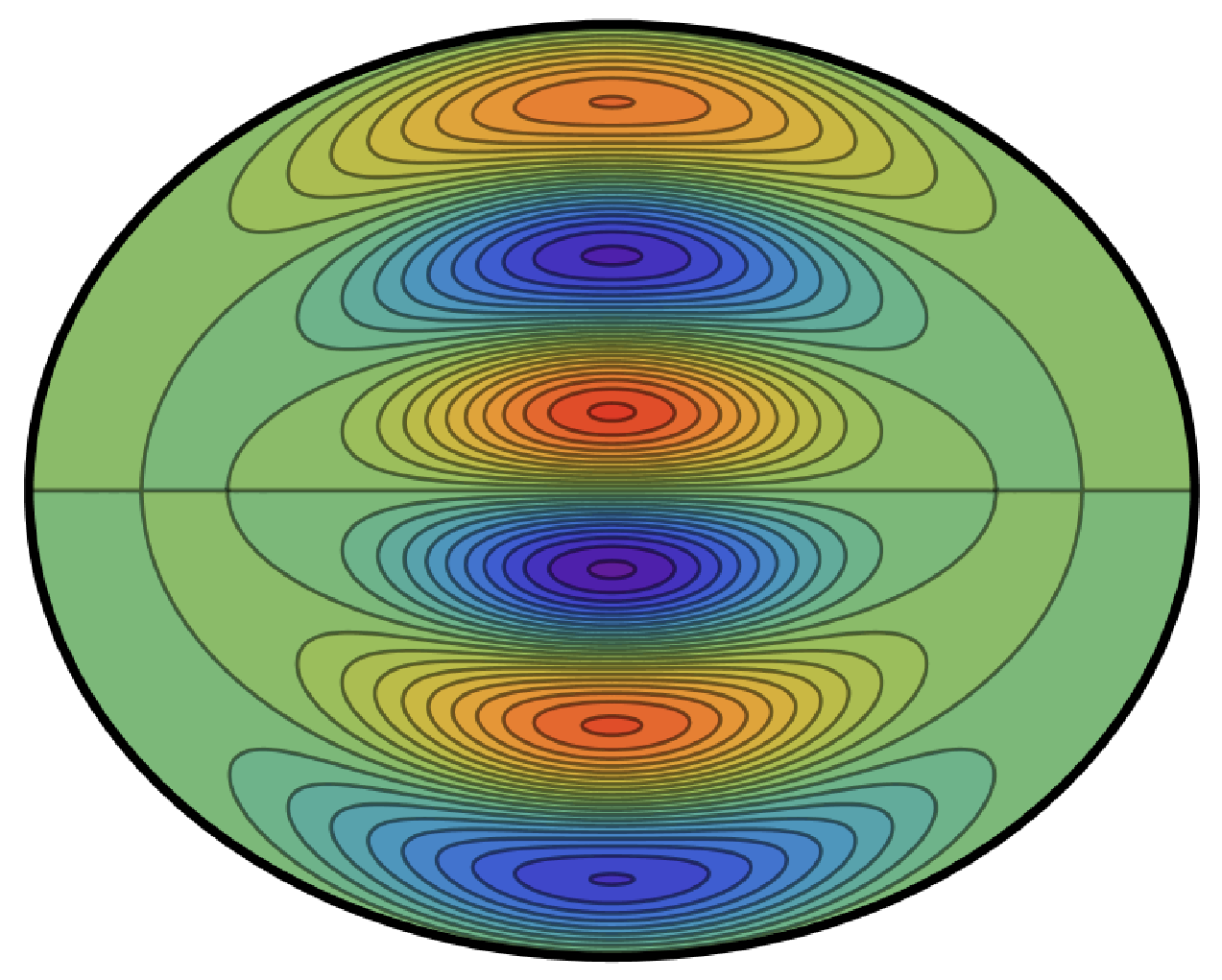}
		\caption{Plot of the normalized wavefunction from Eq. (5) for the quantum elliptical box with $m=2, n=2$, eccentricity $e=0.60$, and characteristic value $q_{mn}=6.8996$.}
		\label{EO_22_0.6}
	\end{figure}
	
	\begin{figure}[H]
		\centering
		\includegraphics[width=0.7\columnwidth]{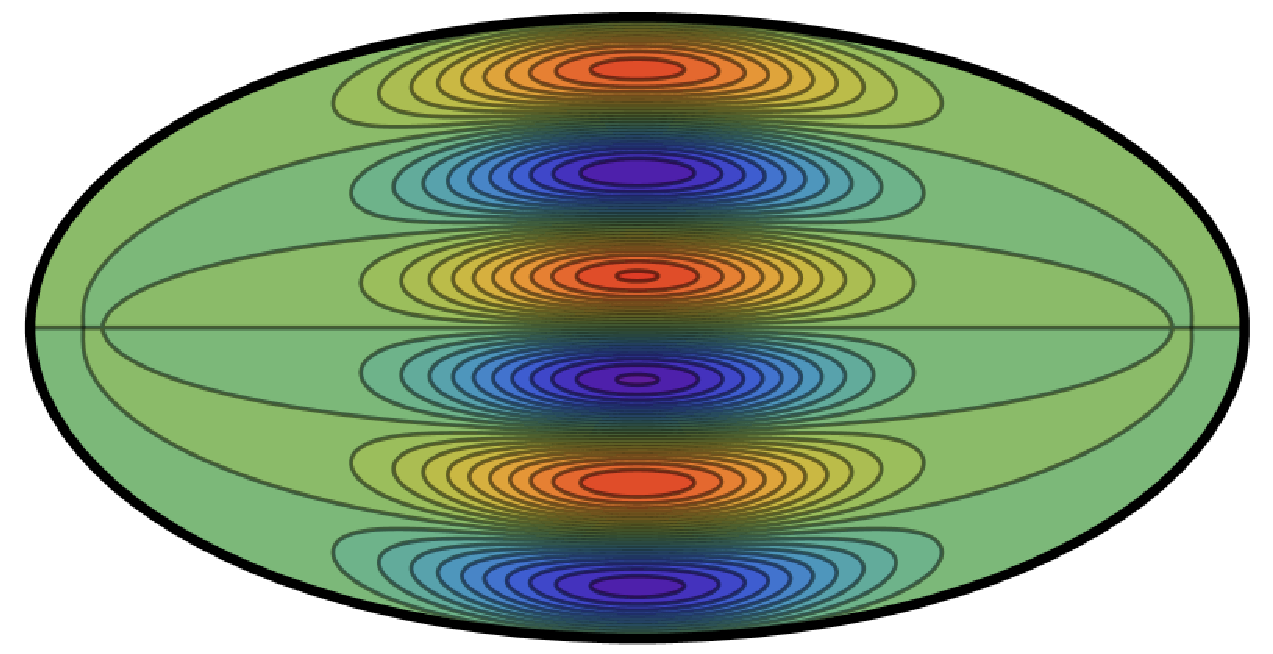}
		\caption{Plot of the normalized wavefunction from Eq. (5) for the quantum elliptical box with $m=2, n=2$, eccentricity $e=0.859$, and characteristic value $q_{mn}=33.1142$.}
		\label{EO_22_0.859}
	\end{figure}
	
	\begin{figure}[H]
		\centering
		\includegraphics[width=0.7\columnwidth]{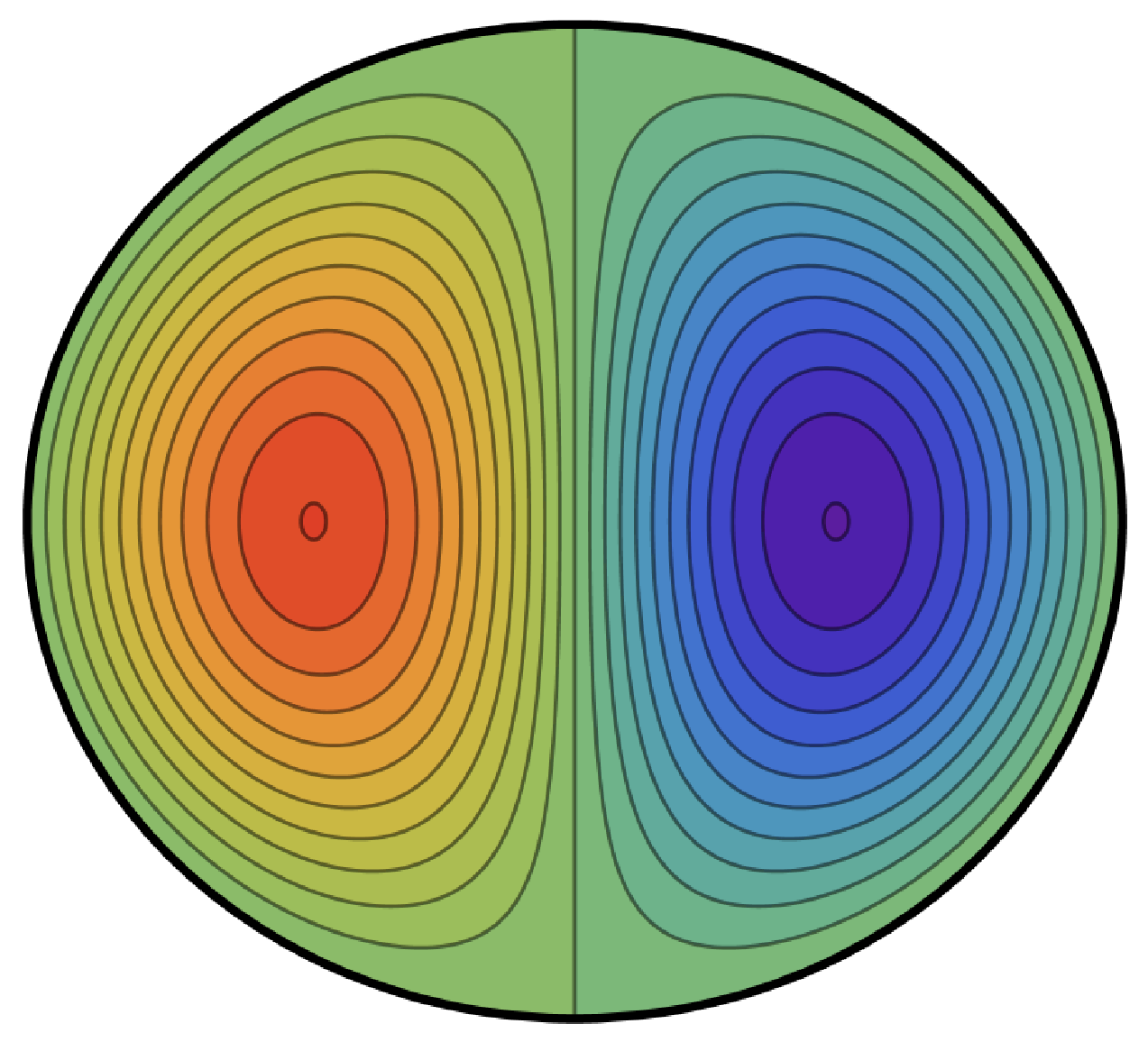}
		\caption{Plot of the normalized wavefunction from Eq. (6) for the quantum elliptical box with $m=0, n=0$, eccentricity $e=0.419$, and characteristic value $q_{mn}=0.3392$.}
		\label{OE_00_0.419}
	\end{figure}
	
	\begin{figure}[H]
		\centering
		\includegraphics[width=0.7\columnwidth]{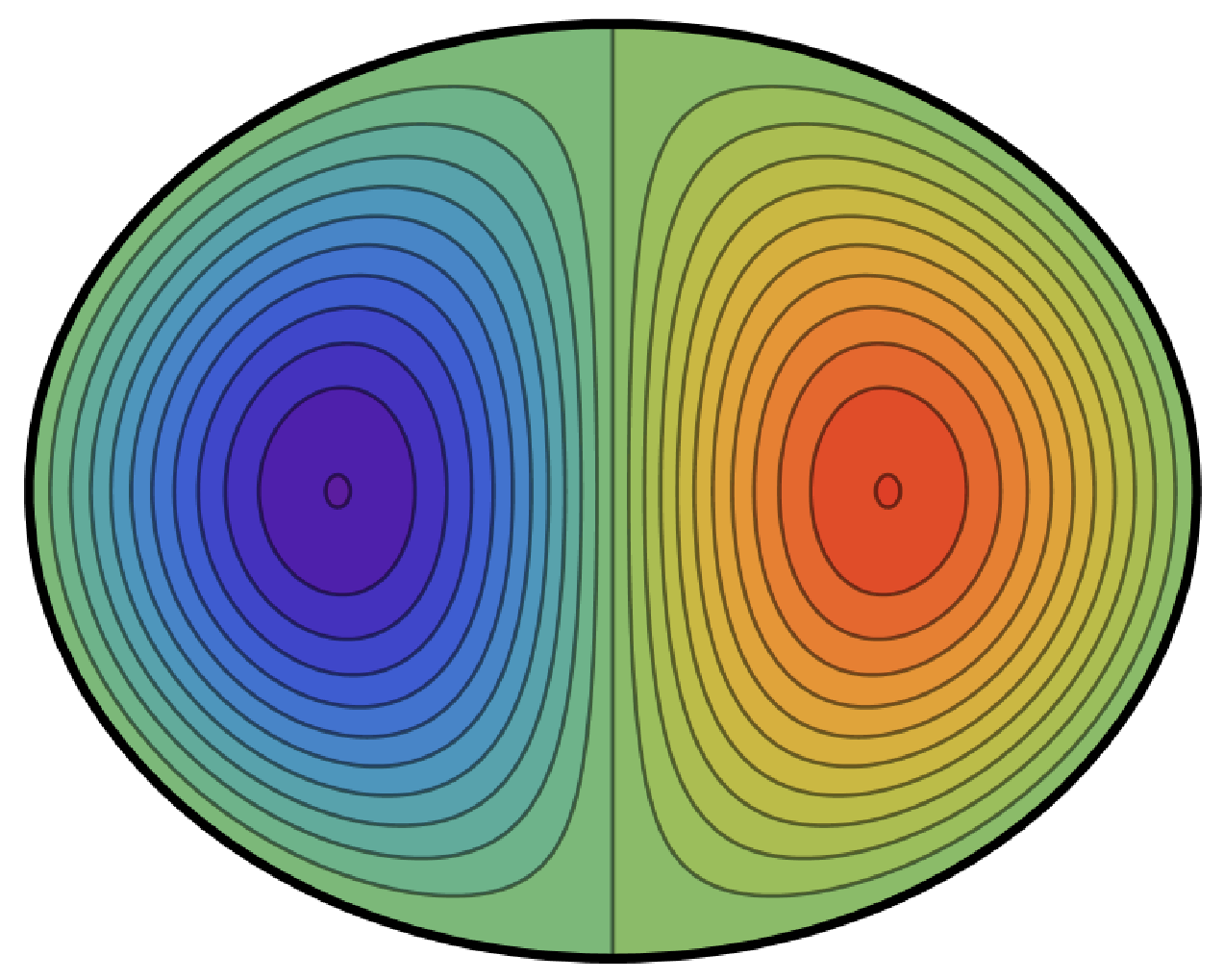}
		\caption{Plot of the normalized wavefunction from Eq. (6) for the quantum elliptical box with $m=0, n=0$, eccentricity $e=0.60$, and characteristic value $q_{mn}=0.7520$.}
		\label{OE_00_0.6}
	\end{figure}
	
	\begin{figure}[H]
		\centering
		\includegraphics[width=0.7\columnwidth]{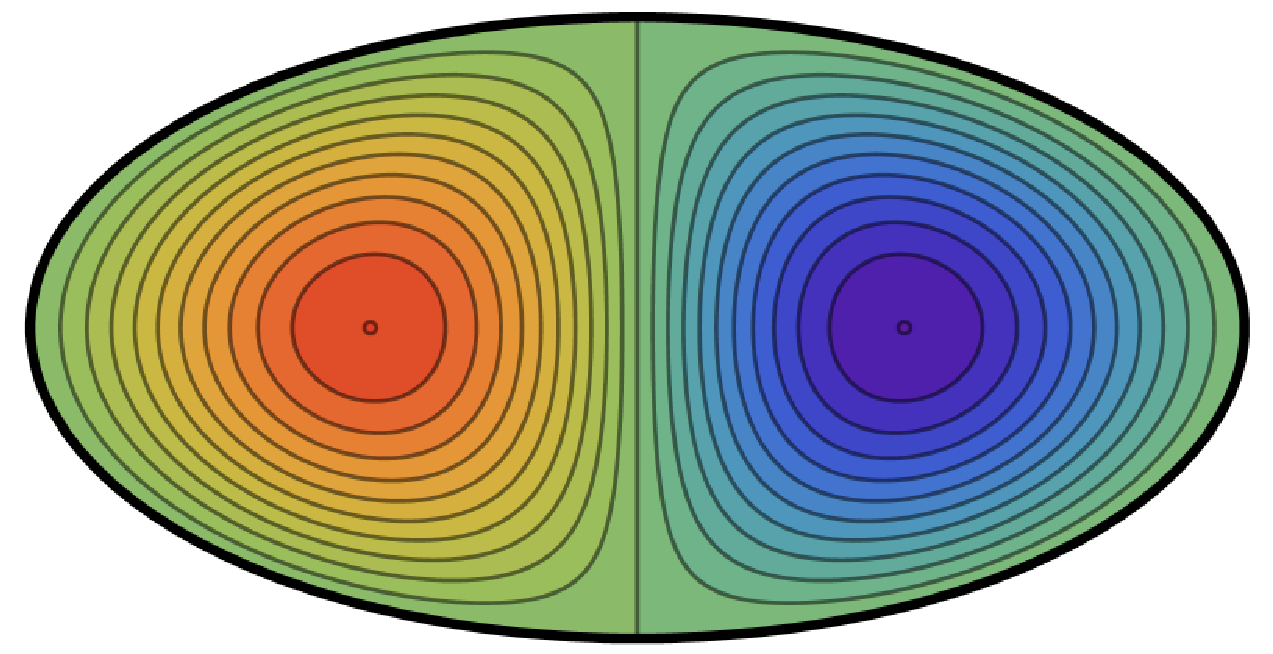}
		\caption{Plot of the normalized wavefunction from Eq. (6) for the quantum elliptical box with $m=0, n=0$, eccentricity $e=0.859$, and characteristic value $q_{mn}=2.2579$.}
		\label{OE_00_0.859}
	\end{figure}
	
	\begin{figure}[H]
		\centering
		\includegraphics[width=0.7\columnwidth]{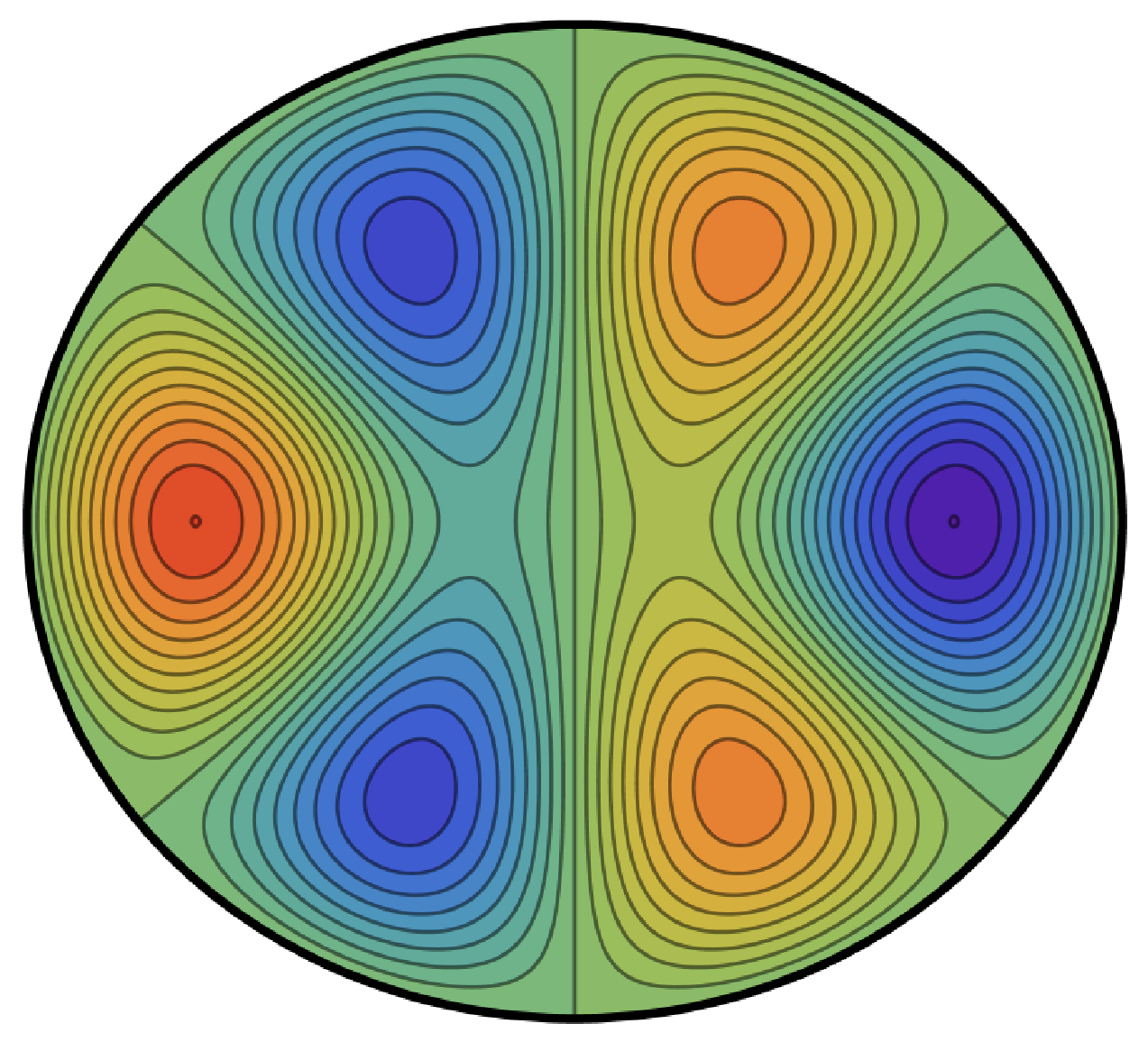}
		\caption{Plot of the normalized wavefunction from Eq. (6) for the quantum elliptical box with $m=1, n=2$, eccentricity $e=0.419$, and characteristic value $q_{mn}=0.9727$.}
		\label{OE_12_0.419}
	\end{figure}
	
	\begin{figure}[H]
		\centering
		\includegraphics[width=0.7\columnwidth]{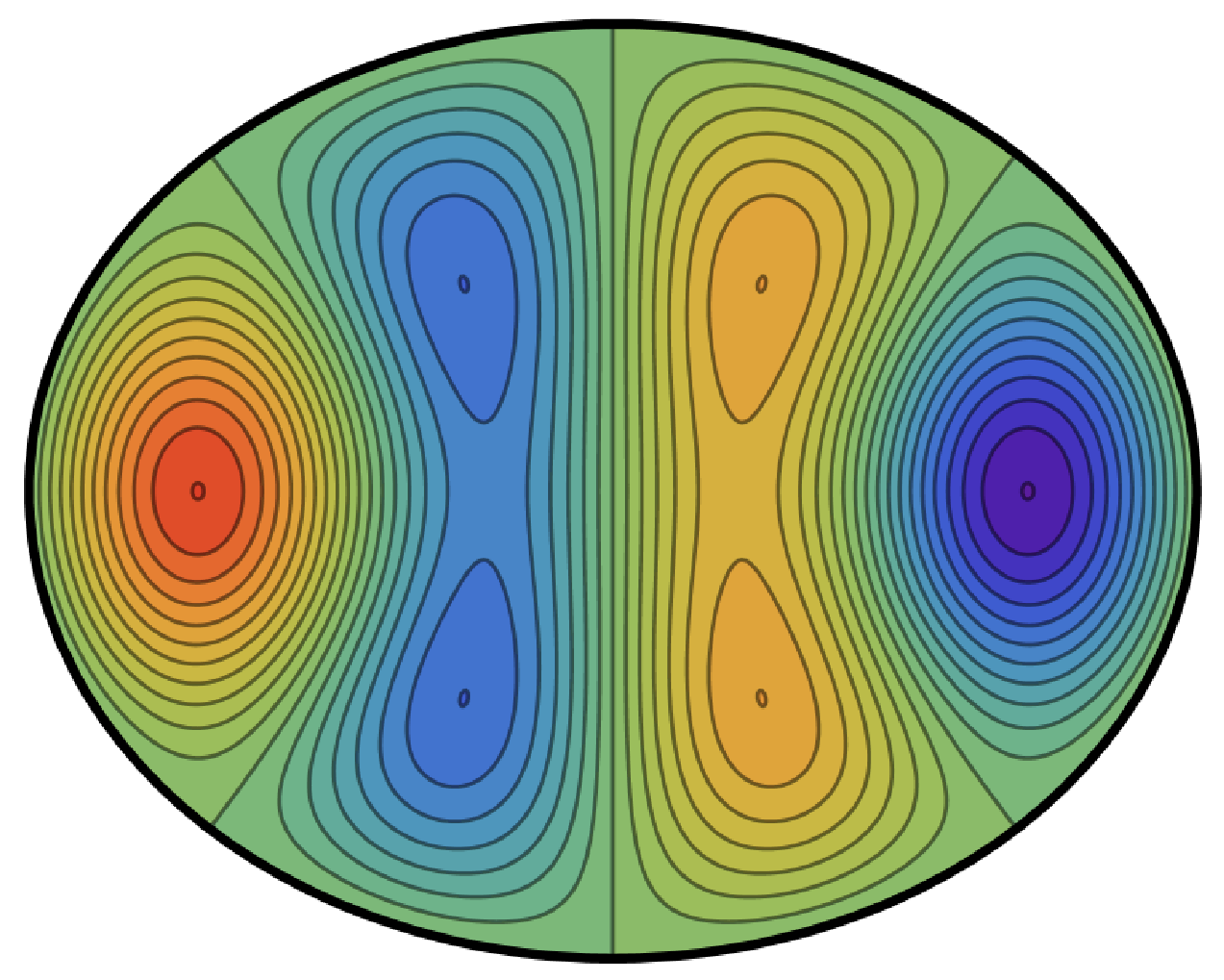}
		\caption{Plot of the normalized wavefunction from Eq. (6) for the quantum elliptical box with $m=1, n=2$, eccentricity $e=0.60$, and characteristic value $q_{mn}=2.1468$.}
		\label{OE_12_0.6}
	\end{figure}
	
	\begin{figure}[H]
		\centering
		\includegraphics[width=0.7\columnwidth]{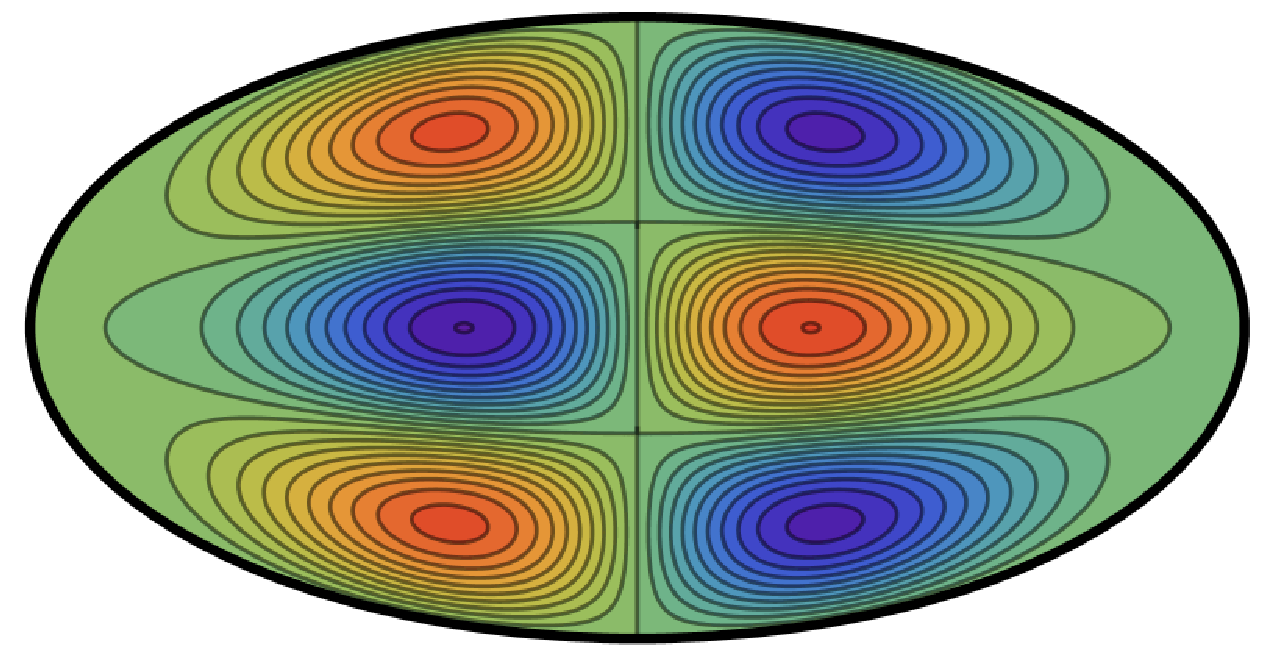}
		\caption{Plot of the normalized wavefunction from Eq. (6) for the quantum elliptical box with $m=1, n=2$, eccentricity $e=0.859$, and characteristic value $q_{mn}=10.8864$.}
		\label{OE_12_0.859}
	\end{figure}
	
	\begin{figure}[H]
		\centering
		\includegraphics[width=0.7\columnwidth]{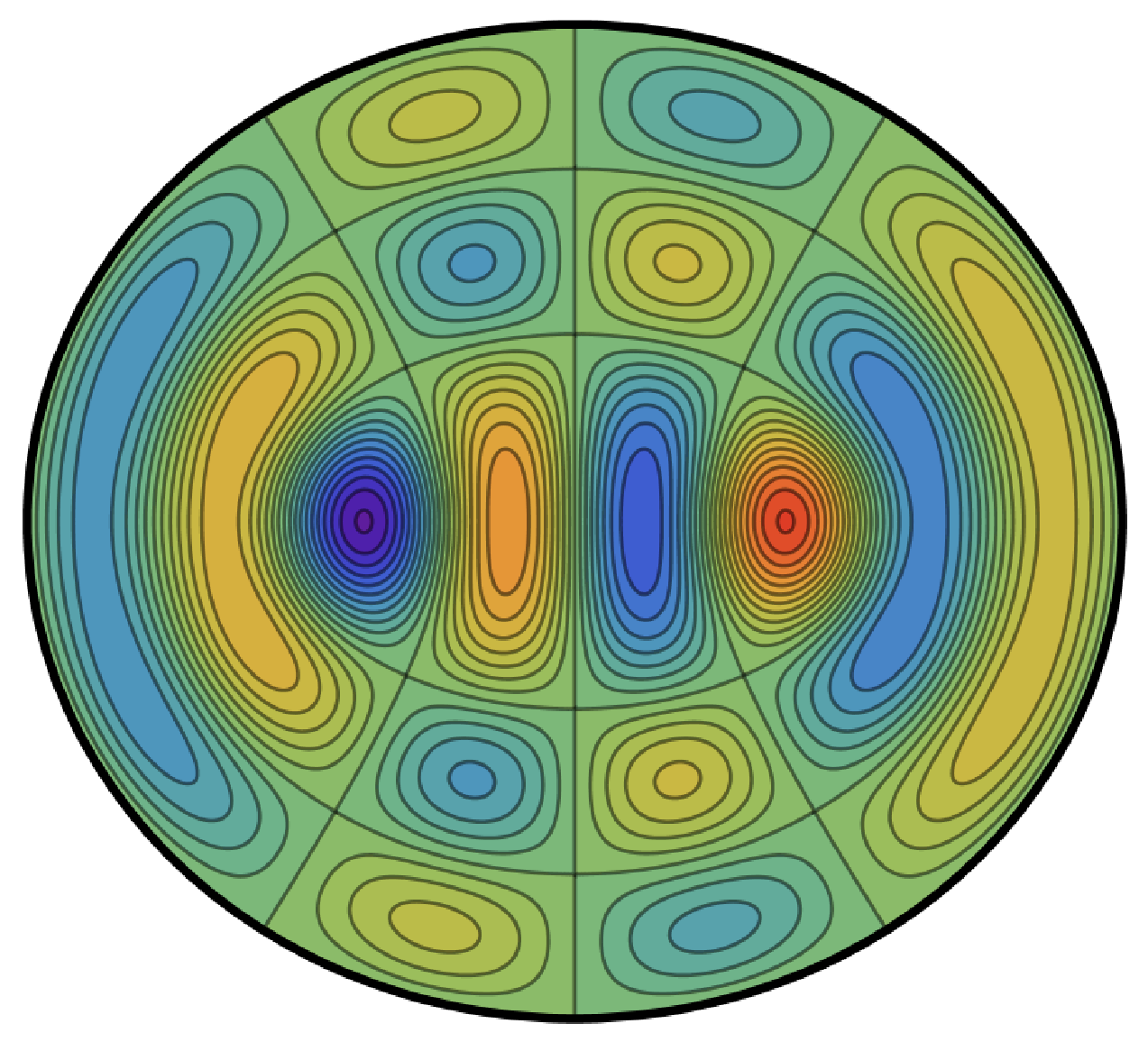}
		\caption{Plot of the normalized wavefunction from Eq. (6) for the quantum elliptical box with $m=3, n=4$, eccentricity $e=0.419$, and characteristic value $q_{mn}=3.9590$.}
		\label{OE_34_0.419}
	\end{figure}
	
	\begin{figure}[H]
		\centering
		\includegraphics[width=0.7\columnwidth]{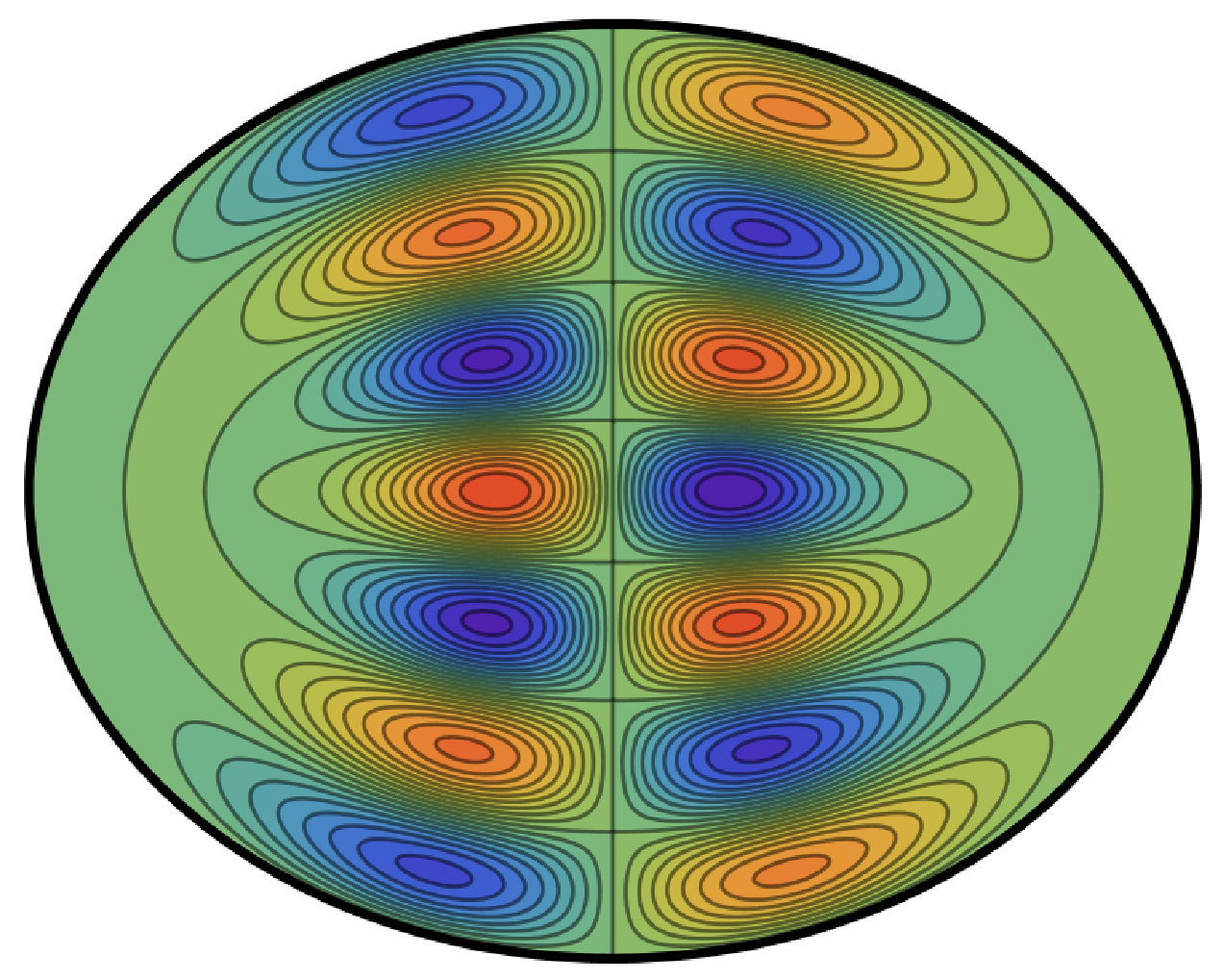}
		\caption{Plot of the normalized wavefunction from Eq. (6) for the quantum elliptical box with $m=3, n=4$, eccentricity $e=0.60$, and characteristic value $q_{mn}=10.8635$.}
		\label{OE_34_0.6}
	\end{figure}
	
	\begin{figure}[H]
		\centering
		\includegraphics[width=0.7\columnwidth]{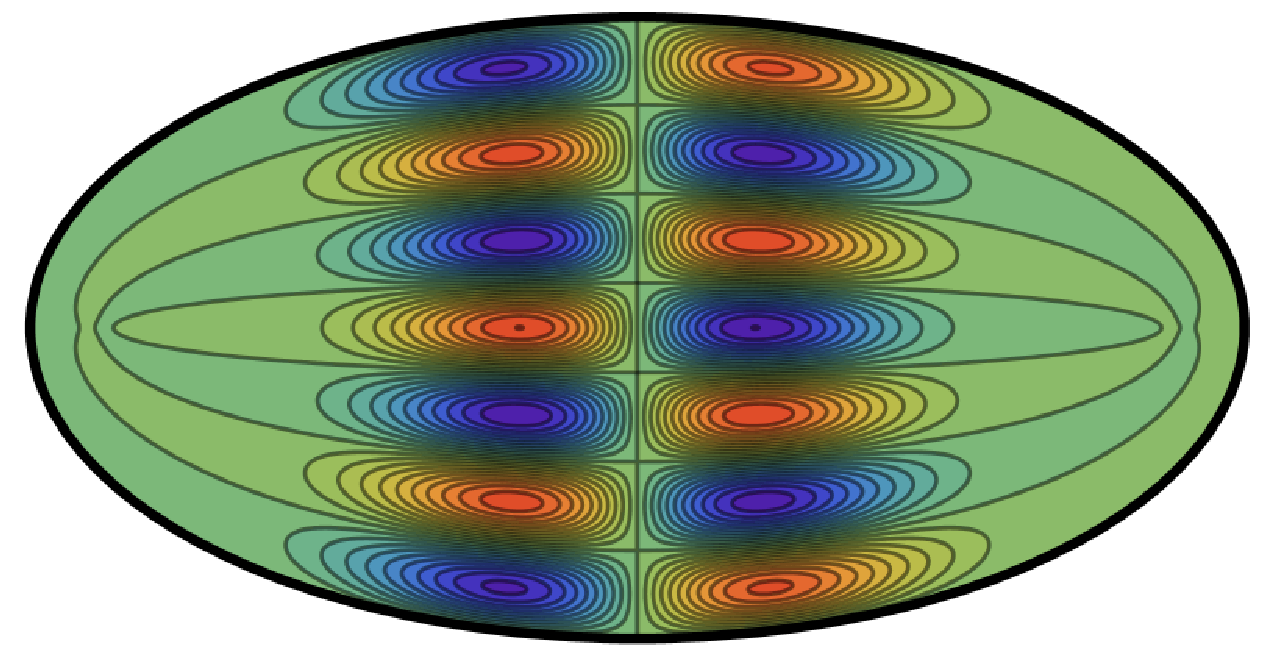}
		\caption{Plot of the normalized wavefunction from Eq. (6) for the quantum elliptical box with $m=3, n=4$, eccentricity $e=0.859$, and characteristic value $q_{mn}=49.1638$.}
		\label{OE_34_0.859}
	\end{figure}
	
	\begin{figure}[H]
		\centering
		\includegraphics[width=0.7\columnwidth]{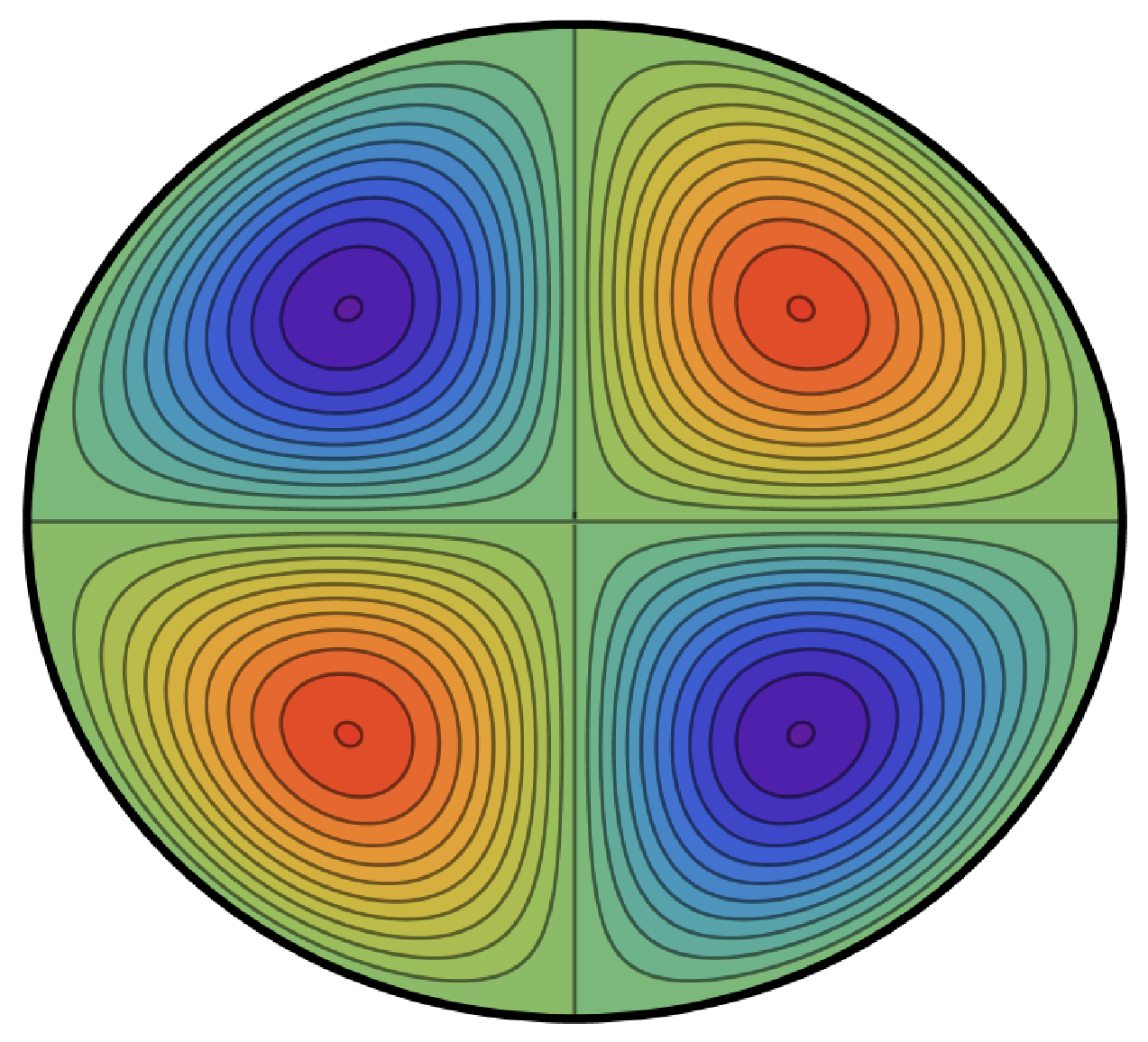}
		\caption{Plot of the normalized wavefunction from Eq. (7) for the quantum elliptical box with $m=0, n=0$, eccentricity $e=0.419$, and characteristic value $q_{mn}=0.6400$.}
		\label{OO_00_0.419}
	\end{figure}
	
	\begin{figure}[H]
		\centering
		\includegraphics[width=0.7\columnwidth]{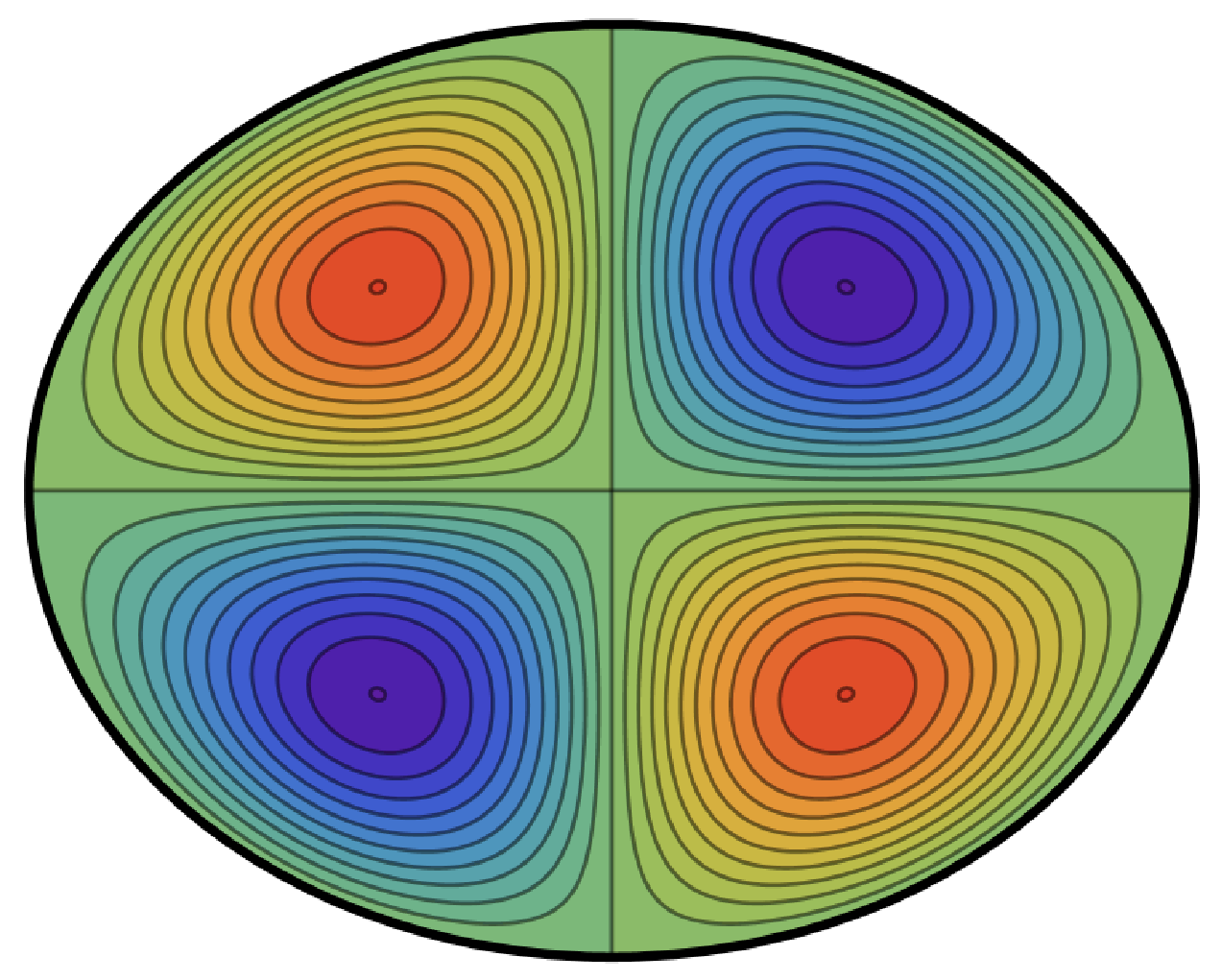}
		\caption{Plot of the normalized wavefunction from Eq. (7) for the quantum elliptical box with $m=0, n=0$, eccentricity $e=0.60$, and characteristic value $q_{mn}=1.5150$.}
		\label{OO_00_0.6}
	\end{figure}
	
	\begin{figure}[H]
		\centering
		\includegraphics[width=0.7\columnwidth]{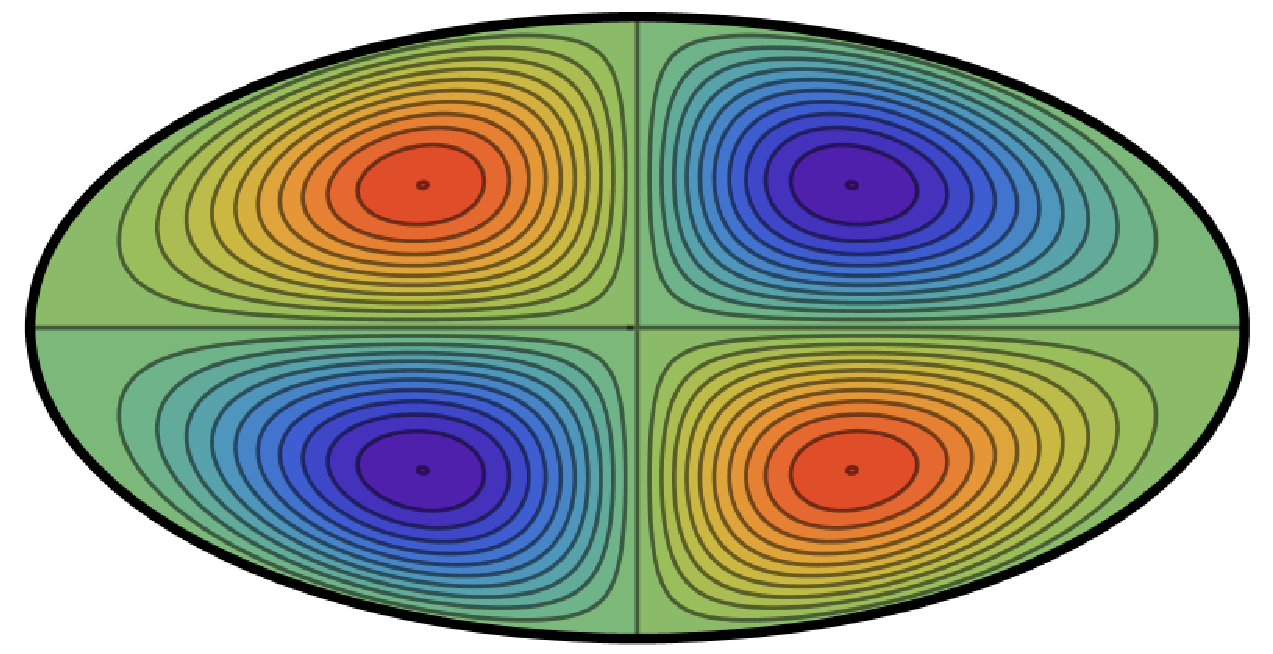}
		\caption{Plot of the normalized wavefunction from Eq. (7) for the quantum elliptical box with $m=0, n=0$, eccentricity $e=0.859$, and characteristic value $q_{mn}=5.6701$.}
		\label{OO_00_0.859}
	\end{figure}
	
	\begin{figure}[H]
		\centering
		\includegraphics[width=0.7\columnwidth]{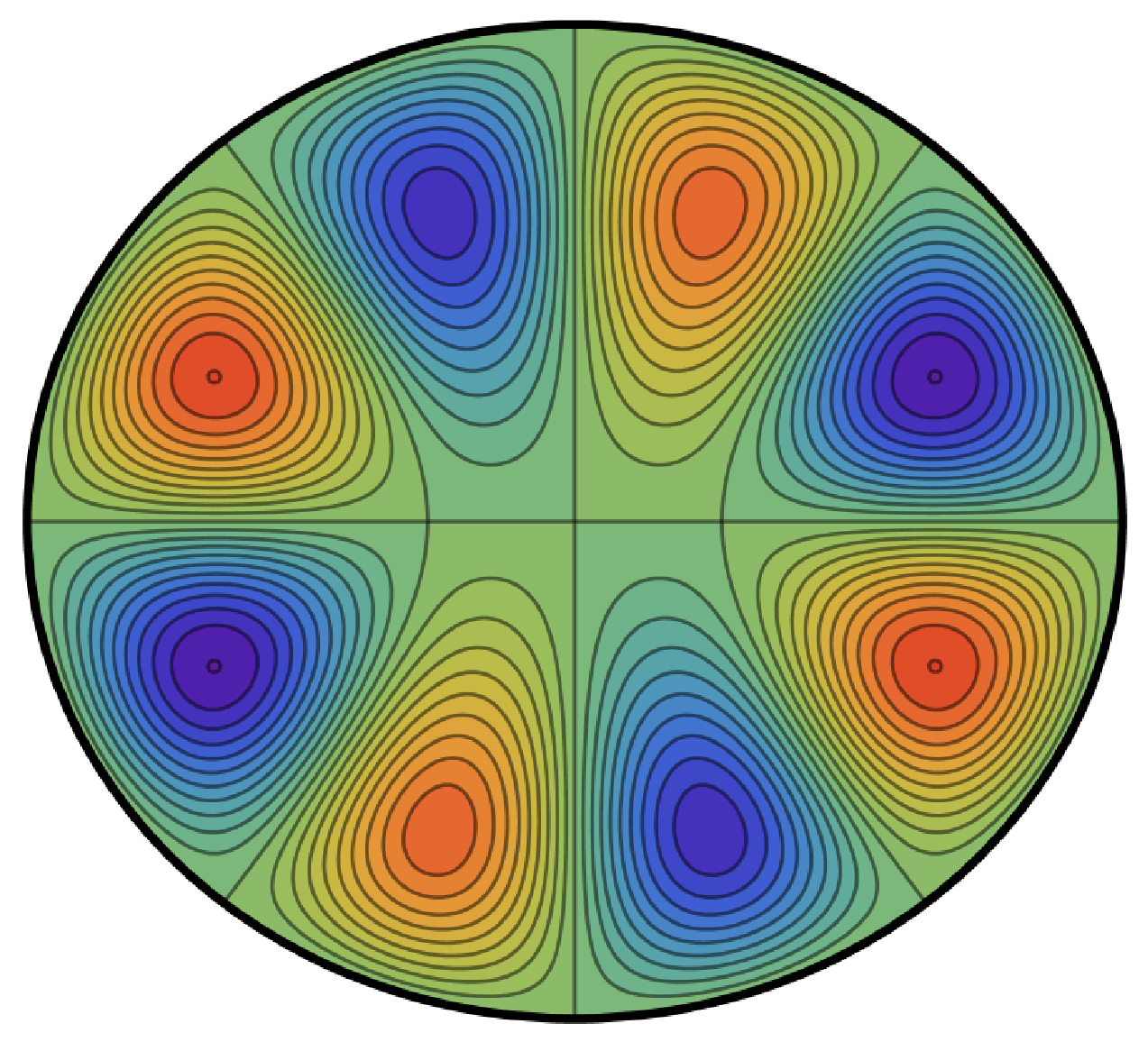}
		\caption{Plot of the normalized wavefunction from Eq. (7) for the quantum elliptical box with $m=1, n=2$, eccentricity $e=0.419$, and characteristic value $q_{mn}=1.3829$.}
		\label{OO_12_0.419}
	\end{figure}
	
	\begin{figure}[H]
		\centering
		\includegraphics[width=0.7\columnwidth]{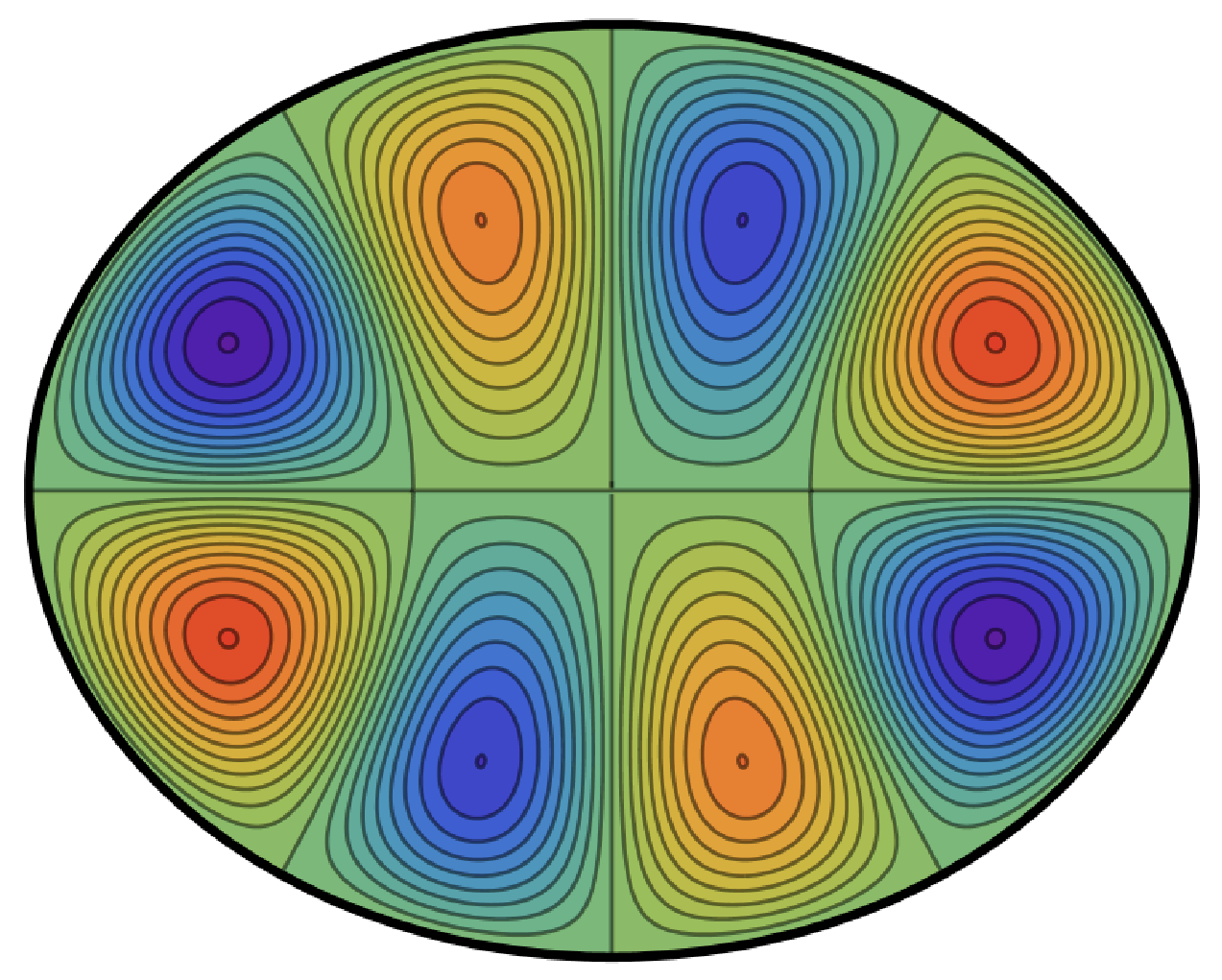}
		\caption{Plot of the normalized wavefunction from Eq. (7) for the quantum elliptical box with $m=1, n=2$, eccentricity $e=0.60$, and characteristic value $q_{mn}=3.1537$.}
		\label{OO_12_0.6}
	\end{figure}
	
	\begin{figure}[H]
		\centering
		\includegraphics[width=0.7\columnwidth]{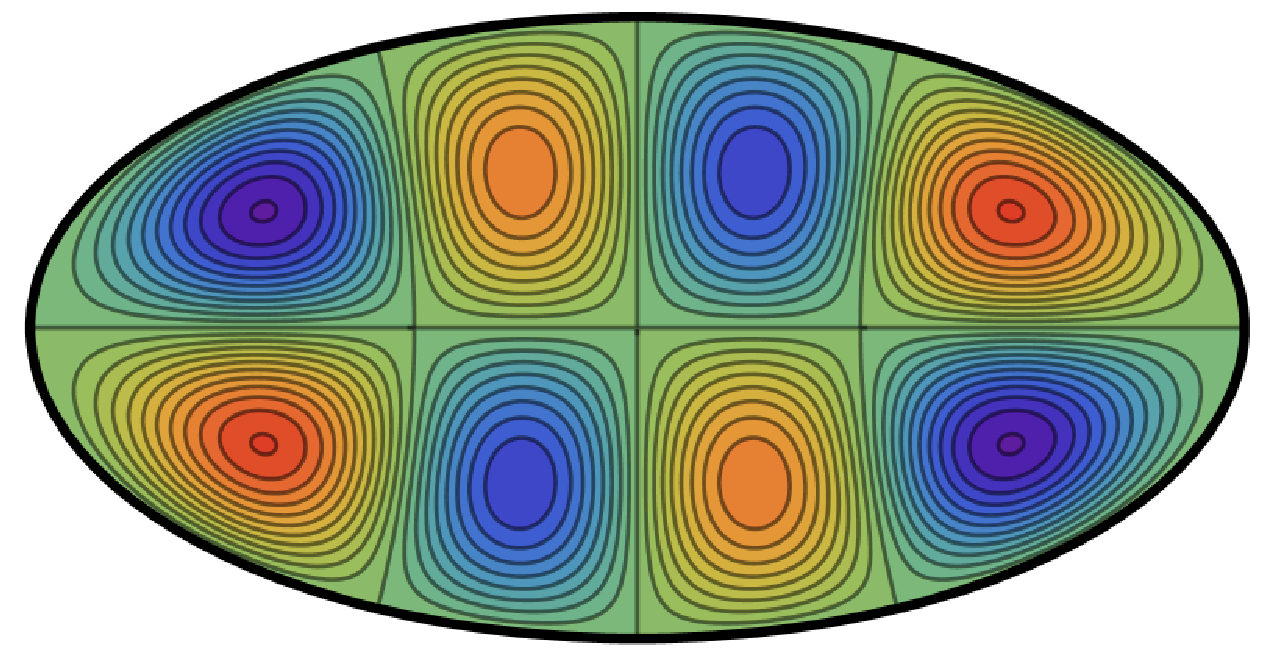}
		\caption{Plot of the normalized wavefunction from Eq. (7) for the quantum elliptical box with $m=1, n=2$, eccentricity $e=0.859$, and characteristic value $q_{mn}=9.7412$.}
		\label{OO_12_0.859}
	\end{figure}
	
	\begin{figure}[H]
		\centering
		\includegraphics[width=0.7\columnwidth]{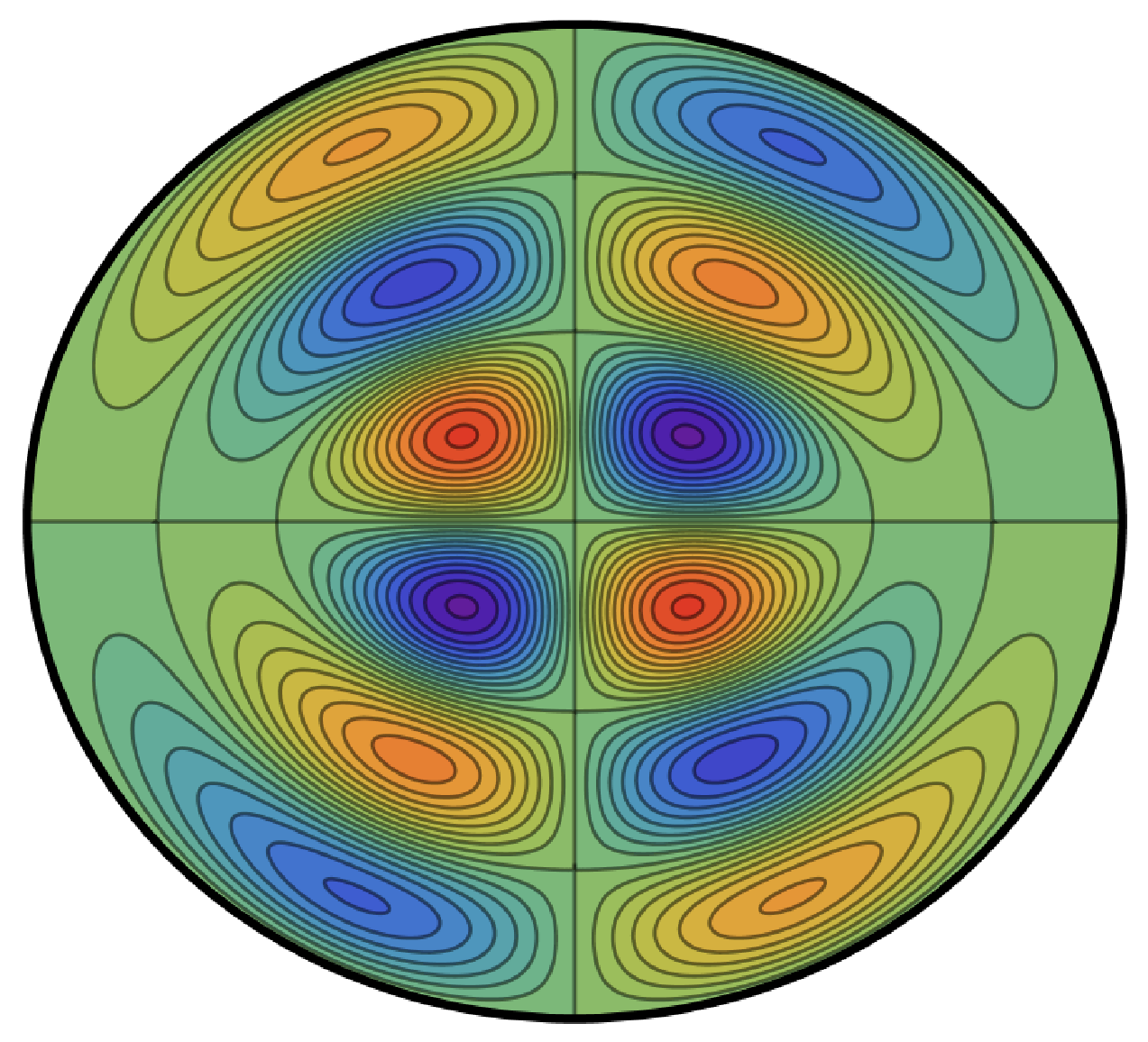}
		\caption{Plot of the normalized wavefunction from Eq. (7) for the quantum elliptical box with $m=2, n=2$, eccentricity $e=0.419$, and characteristic value $q_{mn}=3.3360$.}
		\label{OO_22_0.419}
	\end{figure}
	
	\begin{figure}[H]
		\centering
		\includegraphics[width=0.7\columnwidth]{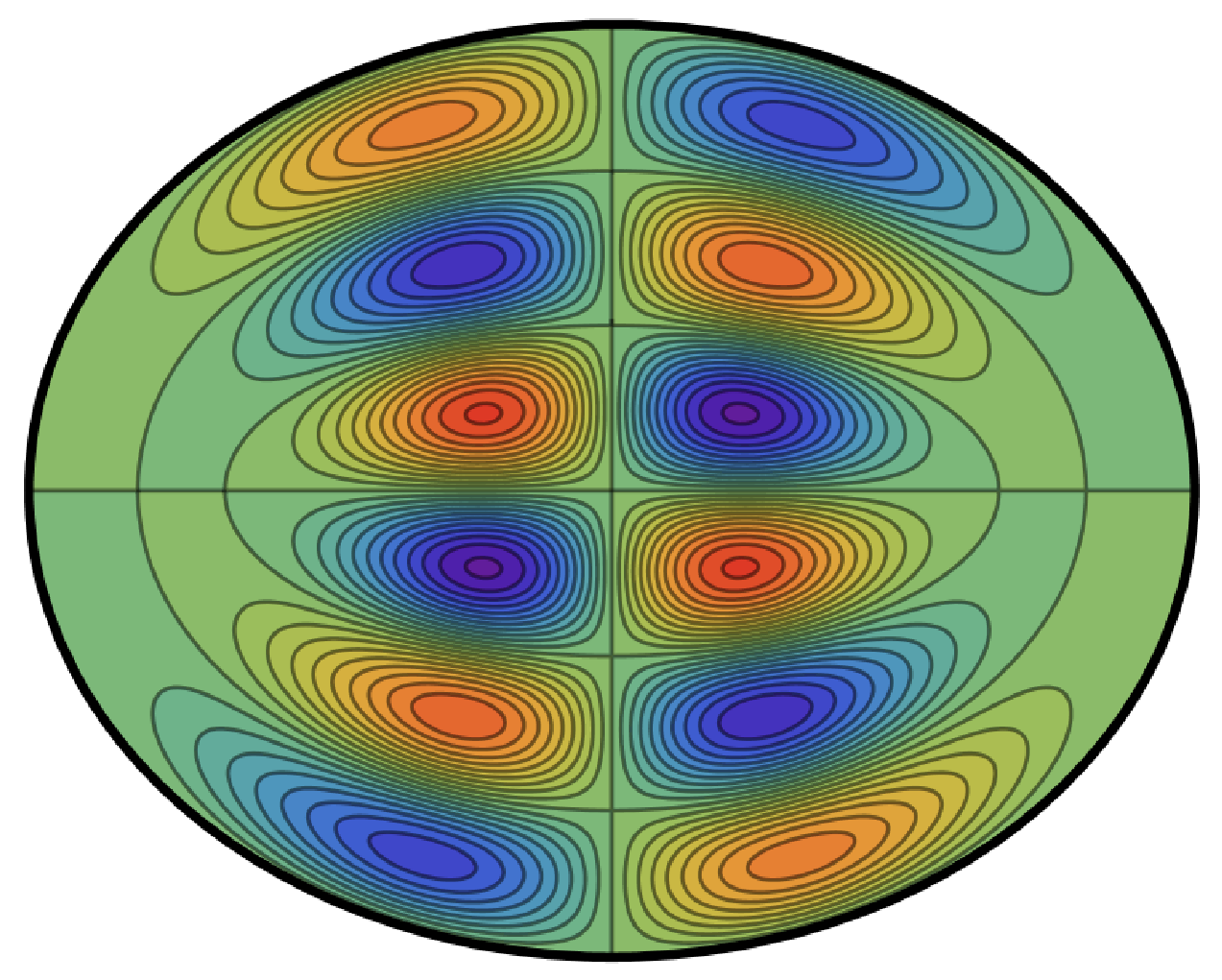}
		\caption{Plot of the normalized wavefunction from Eq. (7) for the quantum elliptical box with $m=2, n=2$, eccentricity $e=0.60$, and characteristic value $q_{mn}=8.3022$.}
		\label{OO_22_0.6}
	\end{figure}
	
	\begin{figure}[H]
		\centering
		\includegraphics[width=0.7\columnwidth]{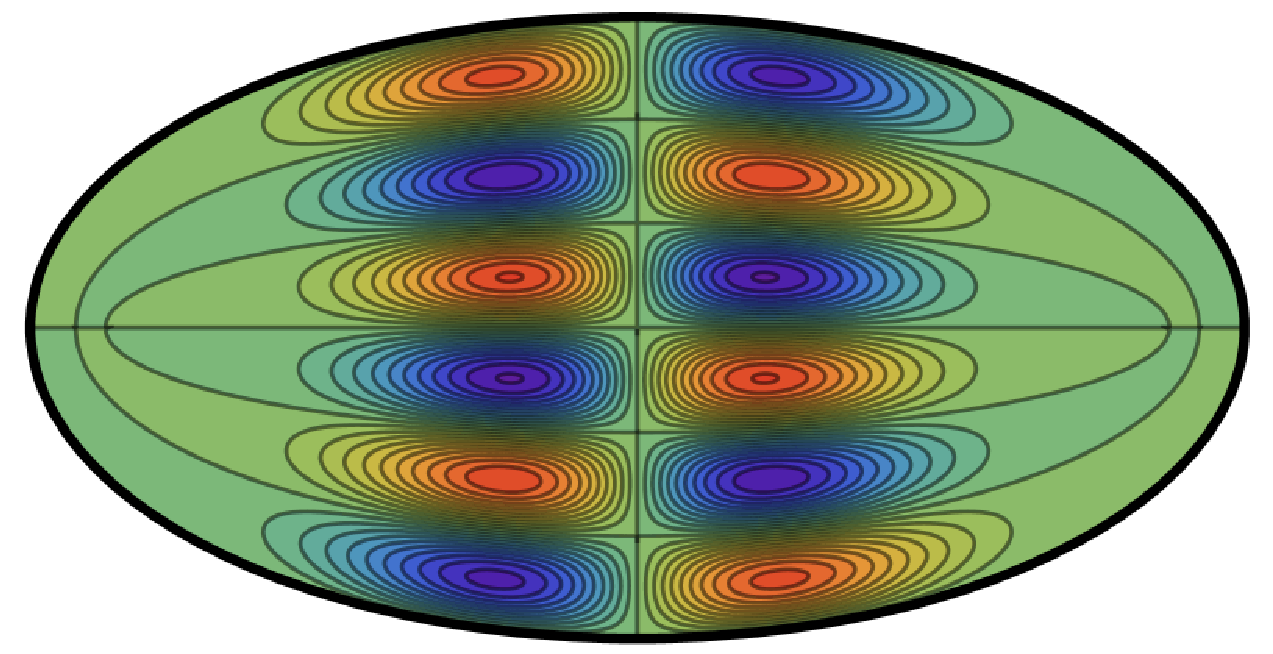}
		\caption{Plot of the normalized wavefunction from Eq. (7) for the quantum elliptical box with $m=2, n=2$, eccentricity $e=0.859$, and characteristic value $q_{mn}=36.9863$.}
		\label{OO_22_0.859}
	\end{figure}

	\section{Summary and Conclusions}
	Exact analytical solutions were found for the two-dimensional quantum elliptical box, for which a particle of mass $M$ obeying the time-independent Schr\"odinger wave equation without a potential has wavefunctions that vanish at the elliptical boundary under the Dirichlet boundary condition. 
	
	The visualizations presented in figs.~3--38 reveal that although the contours are smooth and single-valued, the elliptical geometry features some contours with what appear to be discontinuities in their derivatives. This distortion directly reflects the geometric scaling of the elliptical coordinate system when evaluating the wavefunctions.
	
	Interestingly, the eccentricity of these central interior ellipses tends to increase relative to the eccentricity of the overall boundary (denoted by the thick black line). This gradient is a strict geometric constraint on the confocal family. Because every member shares a fixed focal distance, an interior nodal ellipse satisfying $\mu_{\text{node}}<\mu_{\text{boundary}}$ always has an eccentricity that strictly exceeds that of the boundary. This progression aligns with the physical constraints of the system. As $e \rightarrow 1$, the innermost nodal lines are driven to collapse into the line segment spanning the foci, necessitating a strict inward increase in eccentricity across the nested interior ellipses [23]. In other words, the localized eccentricity must approach unity precisely where the wavefunction vanishes along the node. 
	
	The structural evolution of the wavefunctions becomes more complex as the eccentricity $e$ increases. In figs.~3--11, which plot the EE parity, the wavefunctions initially exhibit broadly distributed, symmetric lobes spread widely across the interior domain at lower eccentricities where $e=0.419$, which are clearly seen in figs.~4, 6, and 9. As $e$ increases systematically, these high-amplitude regions experience lateral compression along the minor axis, transitioning into an elongated profile aligned with the major axis when $e=0.859$, as seen in figs.~5, 8, and 11. For higher-order modes within this parity class, this systematic compression can be visualized as an inward squeezing or ``pinching" of the wavefunction lobes. In the case of figs.~6--8, this flattening drives the extremum regions toward the outer focal zones along the major axis. In figs.~9-–11, vertical compression forces the central lobe and its surrounding ring of symmetric lobes to reorganize into a vertical stack of horizontally elongated, alternating bands centered on and flanking the major axis. Notably, while figs.~3 and 4 display an inverted color scheme relative to fig.~5, this global phase flip represents the two physically equivalent gauge choices ($\pm 1$) for the sign of the normalized eigenstate, having no impact on the underlying nodal structures. 
	
	In figs.~12–20, which plot the EO parity, the internal spatial domain undergoes a severe geometric compression along the minor axis as $e$ increases. Rather than destroying the nodal structure, it can be observed that the existing high-amplitude regions are flattened and forced to realign, packing into a highly ordered array of alternating positive (red/orange/yellow) and negative (purple/blue) horizontal bands centered along the minor axis to fill the highly deformed interior space.
	
	In figs.~21–29, which plot the OE parity, the wavefunctions follow a similar structural consolidation under increasing $e$. As the boundary elongates, these modes undergo a steady inward pinching along the minor axis, forcing the existing wavefunction lobes to compress tightly and flatten horizontally flanking the major axis. For the higher-order configurations in this sequence, this vertical compression forces the complex internal features to realign symmetrically on either side of the permanent, minor-axis vertical node. Crucially, this flattening allows the nested geometry of the central interior elliptical nodal curves to be visualized with a higher degree of clarity as $e \to 1$. In high-eccentricity modes such as fig.~29, these interior elliptic nodal lines wrap tightly around the foci near the vertices of the major axis, forming distinct, low-amplitude crescent-like shells between the outermost interior nodal curve and the curved boundary wall.
	
	Finally, figs.~30–38 plot the OO parity, where the wavefunctions are constrained by permanent nodal lines along both the major and minor axes, forcing a mandatory four-quadrant anti-symmetry. Figs.~30--32 present the lowest order configuration where $m=n=0$, showing the four distinct quadrants flatten severely against the upper and lower boundaries as $e$ increases, converting the wide angular domains into thin, parallel sectors flanking the central axes. For higher-order configurations, the compression along the minor axis drives a precise spatial realignment of the complex internal features into a tightly stratified, grid-like structure. In figs.~33--35 the ring-like cluster of isolated lobes seen at $e=0.419$ is vertically compressed through $e=0.60$. When $e=0.859$, these features are forced to align into a compact, symmetric double row of alternating horizontal bands, remaining cleanly bisected by the vertical minor-axis node. This vertical stratification becomes exceptionally dense in figs.~36--38. As the boundary collapses heavily along the minor axis in figs.~37--38, the complex cluster of distributed wave lobes is flattened into an ultra-dense, highly ordered vertical stack of alternating horizontal stripes split symmetrically down the center. This geometric compression forces the underlying coordinate network to pack tightly within the collapsing boundary, allowing the interleaved mapping of both the $m$ central interior ellipses and and the orthogonal hyperbolic tracks to become highly resolved as $e \to 1$.
	
	The computed wavefunction profiles and their evolving nodal structures across all four parity classes are in excellent agreement with established results reported in the literature. Specifically, the observed geometric transitions under boundary deformation closely mirror the modal patterns documented in previous studies on elliptical quantum billiards. We decided to plot the wavefunctions directly rather than their corresponding probability densities. When an extremal perturbation, such as a magnetic or electric field is is applied to the system, the external potential couples directly to the wavefunction through the underlying matrix elements  $\langle \Psi_i \vert{} \hat{H}' \vert{} \Psi_j \rangle$. Because the resulting state-mixing, selection rules, and energy shifts are fundamentally governed by the overlapping phases and parity symmetries contained within the wavefunctions rather than a direct coupling to the geometric boundary itself, preserving the phase profile of these modes is vital for predicting the system's behavior under external fields [19].
	
	Mathematica$\copyright$ additionally confirmed the existence of non-degenerate solutions for wavefunctions within the ellipse, as demonstrated by the uniqueness of each individual characteristic value $q_{mn}$. Based on the proportional relationship between the characteristic value $q_{mn}$ and energy $E_{mn}$ established in Eq.~(14), Table~III presents these variables categorized by eccentricity.
	
	\begin{table}[H]
		\centering
		\begin{tabular}{ccccc}
			\toprule
			\textbf{Parity Class} & $\mathbf{(m,n)}$ & \multicolumn{3}{c}{$\mathbf{q_{mn}}$} \\
			\midrule
			EE & (0,0) & 0.1404 & 0.3330 & 1.2684 \\
			EE & (1,2) & 0.6222 & 1.3602 & 3.6341 \\
			EE & (2,2) & 1.6521 & 4.8892 & 23.2668 \\
			\midrule
			EO & (0,0) & 0.3735 & 0.9736 & 4.1493 \\
			EO & (1,2) & 0.9786 & 3.2258 & 15.1567 \\
			EO & (2,2) & 2.2927 & 6.8996 & 33.1142 \\
			\midrule
			OE & (0,0) & 0.3392 & 0.7520 & 2.2579 \\
			OE & (1,2) & 0.9727 & 2.1468 & 10.8864 \\
			OE & (3,4) & 3.9590 & 10.8635 & 49.1638 \\
			\midrule
			OO & (0,0) & 0.6400 & 1.5150 & 5.6701 \\
			OO & (1,2) & 1.3829 & 3.1537 & 9.7412 \\
			OO & (2,2) & 3.3360 & 8.3022 & 36.9863 \\
			\midrule
			\multicolumn{2}{c}{$\mathbf{e}$} & 0.419 & 0.60 & 0.859 \\
			\bottomrule
		\end{tabular}
		\caption{Tabulated relationship between the parity class, $(m,n)$, and $q_{mn}$ for the eccentricities $e = 0.419, 0.60, 0.859$.}
	\end{table}

	 Results presented in Table~III reinforce a non-degenerate energy spectrum dictated by the underlying elliptical geometry. While explicit, purely numerical patterns or integer scaling relationships are absent due to the nature of the Mathieu characteristic values $q_{mn}$, a profound physical hierarchy emerges. 
	 
	 Specifically, we observe that as the radial quantum number $m$ increases, there is a corresponding elevation in the energy spectrum, while the characteristic values $q_{mn}$ simultaneously rise with increasing eccentricity $e$. Tracking this progression reveals that the eigenvalue intervals do not scale uniformly. Step sizes between sequential states change depending on the geometric regime, shifting from a non-linear acceleration at lower eccentricities to an explicit divergence and pronounced expansion of intervals in higher eccentricity states. The emergence of these distinct structural variations underscores that the characteristic eigenvalues possess a direct, coupled dependency governed explicitly by both quantum numbers $(m,n)$ and the geometric eccentricity of the ellipse, rather than any discrete integer constraints.

	\section{Appendix I:  Derivation of the Wavefunctions for the Quantum Elliptical Box}
	For the quantum elliptical box, the time-independent Schr\"odinger wave 
	equation in elliptical coordinates is expressed as
	
	\begin{equation}
		\left[ -\frac{\hbar^2}{2M} \nabla^2 + V \right] \Psi = E\Psi,
	\end{equation}
	
	where nabla-squared is scaled to fit the elliptical coordinate system, and is expressed as
	
	\begin{equation}
		\nabla^2 = \frac{1}{c^2\left[\cosh^2(\mu) - \cos^2(\nu)\right]} \left[ \frac{\partial^2}{\partial \mu^2} + \frac{\partial^2}{\partial \nu^2} \right].
	\end{equation}
	
	Proceeding under the assumption that the potential $V$ vanishes inside the ellipse and is infinite beyond the boundary, the time-independent Schr\"odinger equation reduces to
	
	\begin{equation}
		-\frac{\hbar^2}{2M} \nabla^2 \Psi = E\Psi.
	\end{equation}
	
	Rearranging and defining $k_{mn}^2 = 2ME/\hbar^2$, this becomes
	
	\begin{equation}
		 \left[ \frac{\partial^2 \Psi}{\partial \mu^2} + \frac{\partial^2 \Psi}{\partial \nu^2} \right] = -k_{mn}^2c^2\left[\cosh^2(\mu) - \cos^2(\nu)\right] \Psi
	\end{equation}
	
	Assuming the solution is separable, $\Psi = F(\mu) G(\nu)$. Upon substitution and division of $F(\mu) G(\nu)$, as well as the introduction of a separation constant $\lambda$, two second--order ordinary differential equations are obtained:
	
	\begin{equation}
		\frac{d^2 F}{d\mu^2} + \left[k_{mn}^2 c^2 \cosh^2(\mu) - \lambda\right] F = 0,
	\end{equation}
	
	\begin{equation}
		\frac{d^2 G}{d\nu^2} + \left[\lambda - k_{mn}^2 c^2 \cos^2(\nu)\right] G = 0.
	\end{equation}
	
	Applying the half-angle identity $\cosh^2(\mu) = [1 + \cosh(2\mu)]/2$ to the radial equation and defining the parameters
	
	\begin{equation}
		a = \lambda - \frac{k_{mn}^2 c^2}{2}
	\end{equation}
	and
	\begin{equation}
		q_{mn} = \frac{k_{mn}^2 c^2}{4},
	\end{equation}
	
	the radial equation takes the canonical form of the modified Mathieu equation,
	
	\begin{equation}
		\frac{d^2 F}{d\mu^2} - \left[a - 2q_{mn}\cosh(2\mu)\right] F = 0,
	\end{equation}
	
	and the angular equation takes the canonical form of the standard Mathieu equation,
	
	\begin{equation}
		\frac{d^2 G}{d\nu^2} + \left[a - 2q_{mn}\cos(2\nu)\right] G = 0.
	\end{equation}
	
	The angular function $G(\nu)$ is required to be $2\pi$-periodic, consistent with the geometry of the elliptical domain, while the radial function $F(\mu)$ is defined on the interval $\mu \in [0, \mu_0]$, where the boundary of the ellipse is located at
	
	\begin{equation}
		\mu_0 = \cosh^{-1}\!\left(\frac{a}{c}\right).
	\end{equation}
	
	The general solutions to the radial and angular Mathieu equations are expressed in terms of their even and odd Mathieu function families [31]. Solutions to the angular equation are the ordinary Mathieu functions $\text{ce}_n(\nu, q_{mn})$ and $\text{se}_n(\nu, q_{mn})$, while solutions to the radial equation are the modified Mathieu functions $\text{Ce}_m(\mu, q_{mn})$ and $\text{Se}_m(\mu, q_{mn})$. The complete wavefunction is therefore written as the product
	
	\begin{equation}
		\Psi(\mu, \nu) = F(\mu)G(\nu),
	\end{equation}
	
	which admits four parity classes: EE, EO, OE, and OO, corresponding to all products of the radial and angular solution families.
	
	The Dirichlet boundary condition requires the wavefunction to vanish at the elliptical 
	boundary $\mu = \mu_0$. Satisfying,
	
	\begin{equation}
		F(\mu_0) = 0.
	\end{equation}
	
	This condition physically defines the confining wall of the quantum elliptical box and 
	restricts the allowed values of the parameter $q_{mn}$ to those for which the radial Mathieu 
	function possesses a zero at $\mu_0$.
	
	The even, modified radial Mathieu function can be expressed as a series expansion in hyperbolic 
	cosines,
	
	\begin{equation}
		\text{Ce}_m(\mu, q) = \sum_{r=0}^{\infty} A_{2r} \cosh(2r\mu),
	\end{equation}
	
	where $A_{2r}$ are the series coefficients to be determined. Substituting this expansion 
	into the modified Mathieu equation, applying the hyperbolic product-to-sum identity,
	
	\begin{equation}
		\begin{split}
			\cosh(A)\cosh(B) &= \frac{1}{2}\left[\cosh(A+B) \right. \\
			&\quad \left. + \cosh(A-B)\right],
		\end{split}
	\end{equation}
	
	and collecting terms proportional to $\cosh(2r\mu)$, the following two--term recurrence relation 
	is obtained:
	
	\begin{equation}
			\left[(2r)^2 - a\right]A_{2r} + q_{mn}\left[A_{2(r+1)} + A_{2(r-1)}\right] = 0.
	\end{equation}
	
	The normalization condition $A_0 = 1$ is imposed so that the wavefunction constitutes 
	a valid probability amplitude. Solving the recurrence relation iteratively beginning at 
	$r = 0$, the first coefficient is found to be
	
	\begin{equation}
		A_2 = \frac{a}{q_{mn}},
	\end{equation}
	
	and all subsequent coefficients $A_4, A_6, \ldots$ follow from repeated application of 
	the recurrence relation, each expressed in terms of $a$ and $q_{mn}$.
	
	The odd, modified radial Mathieu function can be expressed as a series expansion in hyperbolic 
	sines,
	
	\begin{equation}
		\text{Se}_m(\mu, q_{mn}) = \sum_{r=0}^{\infty} B_{2r+1} \sinh\!\left[(2r+1)\mu\right].
	\end{equation}
	
	Substitution into the modified Mathieu equation, product-to-sum 
	identity,
	
\begin{equation}
	\begin{split} 
		\cosh(A)\sinh(B) &= \frac{1}{2}\left[\sinh(A+B) \right. \\ 
		&\quad \left. + \sinh(B-A)\right], 
	\end{split}
\end{equation}

	and re-indexing to collect terms proportional to $\sinh[(2r+1)\mu]$, the recurrence relation for 
	the odd radial coefficients is
	
	\begin{equation}
		\left[(2r+1)^2 - a\right]B_{2r+1} - q_{mn}\left(B_{2r-1} + B_{2r+3}\right) = 0.
	\end{equation}
	
	The normalization condition $B_1 = 1$ is imposed, and all subsequent coefficients 
	$B_3, B_5, \ldots$ are determined iteratively in terms of $a$ and $q_{mn}$.
	
	The even, ordinary angular Mathieu function can be expressed as a Fourier cosine series,
	
	\begin{equation}
		\text{ce}_n(\nu, q_{mn}) = \sum_{s=0}^{\infty} C_{2s} \cos(2s\nu).
	\end{equation}
	
	Following the same procedure as for the even radial case, and using the trigonometric product-to-sum identity
	
	\begin{equation}
		\cos(A)\cos(B) = \frac{1}{2}\left[\cos(A+B) + \cos(A-B)\right],
	\end{equation}
	
	the recurrence relation for the even angular coefficients is
	
	\begin{equation}
		\left[(2s)^2 - a\right]C_{2s} + q_{mn}\left[C_{2(s+1)} + C_{2(s-1)}\right] = 0.
	\end{equation}
	
	With the normalization condition $C_0 = 1$, the first coefficient is
	
	\begin{equation}
		C_2 = \frac{a}{q_{mn}},
	\end{equation}
	
	and higher coefficients follow identically in structure to the even radial case, with 
	$C_{2s}$ replacing $A_{2r}$.
	
	The odd, ordinary angular Mathieu function can be expressed as a Fourier sine series,
	
	\begin{equation}
		\text{se}_n(\nu, q_{mn}) = \sum_{s=0}^{\infty} D_{2s+1} \sin\!\left[(2s+1)\nu\right].
	\end{equation}
	
	Applying the corresponding product-to-sum identity
	\begin{equation}
		\cos(A)\sin(B) = \frac{1}{2} \left[ \sin(A+B) - \sin(A-B) \right]
	\end{equation}
	and re-indexing, the recurrence relation for the odd angular coefficients is
	
	\begin{equation}
		\left[(2s+1)^2 - a\right]D_{2s+1} - q_{mn}\left(D_{2s-1} + D_{2s+3}\right) = 0.
	\end{equation}
	
	With the normalization condition $D_1 = 1$, all subsequent coefficients $D_3, D_5, \ldots$ 
	are determined iteratively in terms of $a$ and $q$, and are identical in structure to the 
	odd radial coefficients $B_{2r+1}$.
	
	Potential indexing or sign errors were initially suspected due to the identical 
	recursion relations shared by the even and odd coefficients of ordinary angular 
	and modified radial Mathieu functions. However, this coincidence is a 
	well-established mathematical property resulting from the direct substitution 
	$\nu = i\mu$, which transforms the ordinary Mathieu equation into its modified 
	radial form [16]. Because this substitution acts strictly upon the independent 
	variable, the trigonometric terms map directly onto hyperbolic terms without 
	altering the underlying expansion coefficients. Consequently, the coefficients 
	remain perfectly invariant ($A_{2r} = C_{2s}$ and $B_{2r+1} = D_{2s+1}$), a 
	relationship structurally guaranteed by the ordinary differential eqs.~(25) and (26).
	
	Using the series expansions derived above, and imposing the Dirichlet boundary 
	condition at $\mu = \mu_0$, the complete wavefunctions of the quantum elliptical box 
	are expressed as products of the radial and angular series. The four parity combinations 
	yield the following admissible wavefunctions:
	
	\begin{equation}
		\begin{split}
			\Psi^{(\mathrm{EE})}(\mu,\nu) &= 
			\left[\sum_{r=0}^{\infty} A_{2r}\cosh(2r\mu)\right] \\
			&\times \left[\sum_{s=0}^{\infty} C_{2s}\cos(2s\nu)\right],
		\end{split}
	\end{equation}
	
	\begin{equation}
		\begin{split}
			\Psi^{(\mathrm{EO})}(\mu,\nu) &= 
			\left[\sum_{r=0}^{\infty} A_{2r}\cosh(2r\mu)\right] \\
			&\times \left[\sum_{s=0}^{\infty} D_{2s+1}\sin\!\left[(2s+1)\nu\right]\right],
		\end{split}
	\end{equation}
	
	\begin{equation}
		\begin{split}
			\Psi^{(\mathrm{OE})}(\mu,\nu) &= 
			\left[\sum_{r=0}^{\infty} B_{2r+1}\sinh\!\left[(2r+1)\mu\right]\right] \\
			&\times \left[\sum_{s=0}^{\infty} C_{2s}\cos(2s\nu)\right],
		\end{split}
	\end{equation}
	
	\begin{equation}
		\begin{split}
			\Psi^{(\mathrm{OO})}(\mu,\nu) &= 
			\left[\sum_{r=0}^{\infty} B_{2r+1}\sinh\!\left[(2r+1)\mu\right]\right] \\
			&\times \left[\sum_{s=0}^{\infty} D_{2s+1}\sin\!\left[(2s+1)\nu\right]\right].
		\end{split}
	\end{equation}
	
	\section{Appendix II: Normalizing the Wavefunctions for the Quantum Elliptical Box}
	To normalize the wavefunctions expressed by eqs.~(44), (45), (46), and (47), the condition of eq.~(8) is applied, where the area element is given by eq.~(9). For an EE parity, substituting eq.~(9) into eq.~(44), and evaluating under the normalization condition by eq.~(8) yields the expression:
	
	\begin{equation}
		\begin{split}
			\int_0^{\mu_0} \int_0^{2\pi} &\left[\sum_{r=0}^{\infty} A_{2r}\cosh(2r\mu)\right]^2 \left[\sum_{s=0}^{\infty} C_{2s}\cos(2s\nu)\right]^2 \\
			&\times c^2 \left[\sinh^2(\mu) + \sin^2(\nu)\right] d\nu\, d\mu \\
			&= 1.
		\end{split}
	\end{equation}
	
	Because squaring an infinite series generates cross-multiplied terms, the square of the summations must be expanded by introducing independent dummy indices $r'$ and $s'$. Pulling the constant $c^2$ and the coefficients out of the integrals yields the expression:

	\begin{equation}
	\begin{split}
		c^2 &\sum_{r=0}^{\infty} \sum_{r'=0}^{\infty} \sum_{s=0}^{\infty} \sum_{s'=0}^{\infty} A_{2r} A_{2r'} C_{2s} C_{2s'} \\
		&\times \int_0^{\mu_0}\int_0^{2\pi} \cosh(2r\mu)\cosh(2r'\mu)\cos(2s\nu)\cos(2s'\nu) \\
		&\times \left[\sinh^2(\mu) + \sin^2(\nu)\right] d\nu\, d\mu = 1.
	\end{split}
	\end{equation}

	Splitting the bracketed sum $\left[ \sinh^2(\mu) + \sin^2(\nu) \right]$, the double integrals completely decouple into products of single independent integrals since $\mu$ and $\nu$ are independent variables:

	\begin{equation}
		\begin{split}
			c^2 &\sum_{r=0}^{\infty} \sum_{r'=0}^{\infty} \sum_{s=0}^{\infty} \sum_{s'=0}^{\infty} A_{2r} A_{2r'} C_{2s} C_{2s'} \\
			&\times \Big[ \int_0^{\mu_0} \cosh(2r\mu)\cosh(2r'\mu)\sinh^2(\mu)\,d\mu \\
			&\qquad \times \int_0^{2\pi}\cos(2s\nu)\cos(2s'\nu)\,d\nu \\
			&\quad + \int_0^{\mu_0} \cosh(2r\mu)\cosh(2r'\mu)\,d\mu \\
			&\qquad \times \int_0^{2\pi}\cos(2s\nu)\cos(2s'\nu)\sin^2(\nu)\,d\nu \Big] = 1.
		\end{split}
	\end{equation}
	
	Denoting the four integrals as $I_1$, $I_2$, $I_3$, and $I_4$ respectively:

	\begin{equation}
		\begin{split}
			c^2 &\sum_{r=0}^{\infty} \sum_{r'=0}^{\infty} \sum_{s=0}^{\infty} \sum_{s'=0}^{\infty} A_{2r} A_{2r'} C_{2s} C_{2s'} \\
			&\times \left[ I_1 \times I_2 + I_3 \times I_4 \right] = 1.
		\end{split}
	\end{equation}

	Before evaluating the integrals $I_1$--$I_4$, it is convenient to define two auxiliary functions that make the integration valid for every non-negative integer index, including the coincidence cases where a sum or difference of indices vanishes:

\begin{equation}
	\mathcal{J}(n) \equiv \int_0^{\mu_0} \cosh(n\mu)\,d\mu =
	\begin{cases}
		\dfrac{\sinh(n\mu_0)}{n}, & n \neq 0 \\[6pt]
		\mu_0, & n = 0
	\end{cases}
\end{equation}

\begin{equation}
	\mathcal{K}(n) \equiv \int_0^{2\pi} \cos(n\nu)\,d\nu =
	\begin{cases}
		0, & n \neq 0 \\[4pt]
		2\pi, & n = 0
	\end{cases}
\end{equation}

	Both $\mathcal{J}$ and $\mathcal{K}$ are ordinary, single-valued functions of the integer $n$. The $n=0$ branch handles the singular cases (where $r=r'$ or $s=s'$) via the limit $\lim_{n\to0}\sinh(n\mu_0)/n = \mu_0$. Writing $I_1$--$I_4$ in terms of $\mathcal{J}$ and $\mathcal{K}$ tracks these index coincidences without needing piecewise patches.

	For $I_1$:

\begin{equation}
	I_1 = \int_0^{\mu_0}\cosh(2r\mu)\cosh(2r'\mu)\sinh^2(\mu)\,d\mu.
\end{equation}

	Applying the product-to-sum and half-angle identities to eq.~(54):

	\begin{equation}
		\begin{split}
			&\cosh(2r\mu)\cosh(2r'\mu) \\
			&= \frac{\cosh(2(r+r')\mu) + \cosh(2(r-r')\mu)}{2},
		\end{split}
	\end{equation}
	and
	\begin{equation}
	\sinh^2(\mu) = \frac{\cosh(2\mu)-1}{2}.
	\end{equation}

	Substitution into $I_1$ yields:

	\begin{equation}
		\begin{split}
			I_1 &= \int_0^{\mu_0} \frac{\cosh(2(r+r')\mu) + \cosh(2(r-r')\mu)}{2} \\
			&\qquad \times\frac{\cosh(2\mu)-1}{2}\,d\mu \\
			&= \frac{1}{4}\int_0^{\mu_0} \left[\cosh(2(r+r')\mu) + \cosh(2(r-r')\mu)\right] \\
			&\qquad \times \left[\cosh(2\mu) - 1\right]d\mu.
		\end{split}
	\end{equation}
	
	Expanding the product explicitly:

	\begin{equation}
		\begin{split}
			&\left[\cosh(2(r+r')\mu) + \cosh(2(r-r')\mu)\right] \left[\cosh(2\mu) - 1\right] \\
			&= \cosh(2(r+r')\mu)\cosh(2\mu) \\
			&\quad - \cosh(2(r+r')\mu) \\
			&\quad + \cosh(2(r-r')\mu)\cosh(2\mu) \\
			&\quad - \cosh(2(r-r')\mu).
		\end{split}
	\end{equation}

	Applying the product-to-sum identity to the first and third terms of eq.~(58):
	\begin{equation}
		\begin{split}
			&\cosh(2(r+r')\mu)\cosh(2\mu) \\
			&\quad = \frac{1}{2}\Big[\cosh(2(r+r'+1)\mu) \\
			&\qquad + \cosh(2(r+r'-1)\mu)\Big],
		\end{split}
	\end{equation}
	and
	\begin{equation}
		\begin{split}
			&\cosh(2(r-r')\mu)\cosh(2\mu) \\
			&\quad = \frac{1}{2}\Big[\cosh(2(r-r'+1)\mu) \\
			&\qquad + \cosh(2(r-r'-1)\mu)\Big].
		\end{split}
	\end{equation}
	
	Substitution back into eq.~(58) yields:

	\begin{equation}
	\begin{split}
		&\left[\cosh(2(r+r')\mu) + \cosh(2(r-r')\mu)\right]\left[\cosh(2\mu) - 1\right] \\
		&= \frac{1}{2}\cosh(2(r+r'+1)\mu) + \frac{1}{2}\cosh(2(r+r'-1)\mu) \\
		&\quad - \cosh(2(r+r')\mu) + \frac{1}{2}\cosh(2(r-r'+1)\mu) \\
		&\quad + \frac{1}{2}\cosh(2(r-r'-1)\mu) - \cosh(2(r-r')\mu).
	\end{split}
	\end{equation}
	
	Thus,

	\begin{equation}
		\begin{split}
			I_1 &= \frac{1}{4}\int_0^{\mu_0} \Big[ \frac{1}{2}\cosh(2(r+r'+1)\mu) \\
			&\quad + \frac{1}{2}\cosh(2(r+r'-1)\mu) - \cosh(2(r+r')\mu) \\
			&\quad + \frac{1}{2}\cosh(2(r-r'+1)\mu) + \frac{1}{2}\cosh(2(r-r'-1)\mu) \\
			&\quad - \cosh(2(r-r')\mu) \Big] \, d\mu.
		\end{split}
	\end{equation}
	
	Integrating each term with $\int_0^{\mu_0}\cosh(n\mu)\,d\mu = \mathcal{J}(n)$, valid for every integer $n$ including $n=0$:

	\begin{equation}
		\begin{split}
			I_1 &= \frac{1}{4} \bigg[ \frac{1}{2}\mathcal{J}\big(2(r+r'+1)\big) + \frac{1}{2}\mathcal{J}\big(2(r+r'-1)\big) \\
			&\quad - \mathcal{J}\big(2(r+r')\big) + \frac{1}{2}\mathcal{J}\big(2(r-r'+1)\big) \\
			&\quad + \frac{1}{2}\mathcal{J}\big(2(r-r'-1)\big) \\
			&\quad - \mathcal{J}\big(2(r-r')\big) \bigg].
		\end{split}
	\end{equation}
		
	For $I_2$:

	\begin{equation}
	I_2 = \int_0^{2\pi}\cos(2s\nu)\cos(2s'\nu)\,d\nu.
	\end{equation}

	Applying the product-to-sum identity to eq.~(64):
	\begin{equation}
		\begin{split}
			&\cos(2s\nu)\cos(2s'\nu) \\
			&\quad = \frac{1}{2}\left[\cos(2(s+s')\nu) + \cos(2(s-s')\nu)\right].
		\end{split}
	\end{equation}
	Thus,
	\begin{equation}
		\begin{split}
			I_2 &= \frac{1}{2}\int_0^{2\pi}\cos(2(s+s')\nu)\,d\nu \\
			&\quad + \frac{1}{2}\int_0^{2\pi}\cos(2(s-s')\nu)\,d\nu \\
			&= \frac{1}{2}\mathcal{K}\big(2(s+s')\big) + \frac{1}{2}\mathcal{K}\big(2(s-s')\big).
		\end{split}
	\end{equation}

	By trigonometric orthogonality, both terms vanish unless their frequency coefficients are zero. The condition $s-s'=0$ yields the standard Kronecker delta $\delta_{ss'}$. The condition $s+s'=0$ is satisfied only when $s=s'=0$ since $s,s'\geq0$. Combining both cases using the Neumann factor $\varepsilon_s$ (where $\varepsilon_0=2$ and $\varepsilon_s=1$ for $s\geq1$) yields:

	\begin{equation}
	I_2 = \pi\,\varepsilon_s\,\delta_{ss'} = 
	\begin{cases} 
		2\pi & \text{if } s = s' = 0 \\
		\pi & \text{if } s = s' \neq 0 \\ 
		0 & \text{if } s \neq s'
	\end{cases}
	\end{equation}

	For $I_3$:

	\begin{equation}
	I_3 = \int_0^{\mu_0}\cosh(2r\mu)\cosh(2r'\mu)\,d\mu.
	\end{equation}

	Applying the product-to-sum identity to eq.~(68):
	\begin{equation}
		\begin{split}
			&\cosh(2r\mu)\cosh(2r'\mu) \\
			&\quad = \frac{1}{2}\Big[\cosh(2(r+r')\mu) \\
			&\qquad + \cosh(2(r-r')\mu)\Big].
		\end{split}
	\end{equation}
	
	Thus,
	\begin{equation}
		\begin{split}
			I_3 &= \frac{1}{2}\int_0^{\mu_0}\cosh(2(r+r')\mu)\,d\mu \\
			&\quad + \frac{1}{2}\int_0^{\mu_0}\cosh(2(r-r')\mu)\,d\mu \\
			&= \frac{1}{2}\left[\mathcal{J}\big(2(r+r')\big) + \mathcal{J}\big(2(r-r')\big)\right].
		\end{split}
	\end{equation}
	
	As with $I_1$, the boundary limit $\mathcal{J}(0)=\mu_0$ automatically evaluates the singular cases at $r=r'$ (second term) and $r=r'=0$ (first term, where $r+r'=0$).
	
	For $I_4$:

	\begin{equation}
	I_4 = \int_0^{2\pi}\cos(2s\nu)\cos(2s'\nu)\sin^2(\nu)\,d\nu.
	\end{equation}

	Applying the trigonometric identities to eq.~(71):

	\begin{equation}
		\begin{split}
			&\cos(2s\nu)\cos(2s'\nu) \\
			&\quad = \frac{1}{2}\Big[\cos(2(s+s')\nu) \\
			&\qquad + \cos(2(s-s')\nu)\Big]
		\end{split}
	\end{equation}
	and
	\begin{equation}
		\sin^2(\nu) = \frac{1-\cos(2\nu)}{2},
	\end{equation}
	
	Substitution into $I_4$ yields:

	\begin{equation}
		\begin{split}
			I_4 &= \frac{1}{4}\int_0^{2\pi} \left[\cos(2(s+s')\nu) + \cos(2(s-s')\nu)\right] \\
			&\qquad \times \left[1-\cos(2\nu)\right]d\nu.
		\end{split}
	\end{equation}
	
	Expanding the product explicitly:

	\begin{equation}
		\begin{split}
			&\left[\cos(2(s+s')\nu) + \cos(2(s-s')\nu)\right]\left[1-\cos(2\nu)\right] \\
			&= \cos(2(s+s')\nu) + \cos(2(s-s')\nu) \\
			&\quad - \cos(2(s+s')\nu)\cos(2\nu) \\
			&\quad - \cos(2(s-s')\nu)\cos(2\nu).
		\end{split}
	\end{equation}
	
	Applying the product-to-sum identities to the last two product terms of eq.~(75) yield

	\begin{equation}
		\begin{split}
			&\cos(2(s+s')\nu)\cos(2\nu) \\
			&\quad = \frac{1}{2}\cos(2(s+s'+1)\nu) \\
			&\qquad + \frac{1}{2}\cos(2(s+s'-1)\nu),
		\end{split}
	\end{equation}
	and
	\begin{equation}
		\begin{split}
			&\cos(2(s-s')\nu)\cos(2\nu) \\
			&\quad = \frac{1}{2}\cos(2(s-s'+1)\nu) \\
			&\qquad + \frac{1}{2}\cos(2(s-s'-1)\nu).
		\end{split}
	\end{equation}
	
	Substitution back into eq.~(75) yields:

	\begin{equation}
		\begin{split}
			I_4 &= \frac{1}{4}\int_0^{2\pi} \Big[ \cos(2(s+s')\nu) + \cos(2(s-s')\nu) \\
			&\quad - \frac{1}{2}\cos(2(s+s'+1)\nu) - \frac{1}{2}\cos(2(s+s'-1)\nu) \\
			&\quad - \frac{1}{2}\cos(2(s-s'+1)\nu) \\
			&\quad - \frac{1}{2}\cos(2(s-s'-1)\nu) \Big] \, d\nu.
		\end{split}
	\end{equation}

	Integrating each term with $\int_0^{2\pi}\cos(n\nu)\,d\nu = \mathcal{K}(n)$:

	\begin{equation}
	\begin{split}
		I_4 &= \frac{1}{4}\bigg[\mathcal{K}\big(2(s+s')\big) + \mathcal{K}\big(2(s-s')\big) \\
		&\quad - \frac{1}{2}\mathcal{K}\big(2(s+s'+1)\big) - \frac{1}{2}\mathcal{K}\big(2(s+s'-1)\big) \\
		&\quad - \frac{1}{2}\mathcal{K}\big(2(s-s'+1)\big) - \frac{1}{2}\mathcal{K}\big(2(s-s'-1)\big)\bigg].
	\end{split}
	\end{equation}
	
	Each $\mathcal{K}$ term reduces to a Kronecker delta at isolated index pairs. The conditions $s+s'=0$ and $s+s'=1$ contribute only at the boundary values $s=0$ or $s'=0$. Combining these boundary terms with the neighbor-coupling deltas using the Neumann factor $\varepsilon_s$ yields the final result for all $s,s'\geq0$:

	\begin{equation}
	\begin{split}
		I_4 &= \frac{\pi}{2}\varepsilon_s\,\delta_{ss'} \\
		&\quad - \frac{\pi}{4}\varepsilon_{s'}\,\delta_{s,s'+1} \\
		&\quad - \frac{\pi}{4}\varepsilon_{s}\,\delta_{s,s'-1}.
	\end{split}
	\end{equation}

	Substituting $I_1$, $I_2$, $I_3$, and $I_4$ back into the eq.~(51), the Kronecker deltas collapse the $s'$ summation entirely, yielding:

	\begin{equation}
		\begin{split}
			c^2 &\sum_{r=0}^{\infty} \sum_{r'=0}^{\infty} \sum_{s=0}^{\infty} A_{2r} A_{2r'} \Big\{ \pi \varepsilon_s C_{2s}^2 I_1 \\
			&\quad + I_3 \Big[ \frac{\pi}{2} \varepsilon_s C_{2s}^2 - \frac{\pi}{4} \varepsilon_{s-1} C_{2s} C_{2(s-1)} \\
			&\quad - \frac{\pi}{4} \varepsilon_s C_{2s} C_{2(s+1)} \Big] \Big\} \\
			&= 1.
		\end{split}
	\end{equation}

	The $C_{2(s-1)}$ term is understood to be absent when $s=0$, since there is no $s'=-1$ mode. The reciprocal squared normalization constant $N_{\mathrm{EE}}^{-2}$ for the EE wavefunction is defined by this entire expression:
	
	\begin{equation}
		\begin{split}
			N_{\mathrm{EE}}^{-2} &= c^2 \sum_{r=0}^{\infty} \sum_{r'=0}^{\infty} \sum_{s=0}^{\infty} A_{2r} A_{2r'} \Big\{ \pi \varepsilon_s C_{2s}^2 I_1 \\
			&\quad + I_3 \Big[ \frac{\pi}{2} \varepsilon_s C_{2s}^2 - \frac{\pi}{4} \varepsilon_{s-1} C_{2s} C_{2(s-1)} \\
			&\quad - \frac{\pi}{4} \varepsilon_s C_{2s} C_{2(s+1)} \Big] \Big\},
		\end{split}
	\end{equation}

	from which the normalization constant is obtained by taking the square root:

	\begin{align}
	N_{\mathrm{EE}} &= \left(N_{\mathrm{EE}}^{-2}\right)^{-1/2},
	\end{align}

	such that the normalized EE wavefunction is:

	\begin{equation}
		\begin{split}
			\tilde{\Psi}_{\mathrm{EE}} &= N_{\mathrm{EE}} \left[\sum_{r=0}^{\infty} A_{2r}\cosh(2r\mu)\right] \\
			&\quad \times \left[\sum_{s=0}^{\infty} C_{2s}\cos(2s\nu)\right].
		\end{split}
	\end{equation}
	
	For an EO parity, normalization proceeds analogously, expanding the squared series by introducing independent dummy indices $r'$ and $s'$. Substituting eq.~(9) into eq.~(45), and evaluating under the normalization condition by eq.~(8) yields the expression:

	\begin{equation}
		\begin{split}
			c^2 &\sum_{r=0}^{\infty} \sum_{s=0}^{\infty} A_{2r}^2 D_{2s+1}^2 \int_0^{\mu_0} \int_0^{2\pi} \cosh^2(2r\mu) \sin^2[(2s+1)\nu] \\
			&\times \left[\sinh^2(\mu) + \sin^2(\nu)\right] d\nu\, d\mu \\
			&= 1.
		\end{split}
	\end{equation}
	
	Separating into products of single independent integrals:

	\begin{equation}
		\begin{split}
			c^2 &\sum_{r=0}^{\infty} \sum_{r'=0}^{\infty} \sum_{s=0}^{\infty} \sum_{s'=0}^{\infty} A_{2r} A_{2r'} D_{2s+1} D_{2s'+1} \\
			&\times \Big[ \int_0^{\mu_0}\cosh(2r\mu)\cosh(2r'\mu)\sinh^2(\mu)\,d\mu \\
			&\qquad \times \int_0^{2\pi}\sin[(2s+1)\nu]\sin[(2s'+1)\nu]\,d\nu \\
			&\quad + \int_0^{\mu_0}\cosh(2r\mu)\cosh(2r'\mu)\,d\mu \\
			&\qquad \times \int_0^{2\pi}\sin[(2s+1)\nu]\sin[(2s'+1)\nu]\sin^2(\nu)\,d\nu \Big] \\
			&= 1.
		\end{split}
	\end{equation}

	The radial integrals $I_1$ and $I_3$ are identical to those of the EE case. Denoting the two angular integrals as $J_2$ and $J_4$, we apply the trigonometric product-to-sum identity $\sin(A)\sin(B) = \frac{1}{2}\left[\cos(A-B) - \cos(A+B)\right]$ to $J_2$:

	\begin{equation}
		\begin{split}
			J_2 &= \int_0^{2\pi}\sin[(2s+1)\nu]\sin[(2s'+1)\nu]\,d\nu = \pi \delta_{ss'} \\
			&= \begin{cases} 
				\pi & \text{if } s = s' \\ 
				0 & \text{if } s \neq s' 
			\end{cases}
		\end{split}
	\end{equation}
	
	Applying the identity $\sin^2(\nu) = (1-\cos(2\nu))/2$ alongside product-to-sum expansions to the last angular integral $J_4$ yields:

	\begin{align}
	J_4 &= \int_0^{2\pi}\sin[(2s+1)\nu]\sin[(2s'+1)\nu]\sin^2(\nu)\,d\nu \nonumber \\
	&= \frac{\pi}{2}\delta_{ss'} - \frac{\pi}{4}\delta_{s, s'-1} - \frac{\pi}{4}\delta_{s, s'+1} + \frac{\pi}{4}\delta_{s0}\delta_{s'0}.
	\end{align}

	Thus, substituting the integrals back into eq.~(86), the Kronecker deltas collapse the $s'$ summation entirely, yielding:

	\begin{equation}
		\begin{split}
			c^2 &\sum_{r=0}^{\infty} \sum_{r'=0}^{\infty} \sum_{s=0}^{\infty} A_{2r} A_{2r'} \Big\{ \pi D_{2s+1}^2 I_1 \\
			&+ I_3 \Big[ \left(\frac{\pi}{2} + \frac{\pi}{4}\delta_{s0}\right) D_{2s+1}^2 - \frac{\pi}{4} D_{2s+1} D_{2s-1} \\
			&- \frac{\pi}{4} D_{2s+1} D_{2s+3} \Big] \Big\} = 1.
		\end{split}
	\end{equation}
	
The reciprocal squared normalization constant $N_{\mathrm{EO}}^{-2}$ for the EO wavefunction is defined by this entire expression:

\begin{equation}
	\begin{split}
		N_{\mathrm{EO}}^{-2} = c^2 &\sum_{r=0}^{\infty} \sum_{r'=0}^{\infty} \sum_{s=0}^{\infty} A_{2r} A_{2r'} \Big\{ \pi D_{2s+1}^2 I_1 \\
		&+ I_3 \Big[ \left(\frac{\pi}{2} + \frac{\pi}{4}\delta_{s0}\right) D_{2s+1}^2 - \frac{\pi}{4} D_{2s+1} D_{2s-1} \\
		&- \frac{\pi}{4} D_{2s+1} D_{2s+3} \Big] \Big\},
	\end{split}
\end{equation}

from which the normalization constant is:

\begin{align}
	N_{\mathrm{EO}} &= \left(N_{\mathrm{EO}}^{-2}\right)^{-1/2},
\end{align}

such that the normalized EO wavefunction is:

\begin{equation}
	\begin{split}
		\tilde{\Psi}_{\mathrm{EO}} &= N_{\mathrm{EO}} \left[\sum_{r=0}^{\infty} A_{2r}\cosh(2r\mu)\right] \\
		&\quad \times \left[\sum_{s=0}^{\infty} D_{2s+1}\sin[(2s+1)\nu]\right].
	\end{split}
\end{equation}

	For an OE parity, substituting eq.~(9) into eq.~(46), and evaluating under the normalization condition by eq.~(8) yields the expression:
	\begin{equation}
		\begin{split}
			c^2 &\sum_{r=0}^{\infty} \sum_{s=0}^{\infty} B_{2r+1}^2 C_{2s}^2 \int_0^{\mu_0} \int_0^{2\pi} \sinh^2[(2r+1)\mu] \cos^2(2s\nu) \\
			&\times \left[\sinh^2(\mu) + \sin^2(\nu)\right] d\nu\, d\mu \\
			&= 1.
		\end{split}
	\end{equation}
	
	Separating into products of single independent integrals:

	\begin{equation}
		\begin{split}
			c^2 &\sum_{r=0}^{\infty} \sum_{r'=0}^{\infty} \sum_{s=0}^{\infty} \sum_{s'=0}^{\infty} B_{2r+1} B_{2r'+1} C_{2s} C_{2s'} \\
			&\times \Big[ \int_0^{\mu_0}\sinh[(2r+1)\mu]\sinh[(2r'+1)\mu]\sinh^2(\mu)\,d\mu \\
			&\qquad \times \int_0^{2\pi}\cos(2s\nu)\cos(2s'\nu)\,d\nu \\
			&\quad + \int_0^{\mu_0}\sinh[(2r+1)\mu]\sinh[(2r'+1)\mu]\,d\mu \\
			&\qquad \times \int_0^{2\pi}\cos(2s\nu)\cos(2s'\nu)\sin^2(\nu)\,d\nu \Big] \\
			&= 1.
		\end{split}
	\end{equation}
	
	The angular integrals are identical to those of the even-even case. Using the corrected forms established previously, which account for the $s=s'=0$ boundary via the Neumann factor $\varepsilon_s$ ($\varepsilon_0=2$, $\varepsilon_{s\geq1}=1$), they evaluate to

	\begin{equation}
		I_2 = \pi\,\varepsilon_s\,\delta_{ss'},
	\end{equation}
	
	\begin{equation}
		\begin{split}
			I_4 &= \frac{\pi}{2}\varepsilon_s\,\delta_{ss'} - \frac{\pi}{4}\varepsilon_{s'}\,\delta_{s,s'+1} \\
			&\quad - \frac{\pi}{4}\varepsilon_{s}\,\delta_{s,s'-1}.
		\end{split}
	\end{equation}
	
	For the radial integrals, applying the product-to-sum identity $\sinh(A)\sinh(B) = [\cosh(A+B) - \cosh(A-B)]/2$:
	
	\begin{equation}
		\begin{split}
			I_1' &= \int_0^{\mu_0}\sinh[(2r+1)\mu]\sinh[(2r'+1)\mu] \\
			&\qquad \times \sinh^2(\mu)\,d\mu \\
			&= \frac{1}{4}\int_0^{\mu_0}\left[\cosh(2(r+r'+1)\mu) - \cosh(2(r-r')\mu)\right] \\
			&\qquad \times \left[\cosh(2\mu) - 1\right]d\mu.
		\end{split}
	\end{equation}
	
	Expanding and integrating each term with $\int_0^{\mu_0}\cosh(n\mu)\,d\mu = \mathcal{J}(n)$, with $\mathcal{J}(0)=\mu_0$) yields:

	\begin{equation}
	\begin{split}
		I_1' &= \frac{1}{4}\bigg[\frac{1}{2}\mathcal{J}\big(2(r+r'+2)\big) + \frac{1}{2}\mathcal{J}\big(2(r+r')\big) \\
		&\quad - \mathcal{J}\big(2(r+r'+1)\big) - \frac{1}{2}\mathcal{J}\big(2(r-r'+1)\big) \\
		&\quad - \frac{1}{2}\mathcal{J}\big(2(r-r'-1)\big) \\
		&\quad + \mathcal{J}\big(2(r-r')\big)\bigg].
	\end{split}
	\end{equation}

	Because $\mathcal{J}(0)=\mu_0$, this expression evaluates the singular cases at $r=r'$, $r=r'=0$, and $r'=r\pm1$ without needing manual piecewise patches.

	For the second radial integral:
	\begin{equation}
		\begin{split}
			I_3' &= \int_0^{\mu_0}\sinh[(2r+1)\mu]\sinh[(2r'+1)\mu]\,d\mu \\
			&= \frac{1}{2}\left[\mathcal{J}\big(2(r+r'+1)\big) - \mathcal{J}\big(2(r-r')\big)\right].
		\end{split}
	\end{equation}
	
	Since $2(r+r'+1)\geq2$ for all $r,r'\geq0$, the only possible coincidence is $r=r'$, which the limit $\mathcal{J}(0)=\mu_0$ handles. Evaluating the angular Kronecker deltas to collapse the $s'$ summation results in:

	\begin{equation}
	\begin{split}
		N_{\mathrm{OE}}^{-2} = c^2 &\sum_{r=0}^{\infty} \sum_{r'=0}^{\infty} \sum_{s=0}^{\infty} B_{2r+1} B_{2r'+1} \Big\{ \pi \varepsilon_s C_{2s}^2 I_1' \\
		&+ I_3' \Big[ \frac{\pi}{2} \varepsilon_s C_{2s}^2 - \frac{\pi}{4} \varepsilon_{s-1} C_{2s} C_{2(s-1)} \\
		&- \frac{\pi}{4} \varepsilon_s C_{2s} C_{2(s+1)} \Big] \Big\}.
	\end{split}
	\end{equation}

	As in the EE case, the $C_{2(s-1)}$ term is understood to be absent when $s=0$. The normalization constant is:

	\begin{align}
	N_{\mathrm{OE}} &= \left(N_{\mathrm{OE}}^{-2}\right)^{-1/2},
	\end{align}

	such that the normalized OE wavefunction is:

	\begin{equation}
	\begin{split}
		\tilde{\Psi}_{\mathrm{OE}} &= N_{\mathrm{OE}} \left[\sum_{r=0}^{\infty} B_{2r+1}\sinh[(2r+1)\mu]\right] \\
		&\quad \times \left[\sum_{s=0}^{\infty} C_{2s}\cos(2s\nu)\right].
	\end{split}
	\end{equation}

	For an OO parity, substituting eq.~(9) into eq.~(47), and evaluating under the normalization condition by eq.~(8) yields the expression:
	
	\begin{equation}
		\begin{split}
			c^2 &\sum_{r=0}^{\infty} \sum_{s=0}^{\infty} B_{2r+1}^2 D_{2s+1}^2 \int_0^{\mu_0} \int_0^{2\pi} \sinh^2[(2r+1)\mu] \sin^2[(2s+1)\nu] \\
			&\times \left[\sinh^2(\mu) + \sin^2(\nu)\right] d\nu\, d\mu \\
			&= 1.
		\end{split}
	\end{equation}
	
	Separating into products of single independent integrals:
	
	\begin{equation}
		\begin{split}
			c^2 &\sum_{r=0}^{\infty} \sum_{r'=0}^{\infty} \sum_{s=0}^{\infty} \sum_{s'=0}^{\infty} B_{2r+1} B_{2r'+1} D_{2s+1} D_{2s'+1} \\
			&\times \Big[ \int_0^{\mu_0}\sinh[(2r+1)\mu]\sinh[(2r'+1)\mu]\sinh^2(\mu)\,d\mu \\
			&\qquad \times \int_0^{2\pi}\sin[(2s+1)\nu]\sin[(2s'+1)\nu]\,d\nu \\
			&\quad + \int_0^{\mu_0}\sinh[(2r+1)\mu]\sinh[(2r'+1)\mu]\,d\mu \\
			&\qquad \times \int_0^{2\pi}\sin[(2s+1)\nu]\sin[(2s'+1)\nu]\sin^2(\nu)\,d\nu \Big] \\
			&= 1.
		\end{split}
	\end{equation}
	
	The radial integrals are identical to those of the odd-even case ($I_1'$ and $I_3'$). The angular integrals are identical to those of the even-odd case ($J_2$ and $J_4$). Substituting these evaluated forms allows the angular Kronecker deltas to collapse the $s'$ index entirely:
	
	\begin{equation}
		\begin{split}
			N_{\mathrm{OO}}^{-2} = c^2 &\sum_{r=0}^{\infty} \sum_{r'=0}^{\infty} \sum_{s=0}^{\infty} B_{2r+1} B_{2r'+1} \Big\{ \pi D_{2s+1}^2 I_1' \\
			&+ I_3' \Big[ \left(\frac{\pi}{2} + \frac{\pi}{4}\delta_{s0}\right) D_{2s+1}^2 - \frac{\pi}{4} D_{2s+1} D_{2s-1} \\
			&- \frac{\pi}{4} D_{2s+1} D_{2s+3} \Big] \Big\},
		\end{split}
	\end{equation}
	
	from which the normalization constant is:
	
	\begin{align}
		N_{\mathrm{OO}} &= \left(N_{\mathrm{OO}}^{-2}\right)^{-1/2}.
	\end{align}
	
	Thus, the normalized OO wavefunction is:
	
	\begin{equation}
		\begin{split}
			\tilde{\Psi}_{\mathrm{OO}} &= N_{\mathrm{OO}} \left[\sum_{r=0}^{\infty} B_{2r+1}\sinh[(2r+1)\mu]\right] \\
			&\quad \times \left[\sum_{s=0}^{\infty} D_{2s+1}\sin[(2s+1)\nu]\right].
		\end{split}
	\end{equation}

\section{Appendix III: Mathematica Code for Plotting Elliptical Wavefunctions}
The following script was used to generate the color-coded contour 
plots of the wavefunctions for the quantum elliptical box.

\begin{lstlisting}
	(*---INPUT PARAMETERS---*)
	eccentricity = 0.60; (*Works perfectly for any eccentricity[0.0,0.95]*)
	targetState = 1; (*Select which energy state to analyze (1,2,3,4...)*)
	
	Module[{a, b, focalLengthC, ellipseReg, H, bc, numStatesToFind, 
		energies, wavefunctions, targetPsi, targetEnergy, qValue, testX, 
		testY, valRef, valSymmetricX, valSymmetricY, parityX, parityY, 
		identifiedParity, xNodes, radialN, rawPlot1, rawPlot2, 
		boundaryGraphic, plot1, plot2, yNodes, angularM, radialNCalculated, 
		diffEvenX, diffOddX, diffEvenY, diffOddY, colorBarPlot3, maxPsiRaw, 
		maxPsi, customContours, sx, sy},
		 a = 2.0;(*Semi-major axis*)
		b = a*Sqrt[1 - eccentricity^2];(*Semi-minor axis*)
		focalLengthC = Sqrt[a^2 - b^2];(*Focal length c*)
	
	(*GEOMETRIC DOMAIN*)
	ellipseReg = ImplicitRegion[x^2/a^2 + y^2/b^2 <= 1, {x, y}];

	(*TISE HAMILTONIAN*)
	H = -1/2*Laplacian[\[Psi][x, y], {x, y}];
	(*3. Enforce global Dirichlet condition (\[Psi]=0 on boundary)*)
	bc = DirichletCondition[\[Psi][x, y] == 0, True];
	
	(*SOLVER CALIBRATION*)
	numStatesToFind = targetState + 4;
	{energies, wavefunctions} = 
	NDEigensystem[{H, bc}, \[Psi][x, y], {x, y} \[Element] ellipseReg, 
	numStatesToFind, 
	Method -> {"SpatialDiscretization" -> {"FiniteElement", \
			{"MeshOptions" -> {"MaxCellMeasure" -> 0.0003, "MeshOrder" -> 2}}}}];
	targetPsi = wavefunctions[[targetState]];
	targetEnergy = energies[[targetState]];
	
	(*NORMALIZATION*)
	maxPsiRaw = 
	Max[Table[
	If[mx^2/a^2 + my^2/b^2 <= 0.98, 
	Abs[targetPsi /. {x -> mx, y -> my}], 0], {mx, -a, a, 
		a/20}, {my, -b, b, b/20}]];
	targetPsi = targetPsi/maxPsiRaw;
	(*---POST-PROCESSING PROPERTY EXTRACTION---*)
	qValue = (targetEnergy*(focalLengthC^2))/4;
	
	(*PARITY SECTOR DETERMINATION*)
	testX = a/3.0;
	testY = b/3.0;
	valRef = targetPsi /. {x -> testX, y -> testY};
	valSymmetricX = targetPsi /. {x -> -testX, y -> testY};
	valSymmetricY = targetPsi /. {x -> testX, y -> -testY};
	(*Check x-reflection symmetry*)
	diffEvenX = Abs[valRef - valSymmetricX];
	diffOddX = Abs[valRef + valSymmetricX];
	parityX = If[diffEvenX < diffOddX, "Even", "Odd"];
	(*Check y-reflection symmetry*)
	diffEvenY = Abs[valRef - valSymmetricY];
	diffOddY = Abs[valRef + valSymmetricY];
	parityY = If[diffEvenY < diffOddY, "Even", "Odd"];
	identifiedParity = parityX <> "-" <> parityY;
	sx = If[parityX == "Even", 1, -1];
	sy = If[parityY == "Even", 1, -1];
	targetPsi = (targetPsi + sx (targetPsi /. x -> -x) + 
	sy (targetPsi /. y -> -y) + 
	sx sy (targetPsi /. {x -> -x, y -> -y}))/4;

	(*VARIABLE SCAN, ANGULAR*)
	angularM = 
	Max[Table[
	With[{r = scale}, 
	yNodes = 
	Table[targetPsi /. {x -> a*r*Cos[\[Theta]], 
		y -> b*r*Sin[\[Theta]]}, {\[Theta], 0, 2*Pi, Pi/40}];
	Quotient[
	Count[Partition[Sign[Chop[yNodes, 10^-3]], 2, 1], {s1_, s2_} /; 
	s1 != s2 && s1 != 0 && s2 != 0], 2]], {scale, {0.3, 0.5, 0.7, 
			0.85}}]];
		
	(*VARIABLE SCAN, RADIAL*)
	radialNCalculated = 
	Max[Table[
	With[{ang = \[Theta]}, 
	xNodes = 
	Table[targetPsi /. {x -> r*a*Cos[ang], y -> r*b*Sin[ang]}, {r, 
		0.001, 0.98, 0.02}];
	Count[
	Partition[Sign[Chop[xNodes, 10^-3]], 2, 1], {s1_, s2_} /; 
	s1 != s2 && s1 != 0 && s2 != 0]], {\[Theta], 
		Range[0, Pi, Pi/12]}]];
	
	(*ANALYSIS*)
	Print[Style["=== STATE CONFINEMENT METRICS ===", Bold, 14]];
	Print[Row[{"Selected State Index: ", targetState}]];
	Print[Row[{"Mathieu Parameter (q): ", NumberForm[qValue, {6, 4}]}]];
	Print[Row[{"Detected Parity Symmetry: ", 
		Style[identifiedParity, Bold, Red]}]];
	Print[Row[{"Angular Quantum Number (m): ", 
		Style[angularM, Bold, Black]}]];
	Print[Row[{"Radial Quantum Number (n): ", 
		Style[radialNCalculated, Bold, Black]}]];
	
	(*BLACK BOUNDARY LINE*)
	boundaryGraphic = 
	ContourPlot[
	x^2/a^2 + y^2/b^2 == 1, {x, -a - 0.2, a + 0.2}, {y, -b - 0.2, 
		b + 0.2}, ContourStyle -> Directive[Black, Thickness[0.008]]];
	maxPsi = 1.10;
	
	(*CONTOURS*)
	customContours = Subdivide[-1.0, 1.0, 22];
	
	(*2D PLOTS*)
	rawPlot1 = 
	ContourPlot[targetPsi, {x, y} \[Element] ellipseReg, 
	PlotRange -> {-maxPsi, maxPsi}, ColorFunctionScaling -> False, 
	ColorFunction -> (ColorData["Rainbow"][
	Rescale[Clip[#, {-maxPsi, maxPsi}], {-maxPsi, maxPsi}]] &), 
	PlotLegends -> None, Contours -> customContours, 
	AspectRatio -> Automatic, PlotLabel -> None, ImageSize -> 300, 
	PlotPoints -> 150, MaxRecursion -> 2];
	rawPlot2 = 
	ContourPlot[targetPsi^2, {x, y} \[Element] ellipseReg, 
	PlotRange -> {0, maxPsi^2}, ColorFunctionScaling -> True, 
	ColorFunction -> "Rainbow", PlotLegends -> None, Contours -> 20, 
	AspectRatio -> Automatic, PlotLabel -> None, ImageSize -> 380, 
	PlotPoints -> 100, MaxRecursion -> 2];
	plot1 = Show[rawPlot1, boundaryGraphic, Frame -> False];
	plot2 = Show[rawPlot2, boundaryGraphic, Frame -> False];
	
	(*COLOR BAR*)
	colorBarPlot3 = 
	BarLegend[{"Rainbow", {-maxPsi, maxPsi}}, 
	LegendLabel -> Style["Color Bar (\[Psi])", 11, Bold], 
	LegendLayout -> "Vertical", LegendMarkerSize -> 300];
	
	(*OUTPUT*)
	Print[plot1];
	Print[plot2];
	Print[colorBarPlot3];]
\end{lstlisting}

\section{References}

\noindent{[1]} G. B. Arfken and H. J. Weber, {\it Mathematical Methods for 
	Physicists}, Academic Press (1970). \\

\noindent{[2]} É. Mathieu, {\it Mémoire sur le mouvement vibratoire d'une membrane de forme elliptique}, J. Math. Pures Appl. 13, 137--203 (1868). \\

\noindent{[3]} V. S. Vladimirov, {\it Equations of Mathematical Physics}, M. Dekker, New York, (1971).\\

\noindent{[4]} H. Waalkens, J. Wiersig, and H. R. Dullin, {\it Elliptic quantum billiard}, Ann. Phys. 260, 50--90 (1997). \\

\noindent{[5]} A. J. S. Traiber, A. J. Fendrik, and M. Bernath, {\it Level crossings and commuting observables for the quantum elliptic billiard}, J. Phys. A: Math. Gen. {\bf 22}, L365--L371 (1989). \\

\noindent{[6]} J. G. Riestra and J. C. Guti{\'e}rrez-Vega, {\it Quantum states resembling classical periodic trajectories in mesoscopic elliptic billiards}, Phys. Rev. E {\bf 109}, 034205 (2024). \\

\noindent{[7]} D. R. Kazanov and A. M. Monakhov, {\it Optical Modes in Elliptical Microcavities for Single-Photon Sources}, JETP Lett. 117, 422--427 (2023). \\

\noindent{[8]} E. Switkes and E. L. Russell, The quantum mechanical behavior of a particle between ellipses, J. Chem. Phys. 64, 3774--3779 (1976).\\

\noindent{[9]} J. C. Guti{\'e}rrez-Vega, S. Ch{\'a}vez-Cerda, and R. M. Rodr{\'i}guez-Dagnino, {\it Probability distributions in classical and quantum elliptic billiards}, Rev. Mex. F{\'\i}s. {\bf 47}, 480--488 (2001). \\

\noindent{[10]} J. C. Guti\'{e}rrez-Vega, R. M. Rodr\'{i}guez-Dagnino, 
M. A. Meneses-Nava, and S. Ch\'{a}vez-Cerda, \textit{Mathieu functions, a visual 
	approach}, Am. J. Phys. 71, 233--242 (2003). \\
	
\noindent[11] A. C. Maioli and A. G. M. Schmidt, {\it Exact solution to the Lippmann-Schwinger equation for an elliptical billiard}, Physica E {\bf 111}, 51--62 (2019). \\

\noindent [12] J. Pollett, O. M{\'e}plan, and C. Gignoux, {\it Elliptic eigenstates for the quantum harmonic oscillator}, J. Phys. A: Math. Gen. {\bf 28}, 7287--7303 (1995). \\

\noindent{[13]} L. Ruby, {\it Applications of the Mathieu equation}, Am. J. Phys. 64, 39--44 (1996). \\

\noindent{[14]} T. R. Carver, {\it Mathieu's Functions and Electrons in a Periodic Lattice}, Am. J. Phys. 39, 1225--1230 (1971). \\

\noindent{[15]} R. C. Cross, {\it Demonstration of wave propagation in a periodic structure}, Am. J. Phys. 53, 563--567 (1985). \\

\noindent{[16]} N. W. McLachlan, {\it Theory and Application of Mathieu Functions}, Oxford University Press (1947).\\

\noindent{[17]} P. M. Morse and H. Feshbach, {\it Methods of Theoretical Physics}, McGraw-Hill (1953). \\
	
\noindent{[18]} N. Tikalal, {\it 0th Order Solutions of the Wavefunctions for the Quantum Elliptical Box and Microstrip Antenna}, Honors Undergraduate Thesis (2025). \\

\noindent{[19]} D. J. Griffiths, {\it Introduction to Quantum Mechanics}, 
3rd ed., Cambridge University Press (2018). \\

\noindent{[20]} J. J. Sakurai and J. Napolitano, {\it Modern Quantum Mechanics}, 3rd ed., Cambridge University Press (2020). \\

\noindent{[21]} M. Abramowitz and I. A. Stegun, {\it Handbook of Mathematical 
Functions with Formulas, Graphs, and Mathematical Tables}, Dover Publications 
(1964). \\

\noindent{[22]}J. R. Rain, P. Cai, A. Baekey, M. A. Reinhard, R. I. Vasquez, A. C. Silverman, C. L. Cain, and R. A. Klemm, \textit{Wavefunctions for high-symmetry, thin microstrip antennas, and two-dimensional quantum boxes}, Phys. Rev. A 104, 062205, (2021). \\

\noindent{[23]} R. M. Corless, \textit{Pure Tone Modes for a 5:3 Elliptic Drum}, Maple Trans. 5, 1, Article 22463 (2025). \\

\noindent{[24]} R. Samajdar and S. R. Jain, \textit{A Nodal Domain Theorem for Integrable Billiards in Two Dimensions}, Annals Phys. 351, 1--12 (2014). \\

\noindent{[25]} R. Monaco, \textit{Traveling Electromagnetic Waves in Annular Josephson Tunnel Junctions}, Wave Motion 88, 1--12 (2019). \\

\noindent{[26]} H. S. Vieira, K. Destounis, and K. D. Kokkotas, \textit{Perturbing the vortex: Quasinormal and quasibound spectra of rotating acoustic geometries}, Phys. Rev. D 111, 104025 (2025). \\

\noindent{[27]} S. R. Jain and R. Samajdar, \textit{Nodal portraits of quantum billiards: Domains, lines, and statistics}, Rev. Mod. Phys. 89, 045005 (2017). \\

\noindent{[28]} J. G. Kretzschmar, \textit{Wave Propagation in Hollow Conducting Elliptical Waveguides}, IEEE Trans. Microwave Theory Tech. 18, 547--554 (1970). \\

\noindent{[29]} J. A. G. Malherbe and Y. Katcodia, \textit{An elliptically flared waveguide horn}, Microwave Opt. Technol. Lett. 52, 2110--2113 (2010). \\

\noindent{[30]} M. Zhang, S. Nakagawa, Y. Enomoto, Y. Kuzumi, R. Kikuchi, Y. Yamauchi, T. Hattori, R. A. Klemm, and K. Kadowaki, \textit{Tunable terahertz source on a chip with decade-long stability using layered-superconductor elliptical microcavities}, Phys. Rev. Applied 24, 054012 (2025). \\

\noindent{[31]} F. M. Arscott, \textit{Periodic Differential Equations: An Introduction to Mathieu, Lamé, and Allied Functions}, Pergamon Press, Oxford (1964). \\

\end{document}